\documentclass[a4paper,11pt]{article}
\usepackage{jheppub}
\usepackage{url}
\usepackage{graphicx}
\usepackage{amssymb}
\usepackage{amsfonts}
\usepackage{dsfont}
\usepackage{relsize}
\usepackage{mathtools}
\usepackage{array}
\usepackage{comment}
\usepackage{cases}
\usepackage{empheq}
\usepackage{rotating}
\usepackage{bbold,amsfonts}
\allowdisplaybreaks
\usepackage{scalerel}
\usepackage{amsmath,bm}
\usepackage{amsthm}
\usepackage{physics}
\usepackage[T1]{fontenc} 
\usepackage{tensor}
\usepackage[export]{adjustbox}
\usepackage{slashed}
\usepackage{stackrel,amssymb}
\usepackage{tikz}
\usetikzlibrary{
    arrows.meta,
    calc,
    angles,
    quotes,
    decorations.pathmorphing,
    decorations.markings
}
\usepackage{mathtools}
\usetikzlibrary{arrows.meta}
\tikzset{>={Latex[scale=1.1]}}
\usetikzlibrary{arrows.meta,
	bending,
	decorations.markings, decorations.text}

\newcommand{\beq}{\begin{equation}}
\newcommand{\eeq}{\end{equation}}

\newcommand {\llangle}{\big\langle\hspace{-3.3pt}\big\langle}
\newcommand {\rrangle}{\big\rangle\hspace{-3.3pt}\big\rangle}

\renewcommand{\d}{\delta}

\DeclareMathOperator{\diag}{diag}

\newcommand{\bone}{\mathbf{1}}
\newcommand{\ii}{\mathrm{i}}

\newcommand{\repst}[3]{(\mathbf{#1},\mathbf{#2},\mathbf{#3})}
\makeatletter
\newcommand*{\letterdef@}{}
\newcommand*{\letterdef}[3]{%
	\def\letterdef@##1{\expandafter\newcommand\csname #1\endcsname{#2{##1}}}%
	\@tfor\@tempa :=#3\do{\expandafter\letterdef@\expandafter{\@tempa}}}
\makeatother
\letterdef{c#1} {\mathcal}{ABCDEFGHIJKLMNOPQRSTUVWXYZ} 
\letterdef{rm#1}{\mathrm} {dDeimM} 

\newcommand{\LO}{{\scriptscriptstyle{(\mathrm{LO})}}}
\newcommand{\NLO}{{\scriptscriptstyle{(\mathrm{NLO})}}}

\allowdisplaybreaks
\newdimen\tableauside\tableauside=1.0ex
\newdimen\tableaurule\tableaurule=0.4pt
\newdimen\tableaustep
\def\phantomhrule#1{\hbox{\vbox to0pt{\hrule height\tableaurule
			width#1\vss}}}
\def\phantomvrule#1{\vbox{\hbox to0pt{\vrule width\tableaurule
			height#1\hss}}}
\def\sqr{\vbox{%
		\phantomhrule\tableaustep
		\hbox{\phantomvrule\tableaustep\kern\tableaustep\phantomvrule\tableaustep}%
		\hbox{\vbox{\phantomhrule\tableauside}\kern-\tableaurule}}}
\def\squares#1{\hbox{\count0=#1\noindent\loop\sqr
		\advance\count0 by-1 \ifnum\count0>0\repeat}}
\def\tableau#1{\vcenter{\offinterlineskip
		\tableaustep=\tableauside\advance\tableaustep by-\tableaurule
		\kern\normallineskip\hbox
		{\kern\normallineskip\vbox
			{\gettableau#1 0 }%
			\kern\normallineskip\kern\tableaurule}%
		\kern\normallineskip\kern\tableaurule}}
\def\gettableau#1 {\ifnum#1=0\let\next=\null\else
	\squares{#1}\let\next=\gettableau\fi\next}
\newcommand{\Yfund}{\tableau{1}}
\newcommand{\Ysymm}{\tableau{2}}
\newcommand{\Yasymm}{\tableau{1 1}}

\title{\boldmath $\mathcal{N}=2$ Instantons at Large $N$}

\author[a,b]{M. Bill\`o,}
\author[a,b]{L. De Lillo,}
\author[a,b]{M. Frau,}
\author[a,b]{F. Galvagno,}
\author[c,b]{A. Lerda,}
\author[d]{P. Vallarino}
\affiliation[a]{Dipartimento di Fisica, Universit\`a di Torino,\\
			Via P. Giuria 1, I-10125 Torino, Italy}
\affiliation[b]{I.N.F.N. - sezione di Torino,\\
			Via P. Giuria 1, I-10125 Torino, Italy}
\affiliation[c]{Dipartimento di Scienze e Innovazione Tecnologica, Universit\`a del Piemonte Orientale,\\
			Viale T. Michel 11, I-15121 Alessandria, Italy}
            \affiliation[d]{Theoretische Natuurkunde, Vrije Universiteit Brussel and The International Solvay Institutes,\\ 
            Pleinlaan 2, B-1050 Brussels, Belgium
}
\emailAdd{marco.billo, lorenzo.delillo, marialuisa.frau, francesco.galvagno@unito.it;
lerda@to.infn.it; paolo.vallarino@vub.be}

\abstract{We study instanton contributions to integrated correlators in the $\mathcal{N}=2$ superconformal $\mathrm{Sp}(N)$ gauge theory with one antisymmetric and four fundamental hypermultiplets, realized on a stack of $N$ D3-branes probing a D7/O7 background. In the large-$N$ limit at fixed Yang-Mills coupling, exact $\mathrm{SL}(2,\mathbb{Z})$-covariant expressions for these observables have been conjectured. Testing these predictions in the non-perturbative sector requires a precise definition of the four-dimensional instanton partition function. Using the D-brane realization, we show that the instanton partition function obtained from the standard ADHM construction contains an additional eight-dimensional contribution from D-instantons bound to the D7-branes. We identify this contribution with the D-instanton partition function in the absence of D3-branes, thereby obtaining an explicit prescription for subtracting it at any instanton number. Applying this prescription, we compute the non-perturbative contributions to the integrated correlators at leading order in $1/N$ through five instantons, finding perfect agreement with the modular predictions. For correlators involving the antisymmetric hypermultiplet mass or the squashing parameter, we further verify the two-instanton contributions at orders $N^{-1/2}$ and $N^{-3/2}$, using a large-$N$ method that extends the one developed for $\mathcal{N}=2^*$ SYM. These results provide the first precise large-$N$ instanton computations in an $\mathcal{N}=2$ gauge theory with flavor degrees of freedom.
}


\begin{document}
\maketitle
\flushbottom

\section{Introduction and summary of results}
\label{sec:intro}
In this work, we study non-perturbative instanton corrections in the $\mathcal{N}=2$ superconformal $\mathrm{Sp}(N)$ gauge theory with one antisymmetric and four fundamental hypermultiplets, in the large-$N$ limit at fixed Yang-Mills (YM) coupling $g_0$. This theory is particularly interesting for several reasons. First, it admits an explicit string-theory realization \cite{Sen:1996vd,Banks:1996nj,Douglas:1996js,Billo:2010mg} in terms of $N$ D3-branes in the presence of an orientifold O7-plane and four D7-branes, together with their orientifold images. Second, it has a holographic dual described by Type IIB string theory on $\mathrm{AdS}_5\times S^5/\mathbb{Z}_2$, with the D7-branes wrapping an $\mathrm{AdS}_5\times S^3$ submanifold \cite{Fayyazuddin:1998fb,Aharony:1998xz,Ennes:2000fu}. Finally, this theory can be studied efficiently using supersymmetric localization \cite{Pestun:2007rz} and matrix-model techniques \cite{Beccaria:2021ism,Beccaria:2022kxy,Behan:2023fqq,DeLillo:2025hal,Chester:2025ssu,DeLillo:2026gyy}.

Various observables in this theory, including the free energy, the correlators of protected operators, and the vacuum expectation value of the circular Wilson loop, have been investigated in the 't Hooft limit, in which $N\to\infty$ with $\lambda_0=Ng_0^2$ held fixed\,\footnote{In contrast to the large-$N$ limit at fixed $g_0$ considered here, instanton effects are exponentially suppressed in the 't Hooft limit and can therefore be neglected.}. 
Quite remarkably, these studies have shown that, at each order in the large-$N$ expansion, the observables exhibit a strong-coupling behavior governed by an effective 't Hooft coupling $\lambda=Ng^2$, where
\begin{align}
\frac{1}{g^2}=\frac{1}{g_0^2}+\frac{\log 2}{2\pi^2}~.
\label{g}
\end{align}
More recently, attention has turned to a different class of observables in this model: integrated four-point correlators, which are obtained by differentiating the free energy with respect to parameters corresponding to deformations that preserve $\mathcal{N}=2$ supersymmetry \cite{Binder:2019jwn,Chester:2025kvw}. 
These include mass deformations of the fundamental hypermultiplets, parametrized by masses $\mu_i$, ($i=1,\ldots,4$) \cite{Behan:2023fqq}, and of the antisymmetric hypermultiplet, parametrized by a mass $m$ \cite{Chester:2025ssu}, as well as the deformation induced by placing the theory on an ellipsoid with squashing parameter $b$ \cite{DeLillo:2025stg}. Such integrated correlators are of particular interest because they encode valuable information about gluon and mixed gluon-graviton scattering amplitudes in AdS backgrounds \cite{Behan:2023fqq,Chester:2025ssu}.

In the very strong-coupling limit, defined by taking $N\to\infty$ at fixed $g$, instanton effects are no longer exponentially suppressed. Instead, they contribute non-perturbative corrections weighted by powers of
\begin{align}
    q=\rme^{\pi\ii\tau}\quad\mbox{where}\quad \tau=\frac{\theta_0}{\pi}+\ii\,\frac{8\pi}{g^2}
    \label{qandtau}
\end{align}
with $\theta_0$ denoting the vacuum angle of the theory. In this regime, the effective theory is expected to exhibit specific modular properties under the $\mathrm{SL}(2,\mathbb{Z})$ duality group, generated by
\begin{align}
    \mathcal{T}:~\tau\to\tau+1 \quad\mbox{and}\quad \mathcal{S}:~\tau\to-\frac{1}{\tau}~.
\label{TS}
\end{align}
This suggests that instanton corrections resum into functions with definite modular transformation properties. Combining this expectation with the available perturbative results has led to conjectures for the integrated correlators mentioned above as exact functions of $\tau$ at each order in the large-$N$ expansion \cite{Behan:2023fqq,Chester:2025ssu,DeLillo:2025stg}.

To illustrate these predictions, consider the free energy $\log\cZ$, where $\cZ$ denotes the partition function of the theory, and focus on terms quartic in the fundamental masses. The global $\mathrm{SO}(8)$ symmetry acting on the four fundamental hypermultiplets restricts the mass dependence to the three independent quartic invariants, which can be chosen as
\begin{align}
    \sum_{i}\mu_i^4~,\qquad \sum_{i<j}\mu_i^2\mu_j^2~,\qquad \mathrm{Pf}\mu=\mu_1\mu_2\mu_3\mu_4~.
\end{align}
Thus, the quartic part of the free energy takes the form
\begin{align}
    \Big[\log \cZ\,\Big]_{(\mathrm{quartic})}= \frac{1}{4!}\Big(\sum_{i}\mu_i^4\Big)\,A+ \frac{1}{4}\Big(\sum_{i<j}\mu_i^2\mu_j^2\Big)\,B+\big(\mathrm{Pf}\mu\big)\,C
\end{align}
where
\begin{align}
    A=\partial_{\mu_i}^4 \log \cZ\big|_{0}~,\qquad
    B=\partial_{\mu_i}^2\partial_{\mu_j}^2 \log \cZ\big|_{0}~~(i\not=j)~,\qquad
    C=\partial_{\mu_1}\partial_{\mu_2}\partial_{\mu_3}\partial_{\mu_4}\log \cZ\big|_0~.
    \label{derivativesABC}
\end{align}
Here and throughout the paper, the notation $\big|_0$ indicates that all masses are set to zero after taking the derivatives. The quantities in (\ref{derivativesABC}) are explicit examples of integrated four-point correlators \cite{Behan:2023fqq}.

Under the $\mathrm{SL}(2,\mathbb{Z})$ modular group, the four fundamental masses $\mu_i$ transform 
non-trivially \cite{Seiberg:1994aj,Billo:2010mg}.
Consequently, also the derivatives (\ref{derivativesABC}) have to transform non-trivially under $\mathrm{SL}(2,\mathbb{Z})$ if one requires that the free energy be modular invariant. Using this requirement together with perturbative results, in \cite{Behan:2023fqq} the following exact expressions were conjectured:
\begin{subequations}
    \begin{align}
\partial_{\mu_i}^4 \log \cZ\big|_{0}&=\, \mathrm{const}
+6E(1;\tau,\bar{\tau}) -4 \log \bigg| \frac{\theta_2(\tau)}{\theta_3(\tau)}\bigg|^2 +2 \log \bigg| \frac{\theta_4(\tau)}{\theta_3(\tau)}\bigg|^2 ~, \label{d4muZ} \\[3mm]
\partial_{\mu_i}^2\partial_{\mu_j}^2 \log \cZ\big|_{0}&= \, \mathrm{const}
+2E(1;\tau,\bar{\tau}) +\frac{4}{3}\log \bigg| \frac{\theta_2(\tau)}{\theta_3(\tau)}\bigg|^2 -\frac{2}{3} \log \bigg| \frac{\theta_4(\tau)}{\theta_3(\tau)}\bigg|^2 \quad (i\not=j)~, \label{dmuimujintro}\\[3mm] 
\partial_{\mu_1}\partial_{\mu_2}\partial_{\mu_3}\partial_{\mu_4}\log \cZ\big|_0& = -2\log \bigg| \frac{\theta_4(\tau)}{\theta_3(\tau)}\bigg|^2 ~, 
\label{dmu1234intro}
\end{align}\label{derivativestheta}%
\end{subequations}
where $\theta_a$ are the Jacobi $\theta$-functions\,%
\footnote{See Appendix~\ref{app: special} for details and definitions.} and $E(s;\tau,\bar\tau)$ is the non-holomorphic Eisenstein series of index $s$.
Note that the entire large-$N$ expansion is encoded in the $\tau$-independent terms, denoted by ``const'', so that instanton contributions enter only at order $N^0$.

The same analysis has been extended to integrated correlators involving mixed derivatives with respect to $\mu_i$ and $m$ \cite{Chester:2025ssu}, or $\mu_i$ and $b$ \cite{DeLillo:2025stg}. The following expressions, depending only on non-holomorphic Eisenstein series, have been proposed:
\begin{subequations}
\begin{align}
\partial_m^2\partial_{\mu_i}^2\log \cZ\big|_0~&= \, \mathrm{const}
-3\,E(1;\tau,\bar{\tau})-\frac{\, E(\frac{3}{2};\tau,\bar\tau)}{2(2N)^{1/2}}\notag\\[1mm]
&\quad-\frac{3\,E\big(\frac{5}{2};\tau,\bar{\tau}\big)-8\,E\big(\frac{3}{2};\tau,\bar{\tau}\big)}{32\,(2N)^{3/2}}+O\big(N^{-5/2}\big) ~, \label{dmudmZ}\\[3mm]
\partial_b^2\partial_{\mu_i}^2\log \cZ\big|_0~&= \, \mathrm{const}
+\,E(1;\tau,\bar{\tau})-\frac{\, E(\frac{3}{2};\tau,\bar\tau)}{2(2N)^{1/2}}\notag\\[1mm]
&\quad-\frac{3\,E\big(\frac{5}{2};\tau,\bar{\tau}\big)-8\,E\big(\frac{3}{2};\tau,\bar{\tau}\big)}{32\,(2N)^{3/2}}+O\big(N^{-5/2}\big)~. \label{dmudbZ}
\end{align}\label{mixedderivativeIntro}%
\end{subequations}
Unlike the derivatives in (\ref{derivativestheta}), those in (\ref{mixedderivativeIntro}) receive instanton corrections at every order in the large-$N$ expansion. It is also noteworthy that the two expressions (\ref{dmudmZ}) and (\ref{dmudbZ}) differ only in the coefficient of $E(1;\tau,\bar{\tau})$ at $O(N^0)$, while all subleading terms coincide\,%
\footnote{Similar expressions involving non-holomorphic Eisenstein series appear in the integrated correlators of $\mathcal{N}=4$ SYM considered in \cite{Chester:2019jas,Chester:2020vyz} and in the integrated correlators involving giant gravitons studied in \cite{Brown:2024tru,Brown:2025huy,Brown:2026dhy}.}.
Testing the instanton expansions implied by the modular expressions (\ref{derivativestheta}) and (\ref{mixedderivativeIntro}) against direct localization calculations provides a non-trivial check of the assumptions underlying these conjectures. This is the main objective of the present work.

The first tests of this kind were carried out in the $\mathcal{N}=2^*$ theory \cite{Chester:2019jas,Chester:2020vyz}, where the modular predictions were successfully verified against localization results at non-zero instanton number. The analogous analysis for the $\mathcal{N}=2$ $\mathrm{Sp}(N)$ theory, initiated in \cite{Behan:2023fqq,Chester:2025ssu}, however, reveals an additional difficulty that is absent in the $\mathcal{N}=2^*$ case. Namely, the Nekrasov partition function $Z(N)$, obtained from the standard ADHM construction \cite{Shadchin:2005mx}, does not satisfy the requirements of the instanton factor $\cZ_{\rm inst}$ entering the localization matrix model. In particular, its $N=1$ expression fails to reproduce the corresponding result for the $\mathrm{SU}(2)$ gauge theory, despite the isomorphism between $\mathrm{Sp}(1)$ and $\mathrm{SU}(2)$.
To resolve this discrepancy, in \cite{Behan:2023fqq} it was proposed to define $\cZ_{\mathrm{inst}}$ as the ratio of $Z(N)$ to an additional factor, $Z_{\mathrm{extra}}$, which was explicitly constructed for $N=1$ and assumed to be independent of $N$. This prescription led to successful checks of the instanton expansions of (\ref{derivativestheta}) and (\ref{dmudmZ}), but only up to two instantons and at leading order, $O(N^0)$, in the large-$N$ expansion. Consequently, the subleading contributions to the mixed correlators in (\ref{mixedderivativeIntro}), which receive instanton corrections at orders $N^{-1/2}$ and $N^{-3/2}$ and below, remain untested. Moreover, the proposed expression for $Z_{\mathrm{extra}}$ does not appear to admit a straightforward extension beyond two instantons.

In this paper, we resolve these issues by proposing a new expression for $Z_{\mathrm{extra}}$, together with a physical interpretation, that is valid at arbitrary instanton number. Based on this proposal, we test the modular predictions for the correlators in (\ref{derivativestheta}) through five instantons, and those for the mixed correlators in (\ref{mixedderivativeIntro}) through five instantons at leading order, $O(N^0)$, and through two instantons at the first two subleading orders $N^{-1/2}$ and $N^{-3/2}$. The latter results provide the first precise large-$N$ instanton computations in an $\mathcal{N}=2$ gauge theory with flavor degrees of freedom.

\subsection{Summary of results and outline of the paper}
In Section~\ref{sec:brane}, we briefly review the string-theory realization of the $\mathcal{N}=2$ $\mathrm{Sp}(N)$ gauge theory in terms of a stack of $N$ D3-branes probing a D7/O7 background, and introduce instantons by adding D(--1)-branes. The open-string excitations with at least one endpoint on the D(--1)-branes give rise to the standard Nekrasov partition function $Z(N)$ obtained from the ADHM construction. We show that this partition function admits the factorization
\begin{equation}
    \label{ZNsplitIntro}
        Z(N) = Z(0) \times Z_{\mathrm{inst}}(N)~.
\end{equation}
Here, $Z(0)$ is the Nekrasov partition function in the absence of D3-branes, which accounts for instanton effects in the eight-dimensional theory living on the D7-branes, whereas $Z_{\mathrm{inst}}(N)$ captures the genuinely four-dimensional contribution. In Section~\ref{sec:matrixmodel}, we further propose the identifications
\begin{align}
    Z(0)=Z_{\mathrm{extra}}\qquad \mbox{and} \qquad Z_{\mathrm{inst}}(N)=\frac{Z(N)}{Z(0)}=\cZ_{\mathrm{inst}}
    \label{factoIntro}
\end{align}
where $Z_{\mathrm{extra}}$ is the additional factor discussed above, while $\cZ_{\mathrm{inst}}$ is the instanton partition function to be inserted into the matrix model obtained from supersymmetric localization. The factorization (\ref{ZNsplitIntro}) was previously observed in the flat-space limit \cite{Billo:2010uaa,Billo:2010mg}, in which the equivariant parameters $\epsilon_A$ of the Nekrasov construction are taken to zero. We propose that it continues to hold for finite values of $\epsilon_A$, as required by the localization procedure, which places the gauge theory on a sphere whose radius is set by the inverse equivariant deformation scale.

Our proposal (\ref{factoIntro}), which is also supported by an independent consistency check at $N=1$ presented in Appendix~\ref{app:Sp1}, differs from the prescription of \cite{Behan:2023fqq} and provides a systematic procedure for extracting the four-dimensional instanton partition function at arbitrary instanton number. In Section~\ref{sec:Zextra}, we apply this procedure to compute the instanton contributions to the integrated correlators arising from $Z(0)$, which enter at order $N^0$. For the quartic derivatives with respect to the masses $\mu_i$, we obtain the following expressions through five instantons:
\begin{subequations}
\begin{align}
\Big[\partial_{\mu_i}^4 \log \cZ\big|_{0}\Big]_{(\mathrm{inst})}&= 12q^4+ O\big(q^6\big)+\mathrm{c.c.} ~, \label{d4muiexp}\\[3mm] 
\Big[\partial_{\mu_i}^2\partial_{\mu_j}^2 \log \cZ \big|_{0}\Big]_{(\mathrm{inst})}&= 8q^2+8q^4+ O\big(q^6\big)+\mathrm{c.c.} \quad(i\not=j) ~,  \label{d2muid2mukexp} \\[3mm]
\Big[\partial_{\mu_1}\partial_{\mu_2}\partial_{\mu_3}\partial_{\mu_4}\log \cZ\big|_0\Big]_{(\mathrm{inst})}& = 8q+\frac{32}{3}q^3+\frac{48}{5}q^5+O\big(q^7\big) +\mathrm{c.c.} ~. \label{dmu1dmu4exp}
\end{align}
\label{d4muderivatives}%
\end{subequations}
Using the properties of Jacobi $\theta$-functions and non-holomorphic Eisenstein series, reviewed in Appendix~\ref{app: special}, one can verify that these expressions reproduce the instanton expansion of the modular function appearing in (\ref{derivativestheta}) up to the order considered. Our results therefore provide a direct confirmation of the conjectured exact expression (\ref{derivativestheta}) through five instantons.

We also find that these integrated correlators, obtained from quartic mass derivatives, receive no corrections from $Z(N)$ in the large-$N$ limit. The situation is different for correlators involving derivatives with respect to $m$ or $b$. For these we obtain 
\begin{subequations}
\begin{align}
\Big[\partial_m^2\partial_{\mu_i}^2\log \cZ\big|_0\Big]_{(\mathrm{inst})}
&=-6q^2-9q^4+ O\big(q^6\big) +\mathrm{c.c.}+\ldots ~, 
\\[3mm] 
\Big[\partial_b^2\partial_{\mu_i}^2\log \cZ\big|_0\Big]_{(\mathrm{inst})}
&=2q^2+3q^4+ O\big(q^6\big)+\mathrm{c.c.} + \ldots~,
\end{align}
\label{derivativesZ0mixedlead}%
\end{subequations}
where the ellipses denote instanton contributions at higher orders in the large-$N$ expansion, arising from $Z(N)$. The leading-order expressions (\ref{derivativesZ0mixedlead}) agree with the expansion in powers of $q$ of the exact result (\ref{mixedderivativeIntro}) at order $N^0$.

In Section~\ref{sec:ZADHM}, we compute the first two subleading corrections to these mixed integrated correlators, at orders $N^{-1/2}$ and $N^{-3/2}$, through two instantons. To this end, we extend a method originally developed for the $\mathcal{N}=2^*$ theory \cite{Chester:2019jas,Chester:2020vyz}. For the correlator involving the mass $m$ of the antisymmetric hypermultiplet, we obtain
\begin{align}
\Big[\partial_m^2\partial_{\mu_i}^2\log \cZ\big|_0\Big]_{(\mathrm{inst})}
& = (N^0\mbox{-}\mathrm{terms}) -\frac{1}{N^{1/2}}\Bigg\{\frac{8\,\rme^{\frac{16\pi^2}{g^{2}}}\!K_1\big(\frac{16\pi^2}{g^2}\big)}{g}
\,q^2+O\big(q^4\big)+ \mathrm{c.c.}\Bigg\}
\label{mumsub}\\[1ex]
&\hspace{-1cm}+\frac{1}{N^{3/2}}\Bigg\{\frac{2\,\rme^{\frac{16\pi^2}{g^2}}\Big[K_1\big(\frac{16\pi^2}{g^2}\big)-\frac{1}{4}K_2\big(\frac{16\pi^2}{g^2}\big)\Big]}{g}\,q^2 
+O\big(q^4\big)+ \mathrm{c.c.}\Bigg\}+ O\big(N^{-{5}/{2}}\big)~,
\nonumber
\end{align}
where the $N^0$-terms are given in (\ref{derivativesZ0mixedlead}a) and $K_\alpha(x)$ are modified Bessel functions of the second kind. Once again, these results perfectly match the two-instanton terms that can be obtained by expanding (\ref{dmudmZ}) at order $q^2$. We also show that the subleading large-$N$ corrections to the correlator $\partial_b^2\partial_{\mu_i}^2\log \cZ|_0$
coincide with those to $\partial_m^2\partial_{\mu_i}^2\log \cZ|_0$ we have displayed in (\ref{mumsub}).

Finally, in Section~\ref{sec:conc} we present our conclusions. The appendices contain further technical details and supporting calculations.

\section{Brane realization of the \texorpdfstring{$\mathrm{Sp}(N)$ gauge theory}{}}
\label{sec:brane}
The four-dimensional $\cN=2$ superconformal theory with gauge group $\mathrm{Sp}(N)$, four fundamental hypermultiplets and one hypermultiplet in the antisymmetric representation admits a simple string-theory realization in terms of $N$ D3-branes probing a local limit of Type I$^{\prime}$ string theory \cite{Sen:1996vd,Banks:1996nj}. In the near-horizon limit, this configuration gives rise to Type IIB string theory on $\mathrm{AdS}_5\times S^5/\mathbb{Z}_2$, with D7-branes wrapping $\mathrm{AdS}_5\times S^3$. Since this construction provides a transparent string-theory interpretation of the various non-perturbative contributions to the localization matrix model, we review it in some detail, following mainly \cite{Billo:2009di,Fucito:2009rs,Billo:2010mg}.

\subsection{\texorpdfstring{Local Type $\mathrm{I}^\prime$ theory: the 8d point of view}{}} 
\label{subsec:8dpov}
We begin by considering Type I$^{\prime}$ string theory in the absence of D3-branes, corresponding to $N=0$. The local limit\,%
\footnote{Type I$^{\prime}$ string theory is obtained from Type IIB string theory compactified on a two-torus $T^2$, modulo the inversion $I_2$. This quotient has four fixed points, each supporting an orientifold 7-plane. Here we focus on the neighborhood of a single fixed point.} of Type I$^{\prime}$ considered here is described by Type IIB superstring theory on flat space, modded out by
\begin{equation}
    \label{Omeis}
        \Omega = \omega \,(-1)^{F_L} I_2~,
\end{equation} 
where $\omega$ denotes world-sheet parity, $F_L$ is the left-moving space-time fermion number, and $I_2$ inverts the two coordinates $x^8$ and $x^9$, which we combine into the complex coordinate $w$. The fixed locus $w=0$ supports an O7${}^-$-plane extending along the directions $x^0,\ldots,x^7$.

The O7${}^-$-plane carries $-4$ units of D7-brane charge, which are locally canceled by placing four D7-branes, together with their orientifold images, on top of it. The massless excitations of the 7/7 open strings then give rise to an eight-dimensional $\cN=1$ super Yang--Mills theory with gauge group $\mathrm{SO}(8)$. When the D7-branes are on top of the O7-plane, the tadpoles cancel locally, the $\mathrm{SO}(8)$ gauge symmetry remains unbroken, and the axio-dilaton field is constant over the $w$-plane. By contrast, when the D7-branes and their images are displaced to the positions\,%
\footnote{\label{fn:conventions}Our conventions are such that $\epsilon_{1,2}$ are purely imaginary (see (\ref{btoe1e2})), whereas the masses $\mu_i$ and $m$, as well as the $a_u$'s introduced in Section~\ref{subsec:4dpov}, are real. Since the instanton partition functions are homogeneous of degree zero in $\chi_I$, $\epsilon_A$, $\mu_i$, and $a_u$, this is equivalent to the more conventional choice of real $\epsilon_{1,2}$ and brane positions $\pm\ii\,\mu_i$ and $\pm\ii \,a_u$.} $w=\pm\mu_i$, with $i=1,2,3,4$, the gauge theory enters a Coulomb phase and the axio-dilaton develops a non-trivial profile, with logarithmic singularities at $w=\pm\mu_i$ \cite{Billo:2010mg}.

\paragraph{Adding D-instantons:}
At the non-perturbative level, we must also account for configurations containing $k$ D-instantons, namely $k$ D(--1)-branes. From the viewpoint of the eight-dimensional $\mathrm{SO}(8)$ gauge theory living on the D7-branes, these are ``exotic'' instantons. Their partition function takes the form
\begin{equation}
    \label{Z8def}
        Z(0) = 1 + \sum_{k=1}^\infty q_0^k\, Z_k(0)
\end{equation}
where the argument $(0)$ indicates that we are considering the configuration without D3-branes, and\,%
\footnote{Here $k$ counts the D(--1)-branes in the covering space, namely half D-instantons together with their orientifold images \cite{Billo:2010mg}. This explains the weight $\rme^{\pi\ii\tau_0}$. Upon identifying $\tau_0=\theta_0/\pi+8\pi\ii/g_0^2$, which is the ultraviolet counterpart of $\tau$ in (\ref{qandtau}), we obtain $q_0=\rme^{\ii\theta_0}\rme^{-8\pi^2/g_0^2}$, which is precisely the weight of a single gauge instanton in the four-dimensional theory.}
\begin{align}
    q_0 = \rme^{\pi\ii\tau_0}
    \label{q0def}
\end{align}
is the instanton-counting parameter associated with the classical action of the D-instantons, which couple to the axio-dilaton $\tau_0$.

The partition function $Z_k(0)$ accounts for the fluctuations of the instanton moduli associated with open strings having at least one endpoint on the $k$ D(--1)-branes \cite{Billo:2009di,Fucito:2009rs,Billo:2010mg}. These moduli transform non-trivially under several symmetry groups: the $\mathrm{SO}(k)$ group acting on the Chan-Paton indices of the D(--1)-branes, the $\mathrm{SO}(8)$ group acting on the Chan-Paton indices of the D7-branes, and the space-time rotational symmetry in the eight directions parallel to the O7-plane. The latter can be conveniently decomposed as\,%
\footnote{The last two coordinates are singled out by the action of the inversion $I_2$. We decompose the rotational symmetry of the first eight coordinates into $\mathrm{SO}(4)\times\widehat{\mathrm{SO}}(4)$, anticipating the introduction of D3-branes extended along the first four directions.}
\begin{equation}
    \label{rotsym}
        \mathrm{SO}(4)\times \widehat{\mathrm{SO}}(4) \simeq \mathrm{SU}(2)_+ \times \mathrm{SU}(2)_- \times
        \widehat{\mathrm{SU}}(2)_+ \times \widehat{\mathrm{SU}}(2)_-~.
\end{equation}

Interactions among open strings induce a non-trivial action for the moduli. The partition function $Z_k(0)$ is then obtained by integrating over the moduli space, with the exponential of minus this action as the integration weight. This integral can be evaluated using localization \cite{Moore:1998et,Nekrasov:2002qd,Nekrasov:2003rj,Billo:2006jm,Billo:2009di}. To implement this procedure, it is useful to organize the moduli into doublets under a BRST charge $Q$, constructed appropriately from the supersymmetry charges preserved by the system. While these supercharges transform as spinors under the space-time rotation group, $Q$ must be a scalar. This is achieved through a topological twist, which amounts to redefining the space-time symmetry group as
\begin{equation}
    \label{ttwist}
        \mathrm{SU}(2)_1 \times \mathrm{SU}(2)_2 \times \mathrm{SU}(2)_3 =
        \mathrm{SU}(2)_- \times \widehat{\mathrm{SU}}(2)_- \times \diag \left[\mathrm{SU}(2)_+ \times \widehat{\mathrm{SU}}(2)_+\right]~. 
\end{equation}
Under this twisted symmetry, one of the supercharges becomes a singlet and can therefore be identified with $Q$. The moduli can then be organized into BRST doublets $(\mathcal{M}_0,\mathcal{M}_1)$, satisfying $Q\mathcal{M}_0=\mathcal{M}_1$, with one exception: an unpaired, BRST-closed modulus conventionally denoted by $\chi$. This modulus originates from the D(--1)/D(--1) sector and transforms in the adjoint representation of $\mathrm{SO}(k)$. It is neutral under both $\mathrm{SO}(8)$ and the eight-dimensional rotation group, and its components describe the positions of the D-instantons in the two directions transverse to the O7-plane. Since $\chi$ is BRST-closed and unpaired, the integration over $\chi$ is not localized by the BRST procedure. However, it can be reduced to an integral over the eigenvalues $\chi_I$, with $I=1,\ldots,\mathrm{rank}\big[\mathrm{SO}(k)\big]$, at the cost of introducing the corresponding Vandermonde determinant $\Delta(\chi)$.

To achieve complete localization, we introduce equivariant parameters associated with the Cartan subalgebras of the various bosonic symmetries acting on the moduli. The eigenvalues $\vec{\chi}={\chi_I}$ play this role for the $\mathrm{SO}(k)$ symmetry, while the parameters $\vec{\mu}={\mu_i}$, specifying the positions of the D7-branes, do so for the $\mathrm{SO}(8)$ symmetry. Non-vanishing values of $\vec{\mu}$ induce additional terms in the moduli action through disk diagrams with mixed boundary conditions \cite{Billo:2006jm,Billo:2010mg}. Finally, the Cartan parameters associated with space-time rotations are introduced by turning on a skew-diagonal Ramond-Ramond flux along the D7-brane world-volume directions, with components $\epsilon_A$, with $A=1,2,3,4$. In order to preserve the supercharge defining $Q$, these parameters must satisfy
\begin{equation}
    \label{sumepsi}
        \epsilon_1 + \epsilon_2 + \epsilon_3 + \epsilon_4 = 0~.
\end{equation}
The corresponding Cartan parameters of the twisted space-time symmetry group (\ref{ttwist}) are
\begin{equation}
    \label{epsicartan}
        \vec\epsilon = \{\epsilon_1-\epsilon_2,\epsilon_3-\epsilon_4,\epsilon_1 + \epsilon_2\}~.
\end{equation}
The $\epsilon_A$ parameters induce further contributions to the moduli action through mixed open/ closed-string amplitudes involving the insertion of a Ramond-Ramond vertex operator in the interior of the disk.

These equivariant deformations modify the BRST charge to $\widetilde{Q}$, and the localization problem is consequently formulated in terms of the  equivariant cohomology of this modified charge. Since the deformed moduli action is $\widetilde{Q}$-exact, the integral over the moduli localizes and can be expressed in terms of the super-determinant of $\widetilde{Q}^{\,2}$. More precisely, consider a moduli doublet $(\mathcal{M}_0,\mathcal{M}_1)$ whose transformation properties under the bosonic symmetries are specified by weight vectors $\vec{\pi}$, $\vec{\rho}$, and $\vec{\gamma}$ associated, respectively, with $\mathrm{SO}(k)$, $\mathrm{SO}(8)$, and the space-time rotations. The action of $\widetilde{Q}^{\,2}$ on the first member of the doublet is diagonal:
\begin{equation}
    \label{Qsquare}
        \widetilde Q^{\,2}\mathcal{M}_0 = \left(\vec\chi\cdot\vec\pi + \vec\mu\cdot \vec\rho + \vec\epsilon\cdot\vec\gamma\right)
        \mathcal{M}_0~.  
\end{equation}
The contribution of this doublet, together with its conjugate, to the super-determinant appears in the denominator if $\mathcal{M}_0$ is bosonic and in the numerator if it is fermionic. Thus, to construct the instanton partition function, we must organize the various moduli doublets according to their representations under the bosonic symmetry group, which determine their weight vectors, and according to their bosonic or fermionic nature. The resulting spectrum is summarized in Table~\ref{table:mod}.
\begin{table}[h]
\begin{center}
\begin{tabular}{ccccc}
\hline\hline
sector
& B/F
& \begin{small} $\mathrm{SO}(k)$ \end{small}
&\begin{small} $\mathrm{SO}(8)$ \end{small} 
&\begin{small} $\mathrm{SU}(2)^3$ \end{small}
\\
\hline\hline
D(--1)/D(--1) & B & $\Ysymm $ & $\bone$ & $\repst 212$ \\
\null & B & $\Ysymm$ & $\bone$ & $\repst 122$ \\
\null & F & $\Yasymm$ & $\bone$ & $\repst 221$ \\
\null & F & $\Yasymm$ & $\bone$ & $\repst 113$ \\
\null & B & $\Yasymm$ & $\bone$ & $\repst 111$ \\
\hline
D(--1)/D7 & F & $\Yfund$ & $\Yfund$ & $\repst 111$ \\
\hline\hline
\end{tabular}
\end{center}
\caption{Spectrum of D-instanton moduli for the local type I' theory, arranged in
BRST doublets of bosonic (B) or fermionic type (F) which transform in the indicated representations with respect to the bosonic symmetries.}
\label{table:mod}
\end{table}

The instanton partition function can now be explicitly constructed. Using the spectrum in Table~\ref{table:mod}, we find that the $k$-instanton contribution $Z_k(0)$ is given by
\begin{equation}
\label{Zinstreps}
    Z_k(0)=
        \cN_k \oint D\chi\,\, \Delta(\chi)\, \prod_{\mathcal{R}}
        {\prod_{(\vec\pi,\vec\rho,\vec\gamma)\in \mathcal{W}_{\mathcal{R}}^+}}^{\!\!\!\!\!\!\prime}\;
        \left(\vec\chi\cdot\vec\pi + \vec\mu\cdot \vec\rho + \vec\epsilon\cdot\vec\gamma\right)^{s(\mathcal{R})}~.
\end{equation}
Here, $\mathcal{R}$ runs over all moduli doublets, $\mathcal{W}_{\mathcal{R}}^+$ denotes the set of positive weights of the corresponding representation, and the prime indicates that zero eigenvalues arising from cancellations are omitted. Moreover, $s(\mathcal{R})=1$ for fermionic doublets and $s(\mathcal{R})=-1$ for bosonic ones. The integration measure is
\begin{equation}
    \label{DChiis}
        D\chi = \prod_{I=1}^{n} \frac{d\chi_I}{2\pi\ii}~,
\end{equation}
where $n=\mathrm{rank}\big[\mathrm{SO}(k)\big]$, and the
Vandermonde determinant is
\begin{subequations}
    \begin{align}
        \Delta(\chi) &=  \prod_{I>J=1}^n (\chi_I^2 - \chi_J^2)^2  \quad\mbox{for } k=2n~,\\[1ex]
        \Delta(\chi) &= \prod_{I>J=1}^n (\chi_I^2 - \chi_J^2)^2 \prod_{K=1}^n \chi_K^2
            \quad\mbox{for } k=2n+1~.
\end{align}
 \label{vande}%
\end{subequations}
Finally, the normalization factor is
\begin{equation} \label{Nk}
    \mathcal{N}_k=\frac{(-1)^{n+\delta_k}}{2^{n+\delta_k}\,n!}
\end{equation}
where $\delta_k=k \!\!\mod 2$.

It is also useful to organize the instanton partition function according to the open-string sectors from which the various moduli arise. In this way, we can write
\begin{equation}
    \label{Zinstsector}
        Z_k(0)=
        \mathcal{N}_k\, \oint D\chi\, \Delta(\chi)\, z_k(\chi,\epsilon)\,
        z_k^{(7)}(\chi,\mu)~,
\end{equation}
where $z_k(\chi,\epsilon)$ collects the contributions of the D(--1)/D(--1) moduli, which are singlets under $\mathrm{SO}(8)$, while $z_k^{(7)}(\chi,\mu)$ accounts for the D(--1)/D7 moduli, which are neutral under the space-time rotational symmetry.

The explicit expressions for these contributions are readily obtained from the spectrum in Table~\ref{table:mod}. 
For the D(--1)/D(--1) sector, for even instanton numbers, $k=2n$, we find
\begin{equation}
    \label{zevenis}
        z_{2n} = \left(\frac{-s_1 s_2 s_3}{\epsilon_1 \epsilon_2\epsilon_3\epsilon_4}\right)^n
        \frac{\displaystyle{\prod_{\ell=1}^3 \prod_{I>J=1}^n}\left[(\chi_I-\chi_J)^2 - s_\ell^2\right]\left[(\chi_I+\chi_J)^2 - s_\ell^2\right]}
        {\displaystyle{\prod_{A=1}^4} \,\bigg\{\!\prod_{I>J=1}^n \!\Big[(\chi_I-\chi_J)^2 - \epsilon_A^2\Big]\Big[(\chi_I+\chi_J)^2 - \epsilon_A^2\Big]
        \prod_{K=1}^n \left[4\chi_K^2 - \epsilon_A^2\right]\bigg\}}
\end{equation}
where
\begin{equation}
    \label{sare}
        s_1 = \epsilon_2 + \epsilon_3~,\quad s_2 = \epsilon_1 + \epsilon_3~,\quad s_3 = \epsilon_1 + \epsilon_2~.
\end{equation}
For odd instanton numbers, $k=2n+1$, additional factors arise from the zero weight in the vector representation of $\mathrm{SO}(2n+1)$. 
Accordingly, we obtain
\begin{equation}
    \label{zoddis}
        z_{2n+1} = z_{2n}\times \frac{1}{\epsilon_1 \epsilon_2\epsilon_3\epsilon_4}\,
        \frac{\displaystyle{\prod_{\ell=1}^3 \prod_{K=1}^n (\chi_K^2-s_\ell^2)}}{\displaystyle{\prod_{A=1}^4 \prod_{K=1}^n (\chi_K^2-\epsilon_A^2)}}~.
\end{equation}
Finally, the contribution from the D(--1)/D7 sector is
\begin{subequations}
    \begin{align}
        z_{2n}^{(7)} &= \prod_{i=1}^4\prod_{I=1}^n \big(\chi_I^2 - \mu_i^2\big)~,\label{z7evenis}\\[1ex]
         z_{2n+1}^{(7)}&= \mathrm{Pf}\mu  \times z_{2n}^{(7)}\label{z7oddis}
    \end{align}
\end{subequations}
where $\mathrm{Pf}\mu=\mu_1\mu_2\mu_3\mu_4$.

The integrals in (\ref{Zinstsector}) can be evaluated by residues using the Jeffrey-Kirwan prescription \cite{JeffreyKirwan1995,Nakamura2015}. Following \cite{Billo:2010mg}, we implement this prescription by assigning hierarchical positive imaginary parts to the equivariant parameters, according to
\begin{align}
     \mathrm{Im}\,\epsilon_1> \mathrm{Im}\,\epsilon_2> \mathrm{Im}\,\epsilon_3> \mathrm{Im}\,\epsilon_4> \mathrm{Im}\,\frac{\epsilon_1}{2}>\mathrm{Im}\,\frac{\epsilon_2}{2}>\mathrm{Im}\,\frac{\epsilon_3}{2}>\mathrm{Im}\,\frac{\epsilon_4}{2}~,
     \label{prescription1}
\end{align}
and selecting poles in the upper-half complex plane. More explicitly, for $k=2n$ this prescription corresponds to select
the poles at
\begin{align}
    \chi_I=\frac{\epsilon_A}{2}\quad\mbox{and}\quad \chi_I=\pm\chi_J+\epsilon_A~,
    \label{poleseven}
\end{align}
and for $k=2n+1$ the poles at
\begin{align}
    \chi_I=\frac{\epsilon_A}{2}~,\quad \chi_I=\epsilon_A \quad\mbox{and}\quad \chi_I=\pm\chi_J+\epsilon_A~.
    \label{polesodd}
\end{align}
Only after the residues have been evaluated, the constraint (\ref{sumepsi}) is enforced. 

Following this prescription, we have explicitly computed $Z_k(0)$ up to $k=5$, and found, up to the order considered, that the free energy
\begin{equation}
\label{cf0cz0}
F(0) = \log Z(0)=\sum_{k=1}^\infty q_0^k\,F_k(0)
\end{equation}
is proportional to $1/(\epsilon_1\epsilon_2\epsilon_3\epsilon_4)$. This factor can be interpreted as the regularized super-volume of the D7-brane world-volume \cite{Billo:2010mg}, indicating that $F(0)$ captures the non-perturba-tive contributions of the corresponding eight-dimensional theory. The explicit expressions of $F_k(0)$ through five instantons, for generic values of the equivariant parameters $\epsilon_A$, are presented in Section~\ref{sec:Zextra} (see (\ref{Fextras})).

\subsection{Adding D3 branes: the 4d point of view}
\label{subsec:4dpov}
We now introduce $N$ D3-branes (together with their images under the inversion $I_2$) into the local Type I$^\prime$ background. The D3-branes extend along $x^0,\ldots,x^3$ and are located at the origin of the space spanned by $x^4,\ldots,x^7$. Since the orientifold projection gives an orthogonal gauge group on the D7-branes, it gives a symplectic gauge group on the D3-branes. The resulting world-volume theory is a four-dimensional $\cN=2$ gauge theory with gauge group $\mathrm{Sp}(N)$ \cite{Banks:1996nj}.
The vector multiplet and a hypermultiplet in the rank-two antisymmetric representation arise from open strings stretching between the D3-branes and between the D3-branes and their orientifold images. In particular, the antisymmetric hypermultiplet parametrizes the motion of the D3-branes along the D7-brane world-volume directions $x^4,\ldots,x^7$. The four fundamental hypermultiplets, instead, arise from the D3/D7 open strings.

From the four-dimensional viewpoint, the $\mathrm{SO}(8)$ gauge symmetry on the D7-branes is realized as a flavor symmetry acting on the fundamental hypermultiplets. Their masses are the parameters $\mu_i$, which specify the positions of the D7-branes. The Coulomb branch is parametrized by the positions $w=\pm a_u$, with $u=1,\ldots,N$, of the $N$ D3-branes. These parameters correspond to the eigenvalues of the adjoint scalar in the vector multiplet and are real on the sphere (see footnote~\ref{fn:conventions}).

The rotations in the $x^4,\ldots,x^7$ directions, namely $\widehat{\mathrm{SO}}(4)\simeq \widehat{\mathrm{SU}}(2)_+\times\widehat{\mathrm{SU}}(2)_-$,
are realized as internal symmetries of the four-dimensional theory. In particular, $\widehat{\mathrm{SU}}(2)_+$ is the $\mathrm{SU}(2)_R$ R-symmetry, which is identified with $\mathrm{SU}(2)+$ through the twist in (\ref{ttwist}), whereas $\widehat{\mathrm{SU}}(2)_-$ acts as a flavor symmetry on the antisymmetric hypermultiplet. A mass $m$ for this hypermultiplet therefore corresponds to a background value for the Cartan generator of $\widehat{\mathrm{SU}}(2)_-$, which, according to (\ref{epsicartan}), is $\epsilon_3-\epsilon_4$. Combining this identification with the constraint (\ref{sumepsi}), we obtain
\begin{equation}
    \label{mtoe3e4}
    \epsilon_3 = m-\frac{\epsilon_1+\epsilon_2}{2}~,\qquad
    \epsilon_4 = - m-\frac{\epsilon_1+\epsilon_2}{2}~,
\end{equation}
so that $\epsilon_3-\epsilon_4 = 2 m$. In the four-dimensional gauge theory, $\epsilon_1$ and $\epsilon_2$ are the usual $\Omega$-deformation parameters. On the ellipsoid with squashing parameter $b$, they are fixed to
\begin{equation}
    \label{btoe1e2}
    \epsilon_1 = \ii\,b~,\qquad
    \epsilon_2 = \frac{\ii}{b}~.
\end{equation}

\paragraph{Instanton effects:} Besides representing exotic instantons for the $\mathrm{SO}(8)$ theory on the D7-branes, the D(--1)-branes now also describe ordinary gauge instantons of the four-dimensional $\mathrm{Sp}(N)$ theory on the D3-branes. Accordingly, the bosonic symmetry group in the $k$-instanton sector is enlarged to
\begin{equation}
    \label{sym3}
        \mathrm{SO}(k) \times \mathrm{SO}(8) \times \mathrm{Sp}(N)\times \mathrm{SU}(2)^3~.
\end{equation}
The additional (super)moduli arise from open strings in the D(--1)/D3 sector and transform in the bi-fundamental representation of
$\mathrm{SO}(k)\times\mathrm{Sp}(N)$. Their quantum numbers are summarized in Table~\ref{table:mod2}. These moduli comprise the bosonic ADHM variables and their fermionic partners, whereas the moduli listed in Table~\ref{table:mod} are neutral under $\mathrm{Sp}(N)$.
\begin{table}[ht]
\begin{center}
\begin{tabular}{cccccc}
\hline\hline
sector
& B/F
& \begin{small} $\mathrm{SO}(k)$ \end{small}
&\begin{small} $\mathrm{SO}(8)$ \end{small} 
&\begin{small} $\mathrm{Sp}(N)$ \end{small} 
&\begin{small} $\mathrm{SU}(2)^3$ \end{small}
\\
\hline
D(--1)/D3 & B & $\Yfund$ &  $\bone$ & $\Yfund $ &  $\repst 112$ \\
\null & F & $\Yfund$ &  $\bone$ & $\Yfund $ & $\repst 121$ \\
\hline\hline
\end{tabular}
\end{center}
\caption{Extra D-instanton supermoduli that arise in presence of $N$ D3-branes.}
\label{table:mod2}
\end{table}

The Coulomb parameters $a$ in the Cartan subalgebra of $\mathrm{Sp}(N)$, together with the parameters $\chi$, $\mu_i$ and $\epsilon_A$, provide the equivariant deformations required for complete localization in the presence of the enlarged symmetry group. They modify the moduli action through disk amplitudes with mixed D(--1)/D3 boundary conditions and insertions of the D3-brane scalar. Consequently, the square of the deformed BRST charge $\widetilde{Q}$ is modified to
\begin{equation}
    \label{Qsquare2}
        \widetilde Q^2\mathcal{M}_0 = \left(\vec\chi\cdot\vec\pi + \vec\mu\cdot \vec\rho + \vec a \cdot  \vec \sigma + \vec\epsilon\cdot\vec\gamma\right)
        \mathcal{M}_0~,  
\end{equation}
where $\vec a=\{a_u\}$, and $\vec\sigma$ denotes the weight vector describing the transformation of $\mathcal{M}_0$ under $\mathrm{Sp}(N)$. This expression generalizes \eqref{Qsquare}; the additional term affects only the D(--1)/D3 moduli.

Following the same localization procedure as in the $N=0$ case, we obtain the D-instanton partition function in the presence of the $N$ D3-branes:
\begin{equation}
    \label{ZNinstsector0}
        Z(N) = 1+\sum_{k=1}^\infty q_0^k\,Z_k(N)
\end{equation}
where
\begin{equation}
    \label{ZNinstsector}
Z_k(N)=\mathcal{N}_k \oint D\chi\,\, \Delta(\chi)\, z_k(\chi,\epsilon)\,
        z_k^{(7)}(\chi,\mu)\, z_k^{(3)}(\chi,a,\epsilon)~.
\end{equation}
Here $\mathcal{N}_k$, $z_k(\chi,\epsilon)$ and $z_k^{(7)}(\chi,\mu)$ are the same as in the $N=0$ case, see (\ref{vande})-(\ref{z7oddis}), while the 
contribution of the D($-1$)/D3 moduli is encoded in
    \begin{align}
        z_{2n}^{(3)} = \prod_{I=1}^n\prod_{u=1}^N \frac{\left[\left(\chi_I-\frac{\epsilon_3-\epsilon_4}{2}\right)^2-a_u^2\right] \left[\left(\chi_I+\frac{\epsilon_3-\epsilon_4}{2}\right)^2-a_u^2\right]}{\left[\left(\chi_I-\frac{\epsilon_1+\epsilon_2}{2}\right)^2-a_u^2\right] \left[\left(\chi_I+\frac{\epsilon_1+\epsilon_2}{2}\right)^2-a_u^2\right]}\label{z3eveis}
        \end{align}
for $k=2n$, and
\begin{align}
z_{2n+1}^{(3)} = z_{2n}^{(3)}\times \prod_{u=1}^N\frac{a_u^2 - \left(\frac{\epsilon_3-\epsilon_4}{2}\right)^2}{a_u^2 - \left(\frac{\epsilon_1 + \epsilon_2}{2}\right)^2} \label{z3oddis}
    \end{align}
for $k=2n+1$. The additional factor in (\ref{z3oddis}) originates from the zero weight in the vector representation of $\mathrm{SO}(2n+1)$. 

The integrals in (\ref{ZNinstsector}) are evaluated using the same prescription (\ref{prescription1}) as in the $N=0$ case, with the Coulomb parameters $a_u$ taken to be real. In addition to the poles in (\ref{poleseven}) and (\ref{polesodd}), already present at $N=0$, the D(--1)/D3 sector exhibits further poles at
\begin{align}
\chi_I=\frac{\epsilon_1+\epsilon_2}{2}\pm a_u~,
\end{align}
which introduce a dependence on the Coulomb parameters $a_u$, and hence on $N$, into the resulting $k$-instanton partition function.
 
\paragraph{Four- and eight-dimensional contributions:}
The instanton partition function (\ref{ZNinstsector}) receives contributions from all the moduli listed in Tables~\ref{table:mod} and \ref{table:mod2}, including those that describe D-instanton moving along the D7-branes away from the D3-branes. As a result, the free energy
\begin{equation}
    \label{cFtocZ}
        F(N) = \log Z(N)
\end{equation}
contains both terms proportional to the regularized super-volume $1/(\epsilon_1\epsilon_2\epsilon_3\epsilon_4)$ of the D7 world-volume and terms proportional to the regularized super-volume $1/(\epsilon_1\epsilon_2)$ of the D3 world-volume.

For $N=1$, the explicit evaluation through five instantons carried out in \cite{Billo:2010mg} showed that the former contributions are independent of $a$ and, in the flat-space limit, coincide with the eight-dimensional prepotential. The latter, in turn, reproduce the prepotential of the $\cN=2$ $\mathrm{SU}(2)$ gauge theory with four flavors, as obtained from the Seiberg-Witten curve (see Appendix~\ref{app:Sp1}). These results suggest that the free energy admits the decomposition
\begin{equation}
    \label{FNsplit}
        F(N) = F(0) + F_{\mathrm{inst}}(N)~,
\end{equation}
where $F(0)$ is the eight-dimensional free energy discussed in Section~\ref{subsec:8dpov}, while
$F_{\mathrm{inst}}(N)$ encodes the non-perturbative corrections to the D3-brane world-volume action, namely to the four-dimensional $\mathrm{Sp}(N)$ gauge theory. At the level of the partition function, the decomposition (\ref{FNsplit}) reads
\begin{equation}
    \label{ZNsplit}
        Z(N) = Z(0) \times Z_{\rm inst}(N)~.
\end{equation}

In \cite{Billo:2010mg}, the separation between the four- and eight-dimensional contributions was performed only in the flat-space limit $\epsilon_A\to0$, based on the singularity structure in the equivariant parameters $\epsilon_A$. At finite $\epsilon_A$, however, such a separation is not unique\,%
\footnote{Indeed, a term of the form $\epsilon_3\epsilon_4 f/(\epsilon_1\epsilon_2\epsilon_3\epsilon_4)$ can equally well be interpreted as a four-dimensional contribution $f/(\epsilon_1\epsilon_2)$. While this ambiguity does not affect the flat-space prepotentials, it is relevant for the sphere partition function, where all the $\epsilon_A$ are finite.}.
We therefore adopt (\ref{ZNsplit}), with $Z(0)$ given by the $N=0$ partition function in (\ref{Zinstsector}), as the \emph{definition} of the four-dimensional instanton partition function $Z_{\rm inst}(N)$ for arbitrary $N$ and finite $\epsilon_A$. As we will show below, this definition passes several non-trivial consistency checks and is the one we shall use in the localization of integrated correlators.

\section{\texorpdfstring{The $\mathrm{Sp}(N)$ matrix model and its instanton sector}{}}
\label{sec:matrixmodel}
When a $\mathcal{N}=2$ SYM theory is defined on a compact space $\mathcal{S}$, its partition function $\cZ$ can be computed using localization and takes the form \cite{Pestun:2007rz}
\begin{align}
\label{Zloc}
    \cZ=\int da ~ \rme^{-\frac{8\pi^2}{g_0^2}\,\tr a^2} \, \big|\cZ_{\mathrm{1-loop}}\,\cZ_{\mathrm{inst}}\big|^2 ~.
\end{align}
Here, $a$ is a matrix in the Lie algebra of the gauge group ($\mathfrak{sp}(N)$ in our case), $g_0$ is the YM coupling, $\cZ_{\mathrm{1-loop}}$ encodes the fluctuations around the localization locus, and $\cZ_{\mathrm{inst}}$ represents the non-perturbative instanton contributions. 
The precise form of $\cZ_{\mathrm{1-loop}}$ depends on both the matter content of the theory and the geometry of $\mathcal{S}$, which in the present work, we take to be an ellipsoid with squashing parameter $b$ \cite{Hama:2012bg}.

Both the 1-loop and instanton partition functions, $\cZ_{\mathrm{1\text{-}loop}}$ and $\cZ_{\mathrm{inst}}$, depend also on possible mass deformations of the matter hypermultiplets. In particular, we introduce masses $\mu_i$ ($i=1,\ldots,4$) for the four fundamental hypermultiplets and a mass $m$ for the antisymmetric hypermultiplet. We then probe the response of the theory to these deformations by taking derivatives of $\log \cZ$ with respect to $\mu_i$, $m$, and $b$. After differentiation, we set
\begin{align}
    \mu_i=0~,\quad m=0~,\quad b=1
    \label{vacuum}
\end{align}
thereby recovering the conformal massless theory on the round sphere. We also rescale the matrix $a$ according to
\begin{align}
    a\to a\,\widehat{g}_0\quad\mbox{with}\quad \widehat{g}_0=\frac{g_0}{2\sqrt{2}\pi}~,
    \label{g0hat}
\end{align}
so that the Gaussian term is canonically normalized.

With these conventions, following the procedure described in Appendix~H of \cite{DeLillo:2025stg}, the one-loop contribution can then be written as an interaction action,
\begin{align}
    \big|\cZ_{\mathrm{1-loop}}\big|^2=\rme^{-S_{\mathrm{int}}}
\end{align}
with
\begin{align}
    S_{\mathrm{int}}=S_{\mathrm{int}}^0+\Big(\sum_{i=1}^4\mu_i^2\Big)\mathcal{M}_{\mathrm{F}}+m^2\mathcal{M}_{\mathrm{A}}+
    (b-1)^2\mathcal{B}+\ldots
    \label{Sint}
\end{align}
where
\begin{align}
    S^0_{\mathrm{int}}=4\sum_{k=1}^\infty\frac{(-1)^{k+1}}{k+1}(2^{2k}-1)\,\zeta(2k+1)\,\widehat{g}_0^{2k+2}\,\tr a^{2k+2}
    \label{Sint0}
\end{align}
is the interaction action of the massless Sp($N$) matrix model on the round sphere \cite{Beccaria:2021vuc,Beccaria:2022kxy}. The quantities $\mathcal{M}_{\mathrm{F}}$, $\mathcal{M}_{\mathrm{A}}$ and $\mathcal{B}$ represent the quadratic deformations associated with the fundamental masses, the antisymmetric mass, and the squashing parameter, respectively\,%
\footnote{The ellipses in (\ref{Sint}) stand for terms of higher orders in the mass and squashing parameters.}. 
For example, up to an irrelevant  constant, we have
\begin{align}
\mathcal{M}_{\mathrm{F}}=\sum_{k=1}^\infty(-1)^k\;(2k+1)\,\zeta(2k+1)\, \widehat{g}_0^{2k}\,\tr a^{2k}~.
\label{MF}
\end{align}
Analogous expressions for the remaining terms in (\ref{Sint}), as well as for the higher-order contributions, can be found in Appendix~H of \cite{DeLillo:2025stg}. However, they will not be needed for the analysis below.

We now turn to the instanton contribution $\cZ_{\mathrm{inst}}$ in (\ref{Zloc}). As shown in the previous section using the explicit D-brane construction, the instanton partition function $Z(N)$ of the $\mathrm{Sp}(N)$ theory with one antisymmetric and four fundamental hypermultiplets receives contributions from additional gauge-neutral degrees of freedom, which do not belong to the four-dimensional gauge theory. Consequently, $Z(N)$ cannot be identified directly with the instanton partition function $\cZ_{\mathrm{inst}}$ entering the four-dimensional matrix model. To isolate the latter, one must remove the contribution of these extra degrees of freedom. This issue was also addressed in \cite{Behan:2023fqq,Chester:2025ssu}, where it was proposed that $\cZ_{\mathrm{inst}}$ is obtained by dividing $Z(N)$ by an $a$-independent factor, denoted there by $Z_{\mathrm{extra}}$:
\begin{align}
\cZ_{\mathrm{inst}}=\frac{Z(N)}{Z_{\mathrm{extra}}}~.
\label{ZinstandZextra}
\end{align}
The D-brane construction provides a natural way to identify this extra contribution,
because the gauge-neutral degrees of freedom admit a natural interpretation in terms of the D(--1)/D7-brane sector that survives in the absence of D3-branes. This observation leads us to identify the extra contribution with the instanton partition function evaluated at $N=0$:
\begin{align}
Z_{\mathrm{extra}}=Z(0)~.
\label{Zextradef}
\end{align}
This definition significantly differs from that proposed in \cite{Behan:2023fqq}, where $Z_{\mathrm{extra}}$ was inferred from an \emph{ad hoc} argument based on the relation between $\mathrm{Sp}(1)$ and $\mathrm{SU}(2)$, which was established only up to two instantons\,%
\footnote{In \cite{Behan:2023fqq}, $Z_{\mathrm{extra}}$ is defined in Eq.~(A.43). We have independently verified this expression through two instantons. However, a direct extension of their prescription to three instantons introduces a dependence on the Coulomb-branch parameter $a$, which cannot be eliminated in a natural way.}. By contrast, our proposal (\ref{Zextradef}) follows directly from the D-brane construction and yields an explicit expression for $Z_{\mathrm{extra}}$ at arbitrary instanton number, as can be seen from (\ref{ZNinstsector0}) and (\ref{ZNinstsector}). In the following, we provide several non-trivial checks of this identification.

Combining (\ref{ZinstandZextra}) and (\ref{Zextradef}), we obtain
\begin{align}
    \cZ_{\mathrm{inst}}=\frac{Z(N)}{Z(0)}~.
    \label{cZinst}
\end{align}
Using the decomposition (\ref{ZNsplit}), we see that the instanton contribution $\cZ_\mathrm{inst}$ entering the localization matrix integral is precisely the four-dimensional part $Z_{\mathrm{inst}}(N)$ of the D-instanton partition function. Moreover, since by definition $Z(0)$ is independent of the Coulomb-branch parameter $a$, it factors out of the matrix integral. We can therefore rewrite the full partition function of the matrix model as
\begin{align}
\cZ &=\int da ~ \rme^{-\tr a^2}\,\rme^{-S_{\mathrm{int}}}
\,\bigg|\frac{Z(N)}{Z(0)}\bigg|^2
\notag\\[1ex]
&=\bigg(\int da ~ \rme^{-\tr a^2}\,\rme^{-S_{\mathrm{int}}}\bigg)~
|Z(0)|^{-2}~
\frac{\displaystyle{\int da ~ \rme^{-\tr a^2}\,\rme^{-S_{\mathrm{int}}}
\,|Z(N)|^2}}
{\displaystyle{\int da ~ \rme^{-\tr a^2}\,\rme^{-S_{\mathrm{int}}}}}
\notag\\[1ex]
&=Z_{\mathrm{pert}}~\big|Z(0)\big|^{-2}
~\llangle |Z(N)|^2\rrangle~.
\label{Zloc1}
\end{align}
Here, $Z_{\mathrm{pert}}$ denotes the perturbative partition function of the $\mathrm{Sp}(N)$ matrix model with massive and squashing deformations, while $\llangle~\rrangle$ denotes the vacuum expectation value in this model.

It follows that the derivatives of $\log \cZ$ with respect to the mass and squashing parameters receive contributions from each of the three factors in (\ref{Zloc1}). For example,
\begin{align}
    \partial_m^2\partial_{\mu_i}^2\log \cZ \big|_{0}=\partial_m^2\partial_{\mu_i}^2\log Z_{\mathrm{pert}}\big|_{0}-
    \Big[\partial_m^2\partial_{\mu_i}^2\log Z(0)\big|_{0}+\mathrm{c.c.}\Big]+
    \partial_m^2\partial_{\mu_i}^2\log\llangle |Z(N)|^2\rrangle\big|_0
    \label{dlogZ}
\end{align}
where we recall that the notation $\big|_0$ indicates that, after differentiation, the deformation parameters are set to their background values (\ref{vacuum}). In the following two sections, we analyze the contributions arising from $Z(0)$ and $Z(N)$ respectively. 
The perturbative contributions encoded in $Z_{\mathrm{pert}}$ have already been studied in \cite{Behan:2023fqq,Chester:2025ssu,DeLillo:2025stg}, and thus we will not repeat that analysis here.

\section{Contributions from \texorpdfstring{$Z(0)$}{}}
\label{sec:Zextra}
In Section~\ref{subsec:8dpov}, we derived all the ingredients needed to construct the instanton partition function $Z(0)$ associated with the D(--1)/D7-brane system in the absence of D3-branes. In particular, the $k$-instanton contribution $Z_k(0)$ is given by (\ref{Zinstsector}). Specializing this expression to the first few instanton numbers, we obtain
\begin{subequations}
    \begin{align}
    Z_1(0)&=-\frac{\mathrm{Pf}\mu}{2\,\epsilon_1\epsilon_2\epsilon_3\epsilon_4}~,\\[2ex]
    Z_2(0)&=\frac{(\epsilon_1+\epsilon_2)(\epsilon_1+\epsilon_3)(\epsilon_2+\epsilon_3)}{2\,\epsilon_1\,\epsilon_2\,\epsilon_3\,\epsilon_4}\,\oint \frac{d\chi}{2\pi\ii}\,\frac{(\chi^2-\mu_1^2)(\chi^2-\mu_2^2)(\chi^2-\mu_3^2)(\chi^2-\mu_4^2)}{(4\chi^2-\epsilon_1^2)(4\chi^2-\epsilon_2^2)(4\chi^2-\epsilon_3^2)(4\chi^2-\epsilon_4^2)}~,\\[2ex]
    Z_3(0)&=-\frac{\mathrm{Pf}\mu\,\,(\epsilon_1+\epsilon_2)(\epsilon_1+\epsilon_3)(\epsilon_2+\epsilon_3)}{4\,\epsilon_1^2\,\epsilon_2^2\,\epsilon_3^2\,\epsilon_4^2}\!\oint \frac{d\chi}{2\pi\ii}\,\frac{(\chi^2-\mu_1^2)(\chi^2-\mu_2^2)(\chi^2-\mu_3^2)(\chi^2-\mu_4^2)}{(4\chi^2-\epsilon_1^2)(4\chi^2-\epsilon_2^2)(4\chi^2-\epsilon_3^2)(4\chi^2-\epsilon_4^2)}\notag\\[1ex]
    &\qquad\qquad\times~\frac{\chi^2\big[\chi^2-(\epsilon_1+\epsilon_2)^2\big]\big[\chi^2-(\epsilon_1+\epsilon_3)^2\big]\big[\chi^2-(\epsilon_2+\epsilon_3)^2\big]}{(\chi^2-\epsilon_1^2)(\chi^2-\epsilon_2^2)(\chi^2-\epsilon_3^2)(\chi^2-\epsilon_4^2)}~.
\end{align}
\label{Zk0}%
\end{subequations}
Expressions of a similar form, although increasingly involved, can be obtained at higher instanton numbers.

The contour integrals entering $Z_k(0)$ can be evaluated by means of the residue theorem using the Jeffrey-Kirwan prescription (\ref{prescription1}) which selects the poles in the upper half of the $\chi$-plane. While this procedure is conceptually straightforward, its computational complexity grows rapidly with the instanton number $k$. Nevertheless, we have succeeded in evaluating $Z_k(0)$ explicitly up to five instantons. The results can be conveniently presented in terms of the free energy $F(0)$ defined in (\ref{cf0cz0}), whose coefficients 
through five instantons are
\begin{subequations}
    \begin{align}
        F_1(0)&=-\frac{\mathrm{Pf}\mu}{2\,\epsilon_1\epsilon_2\epsilon_3\epsilon_4}~,\label{Fextra1}\\[3mm]
        F_2(0)&=-\frac{4 \sum_{i<j}\mu_i^2 \mu_j^2-\sum_i\mu_i^2\left(\epsilon_1^2+\epsilon_1 \epsilon_2 +\epsilon_2^2-\epsilon_3
   \epsilon_4\right)}{512\,\epsilon_1\epsilon_2\epsilon_3\epsilon_4}\notag\\[1ex]&\qquad~+\frac{\epsilon_3
   \epsilon_4\left(2 \epsilon_1^2+3 \epsilon_1\epsilon_2+2\epsilon_2^2-\epsilon_3\epsilon_4\right)-\left(\epsilon_1^2+\epsilon_1\,\epsilon_2 +\epsilon_2^2\right)^2}{2048\,\epsilon_1\epsilon_2\epsilon_3\epsilon_4}~,\\[3mm]
   F_3(0)&=-\frac{\mathrm{Pf}\mu}{384\,\epsilon_1\epsilon_2\epsilon_3\epsilon_4}~,\label{Fextra3}\\[3mm]
   F_4(0)&=-\frac{2\sum_i\mu_i^4+8 \sum_{i<j}\mu_i^2 \mu_j^2-3\sum_i\mu_i^2\left(\epsilon_1^2+\epsilon_1 \epsilon_2 +\epsilon_2^2-\epsilon_3
   \epsilon_4\right)}{262144\,\epsilon_1\epsilon_2\epsilon_3\epsilon_4}\notag\\[1ex]
   &\qquad~+\frac{3\epsilon_3
   \epsilon_4\left(2 \epsilon_1^2+3 \epsilon_1\epsilon_2+2\epsilon_2^2-\epsilon_3\epsilon_4\right)-3\left(\epsilon_1^2+\epsilon_1\,\epsilon_2 +\epsilon_2^2\right)^2}{1048576\,\epsilon_1\epsilon_2\epsilon_3\epsilon_4}~,\label{Fextra4}\\[3mm]
   F_5(0)&=-\frac{3\,\mathrm{Pf}\mu}{327680\,\epsilon_1\epsilon_2\epsilon_3\epsilon_4}~,\label{Fextra5}
    \end{align}
    \label{Fextras}%
\end{subequations}
where the constraint (\ref{sumepsi}) is understood throughout.

We observe that the numerical coefficients appearing in these expressions can be simplified by writing the instanton-counting parameter in terms of the rescaled gauge coupling introduced in (\ref{g}). Indeed, using $\tau_0=\theta_0/\pi+8\pi\ii/g_0^2$ and (\ref{g0hat}), we have
\begin{align}
    q_0=\rme^{\ii\,\theta_0}~\rme^{-\frac{1}{\widehat{g}_0^2}}=16 \,\rme^{\ii\,\theta_0}~\rme^{-\frac{1}{\widehat{g}^2}}\,\equiv\,16\, q~,
    \label{q0}
\end{align}
so that $F_k(0) \to 16^k\, F_k(0)$.
An important feature of the above results is that, at every instanton order considered, the coefficients $F_k(0)$ are proportional to $1/(\epsilon_1\epsilon_2\epsilon_3\epsilon_4)$. This is precisely the characteristic dependence expected for an eight-dimensional contribution associated with the D(--1)/D7-brane system.

From the explicit formulas (\ref{Fextras}), we can extract the dependence of the instanton free energy on the mass and squashing deformations. To this end, we simply have to write the equivariant parameters as in (\ref{mtoe3e4}) and (\ref{btoe1e2}). After this is done, we find
\begin{subequations}
    \begin{align}
    \partial_{\mu_i}^4\log Z(0)\big|_{0}&=-12\,q^4+\ldots~,\label{d4mui}\\[1ex]
    \partial_{\mu_i}^2\partial_{\mu_j}^2\log Z(0)\big|_{0}&=-8\,q^2-8\,q^4+\ldots~,\quad(i\neq j)\label{d2muid2muj}\\[1ex]
    \partial_{\mu_1}\partial_{\mu_2}\partial_{\mu_3}\partial_{\mu_4}\log Z(0)\big|_{0}&=-8\,q-\frac{32}{3}\,q^3-\frac{48}{5}\,q^5+\ldots~,\label{dmu1mu2mu3mu4}\\[1ex]
     \partial_m^2\partial_{\mu_i}\partial_{\mu_j}\log Z(0)\big|_{0}&=\delta_{ij}\big(6\,q^2+9\,q^4+\ldots\big)~,
    \label{dmuimujm2}\\[1ex]
    \partial_b^2\partial_{\mu_i}\partial_{\mu_j}\log Z(0)\big|_{0}&=-\delta_{ij}\big(2\,q^2+3\,q^4+\ldots\big)~,\label{dmuimujb2}
\end{align}
\label{derivatives}%
\end{subequations}
in perfect agreement with (\ref{d4muderivatives}) and (\ref{derivativesZ0mixedlead}).

These results extend the analysis of \cite{Behan:2023fqq} to higher instanton orders. In that work, the corresponding expressions were obtained from only up to two instantons\,%
\footnote{Our instanton-counting parameter $q$ corresponds to $q^{1/2}$ in \cite{Behan:2023fqq}.}, and are in complete agreement with our results at the orders where a comparison is possible\,%
\footnote{It is interesting to observe that, up to two instantons, the difference between $\log Z(0)$ and $\log Z_{\mathrm{extra}}$ obtained from Eq.~(A.43) of \cite{Behan:2023fqq} takes the form of the scheme ambiguity of the sphere free energy \cite{Chester:2020vyz}. Therefore, up to two instantons, the two definitions agree on all scheme-independent quartic derivatives. We thank D. Pavarini for pointing this out.}. However, the prescription proposed in \cite{Behan:2023fqq} does not provide a natural extension to higher instanton numbers and therefore cannot determine the coefficients at orders $q^3$ and beyond. By contrast, our construction applies at arbitrary instanton number and thus provides a systematic framework for testing the modular properties discussed in Section~\ref{sec:intro} beyond the first two orders. In particular, the explicit results (\ref{derivatives}) are non-trivial evidence for these properties through five instantons.

\section{Contributions from \texorpdfstring{$Z(N)$}{}}
\label{sec:ZADHM}
In this section, we analyze the contributions from $Z(N)$ in the large-$N$ limit. To keep the discussion as simple as possible, we begin with the mixed derivative 
\begin{align}
   \partial_m^2\partial_{\mu_i}^2\log\llangle |Z(N) |^2\rrangle\big|_0 ~,
   \label{d2mud2mZ}
\end{align}
and subsequently extend the analysis to other cases.

\subsection{\texorpdfstring{$\displaystyle{\partial_m^2\partial_{\mu_i}^2\log \llangle |Z(N)|^2 \rrangle\big|_0}$}{}}
Using the instanton expansion
\begin{align}
Z(N)=1+\sum_{k=1}^\infty q_0^k\,Z_k(N)~,
\end{align}
we find 
\begin{align}
   \log\llangle |Z(N)|^2\rrangle&=\Big(q_0\,\llangle Z_1(N)\rrangle+\mathrm{c.c.\Big)}+\Big(q_0^2\,\llangle Z_2(N)\rrangle-\frac{q_0^2}{2}\llangle Z_1(N)\rrangle^2+\mathrm{c.c.}\Big)\notag\\[1ex]
    &\quad+|q_0|^2\,\Big(\llangle |Z_1(N)|^2\rrangle-\big|\llangle Z_1(N)\rrangle\big|^2\Big)+\ldots
    \label{logZ2}
\end{align}
where the ellipsis denotes contributions from higher instanton sectors.
Since $Z_1(N)$, like all odd-instanton partition functions, is proportional to $\mathrm{Pf}\mu=\mu_1\mu_2\mu_3\mu_4$, it does not contribute to the mixed derivative $\partial_{\mu_i}^2\partial_m^2$ evaluated in the vacuum. Consequently, 
\begin{align}
    \partial_m^2\partial_{\mu_i}^2\log\llangle |Z(N)\big|^2\rrangle\big|_0=\Big(q_0^2\,\partial_m^2 \partial_{\mu_i}^2\llangle Z_2(N)\rrangle\big|_0+\mathrm{c.c.}\Big)+\ldots~.
    \label{d2d2log}
\end{align}
We now focus on the two-instanton contribution on the right-hand side.

Using the definition of the vacuum expectation value in the Sp($N$) matrix model with mass and squashing deformations given in (\ref{Zloc1}), we can express the mixed derivative of $\llangle Z_2(N)\rrangle$ in terms of correlators in the undeformed theory. Since both the matrix model action and the two-instanton partition function $Z_2(N)$ depend on $m$ and $\mu_i$ only through $m^2$ and $\mu_i^2$, all first derivatives with respect to these parameters vanish in the vacuum. We thus find
\begin{align}
    \partial_m^2 \partial_{\mu_i}^2\llangle Z_2(N)\rrangle\big|_0
    &=\big\langle \partial_m^2\partial_{\mu_i}^2Z_2(N)\big|_0\big\rangle\!-\big\langle \partial_{\mu_i}^2S_{\mathrm{int}}\big|_0\,\partial_m^2Z_2(N)\big|_0\big\rangle^{(c)}\!-
    \big\langle \partial_m^2S_{\mathrm{int}}\big|_0\,\partial_{\mu_i}^2 Z_2(N)\big|_0\big\rangle^{(c)}
\notag\\[1ex]
&\quad-\big\langle \partial_m^2\partial_{\mu_i}^2S_{\mathrm{int}}\big|_0\,Z_2(N)\big|_0\big\rangle^{(c)}+
    \big\langle \partial_m^2S_{\mathrm{int}}\big|_0\,\partial_{\mu_i}^2S_{\mathrm{int}}\big|_0\,Z_2(N)\big|_0\big\rangle^{(c)}
\label{d2md2muZ2final0}
\end{align}
where $\langle~\rangle$ denotes the vacuum expectation value in the massless matrix model on a round sphere, and the superscript $^{(c)}$ its connected part\,%
\footnote{We recall that $\langle A\,B\rangle^{(c)}\!\equiv\!\langle A\,B\rangle\!-\!\langle A\rangle \langle B\rangle$, and $\langle A\,B\,C\rangle^{(c)}\!\equiv\!\langle A\,B\,C\rangle\!-\!\langle A\rangle \langle B\,C\rangle\!-\!\langle B\rangle\langle A\,C\rangle\!-\!\langle C\rangle \langle A\,B\rangle\!+\!2\langle A\rangle\langle B\rangle \langle C\rangle$.}. 

To evaluate (\ref{d2md2muZ2final0}), we need the explicit expression of $Z_2(N)$. Using the $k=2$ building blocks defined in Section~\ref{sec:brane}, and implementing the rescaling (\ref{g0hat}), we obtain
\begin{align}
Z_2(N)=\frac{(\epsilon_1+\epsilon_2)(\epsilon_1+\epsilon_3)(\epsilon_2+\epsilon_3)}{2\,\epsilon_1\,\epsilon_2\,\epsilon_3\,\epsilon_4}\,\oint \frac{d\chi}{2\pi\ii}\,z_2(\chi)
\label{Z2int}
\end{align}
where
\begin{align}
z_2(\chi)&=\frac{(\chi^2-\mu_1^2)(\chi^2-\mu_2^2)(\chi^2-\mu_3^2)(\chi^2-\mu_4^2)}{(4\chi^2-\epsilon_1^2)(4\chi^2-\epsilon_2^2)(4\chi^2-\epsilon_3^2)(4\chi^2-\epsilon_4^2)}
\notag\\[1ex]
&\quad\times~\prod_{u=1}^N\frac{\left[\left(\chi-\frac{\epsilon_3-\epsilon_4}{2}\right)^2-\widehat{g}_0^2\,a_u^2\right] \left[\left(\chi+\frac{\epsilon_3-\epsilon_4}{2}\right)^2-\widehat{g}_0^2\,a_u^2\right]}{\left[\left(\chi-\frac{\epsilon_1+\epsilon_2}{2}\right)^2-\widehat{g}_0^2\,a_u^2\right] \left[\left(\chi+\frac{\epsilon_1+\epsilon_2}{2}\right)^2-\widehat{g}_0^2\,a_u^2\right]}~.
\label{z2chi}
\end{align}
Note that, upon specializing the equivariant parameters to their background values (\ref{mtoe3e4}) and (\ref{btoe1e2})\,%
\footnote{In the calculation of the mixed derivative $\partial_m^2\partial_{\mu_i}^2\big|_0$, the squashing parameter $b$ can be set to 1 from the outset.}, the prefactor in $Z_2(N)$ reduces to
\begin{align}
    \frac{(\epsilon_1+\epsilon_2)(\epsilon_1+\epsilon_3)(\epsilon_2+\epsilon_3)}{2\,\epsilon_1\,\epsilon_2\,\epsilon_3\,\epsilon_4}\to\frac{\ii\,m^2}{m^2+1}
    =\ii\,m^2+O\big(m^4\big)~.
    \label{prefactorm}
\end{align}
Thus, in the undeformed theory it vanishes.

In principle, the contour integral in (\ref{Z2int}) can be evaluated by the residue theorem using the same Jeffrey-Kirwan prescription adopted in Section~\ref{sec:Zextra} for $Z(0)$. Although this calculation is straightforward for small values of $N$, it quickly becomes computationally demanding as $N$ increases
(in Appendix~\ref{app:residues} we give some details on the residue calculations). Therefore, since our main interest is the large-$N$ analysis, we employ a different method that generalizes the approach of \cite{Chester:2019jas} for the $\mathcal{N}=2^*$ theory.

The key step is to introduce the quantity
\begin{align}
    J&= \sum_{u=1}^N \Bigg\{\log \bigg[\Big(\chi-\frac{\epsilon_3-\epsilon_4}{2} \Big)^2-\widehat{g}_0^2\,a_u^2\bigg]+
    \log \bigg[\Big(\chi+\frac{\epsilon_3-\epsilon_4}{2} \Big)^2-\widehat{g}_0^2\,a_u^2\bigg]\notag\\[1ex] &\qquad 
    -\log \bigg[\Big(\chi-\frac{\epsilon_1+\epsilon_2}{2} \Big)^2-\widehat{g}_0^2\,a_u^2\bigg]-\log \bigg[\Big(\chi+\frac{\epsilon_1+\epsilon_2}{2} \Big)^2-\widehat{g}_0^2\,a_u^2\bigg]\Bigg\}~,
    \label{Jdef}
\end{align}
in terms of which (\ref{z2chi}) can be rewritten as
\begin{align}
z_2(\chi)&=\frac{(\chi^2-\mu_1^2)(\chi^2-\mu_2^2)(\chi^2-\mu_3^2)(\chi^2-\mu_4^2)}{(4\chi^2-\epsilon_1^2)(4\chi^2-\epsilon_2^2)(4\chi^2-\epsilon_3^2)(4\chi^2-\epsilon_4^2)}\,\rme^J~.
\label{z2chi1}
\end{align}

The five terms on the right-hand side of (\ref{d2md2muZ2final0}) can now be expressed as contour integrals of the type
\begin{align}
    \oint\frac{d\chi}{2\pi\ii}\,f(\chi)\,\big\langle \rme^J\big\rangle\big|_0\qquad\mbox{or}\qquad
\oint\frac{d\chi}{2\pi\ii}\,f(\chi)\,\big\langle \mathcal{O}\,\rme^J\big\rangle^{(c)}\big|_0~,
\label{intfO}
\end{align}
where $f(\chi)$ is an appropriate function and $\mathcal{O}$ is an operator in the matrix model. 
In each case, $f(\chi)$ decays sufficiently rapidly as $\chi\to\infty$ for the contribution from the arc at infinity to vanish. We can therefore deform the integration contour onto the real axis. For the first type of integral, this gives
\begin{align}
    \int_{-\infty}^{+\infty}\!\frac{d\chi}{2\pi\ii}\,f(\chi)\,\big\langle \rme^J\big\rangle\big|_0
\end{align}
with an analogous expression for the second type in (\ref{intfO}).

We next apply the cumulant expansions
\begin{subequations}
\begin{align}
    \big\langle\rme^{J}\big\rangle&=\rme^{\langle J\rangle}\,\Big(1+\frac{1}{2}\,\big\langle
    J^2\big\rangle^{(c)}+\ldots\Big)~,\label{expJ}\\[2ex]
    \big\langle\mathcal{O}\,\rme^{J}\big\rangle^{(c)}&=\rme^{\langle J\rangle}\,\Big(\big\langle\mathcal{O}\,J\big\rangle^{(c)}+\frac{1}{2}\big\langle\mathcal{O}\,J^2\big\rangle^{(c)}+\ldots\Big)~,\label{d2SexpJ}
\end{align}%
\end{subequations}
and find that the integrands in (\ref{intfO}) become proportional to $\rme^{\langle J\rangle|_0}$. This factor plays a central role in the large-$N$ analysis below.

To see this, we first determine the large-$N$ behavior of $\langle J\rangle\big|_0$. Expanding (\ref{Jdef}) at small $\widehat{g}_0$, we find
\begin{align}
   \big\langle J\big\rangle&=N\log\frac{\big(\chi -\frac{\epsilon_3-\epsilon_4}{2}\big)^2\, \big(\chi +\frac{\epsilon_3-\epsilon_4}{2} \big)^2}{\big(\chi -\frac{\epsilon_1+\epsilon_2}{2} \big)^2 \,\big(\chi +\frac{\epsilon_1+\epsilon_2}{2} \big)^2}\label{vevJ}\\[1ex]
    &\quad-\sum_{k=1}^{\infty}\frac{\widehat{g}_0^{2k}\,\big\langle
    \tr a^{2k}\big\rangle}{2k}\Bigg[\frac{1}{\big(\chi-\frac{\epsilon_3-\epsilon_4}{2} \big)^{2k}}\!+\!\frac{1}{\big(\chi +\frac{\epsilon_3-\epsilon_4}{2} \big)^{2k}}\!-\!\frac{1}{\big(\chi -\frac{\epsilon_1+\epsilon_2}{2} \big)^{2k}}\!-\!\frac{1}{\big(\chi+\frac{\epsilon_1+\epsilon_2}{2} \big)^{2k}} \Bigg] ~.
 \notag
\end{align}
The trace expectation values have a standard large-$N$ expansion, whose leading and subleading terms are (see (\ref{vevtra2k}))
\begin{align}
\widehat{g}_0^{2k}\,\big\langle \tr a^{2k}\big\rangle =N^{k+1} \frac{C_k}{2^{k-1}}\,\widehat{g}^{2k}+N^k\frac{C_k}{2^{k}}(k+1)\,\widehat{g}^{2k}+O\big(N^{k-1}\big)~.
\label{vevtra2k0}
\end{align}
Here $C_k$ is the $k$-th Catalan number and $\widehat{g}=\frac{g}{2\sqrt{2}\pi}$, where $g$ is the effective coupling defined in (\ref{g}).
Using the identities
\begin{subequations}
    \begin{align}
\sum_{k=1}^\infty \frac{1}{k}\,C_k\,x^k&= -\frac{2}{1+\sqrt{1-4x}}-2 \log \left(1+\sqrt{1-4x}\right)+1+ 2 \log 2~,\\[1ex]
 \sum_{k=1}^\infty \frac{k+1}{k}\,C_k\,x^k&=-2\log\big(1+\sqrt{1-4x}\big)+2\log2~,
\end{align}
\end{subequations}
and substituting the background values of the equivariant parameters, after some algebra we obtain
\begin{align}
    \big\langle J\big\rangle\big|_0 ~\underset{N \rightarrow \infty}{\sim}~2A(\chi)
    -A(\chi -\ii)-A(\chi +\ii)
    \label{vevJ1}
\end{align}
where
\begin{align}
    A(x)=\frac{2Nx}{x+\sqrt{x^2-2N\widehat{g}^{\,2}}}+2N\log \Big(x+\sqrt{x^2-2N\widehat{g}^{\,2}}\,\Big)+\log\Big(\frac{x+\sqrt{x^2-2N\widehat{g}^{\,2}}}{x}\Big)~.
    \label{defA}
\end{align}

\begin{figure}[htbp]
\centering
\begin{tikzpicture}[
    scale=1.7,
    >=Stealth,
    realaxis/.style={blue!70!black,thick},
    vect/.style={
        red!75!black,
        thick,
        -{Stealth[length=2.4mm,width=1.8mm]}
    },
    branchcut/.style={
        red!75!black,
        thick,
        decorate,
        decoration={
            snake,
            amplitude=1.2pt,
            segment length=5pt
        }
    }
]

\draw[->,gray] (0,-1.05) -- (0,1.05)
    node[above,text=black] {$\scriptstyle{\operatorname{Im}(z)}$};

\draw[->,blue!70!black,line width=1.1pt] (-2.0,0) -- (2.0,0)
    node[right,text=black] {$\scriptstyle{\operatorname{Re}(z)}$};

\draw[->,thick,blue!70!black]
    (-1.55,0) -- (-1.25,0);
\draw[->,thick,blue!70!black]
    (-0.65,0) -- (-0.35,0);
\draw[->,thick,blue!70!black]
    (0.35,0) -- (0.65,0);
\draw[->,thick,blue!70!black]
    (1.20,0) -- (1.50,0);

\draw[thick] (-1,0.03) -- (-1,-0.03)
    node[below] {$-1$};
\draw[thick] (1,0.03) -- (1,-0.03)
    node[below] {$+1$};

\draw[branchcut] (-1,0.6) -- (1,0.6);
\draw[branchcut] (-1,-0.6) -- (1,-0.6);

\node[right] at (1.06,0.6) {$\scriptstyle{1+\frac{\ii}{\sqrt{2N}\widehat{g}}}$};
\node[left] at (-1.06,0.6) {$\scriptstyle{-1+\frac{\ii}{\sqrt{2N}\widehat{g}}}$};
\node[right] at (1.06,-0.6) {$\scriptstyle{1-\frac{\ii}{\sqrt{2N}\widehat{g}}}$};
\node[left] at (-1.06,-0.6) {$\scriptstyle{-1-\frac{\ii}{\sqrt{2N}\widehat{g}}}$};

\fill[black] (-1,0.6) circle (1pt);
\fill[black] (1,0.6) circle (1pt);
\fill[black] (-1,-0.6) circle (1pt);
\fill[black] (1,-0.6) circle (1pt);

\end{tikzpicture}
\caption{The square-root branch cuts of the functions $A\big(\sqrt{2N}\widehat{g}z + \ii\,\varepsilon\big)$. The upper cut is for $\varepsilon=-1$, the lower one for $\varepsilon=+1$. The integration path is along the real axis.}
\label{fig:cuts}
\end{figure}
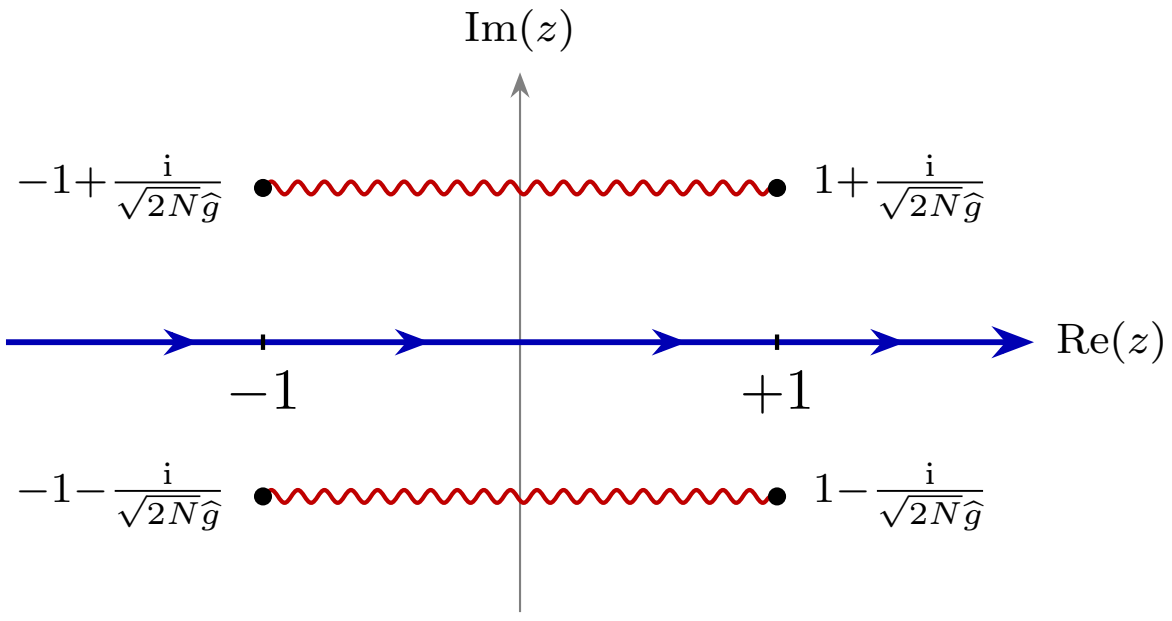

Following \cite{Chester:2019jas}, we rescale the integration variable according to
\begin{align}
  \chi=\sqrt{2N}\widehat{g}\,z~,
  \label{chiz}
\end{align}
so that the integration path becomes the real $z$-axis. In terms of this rescaled variable, (\ref{vevJ1}) reads
\begin{align}
   \big\langle J\big\rangle\big|_0 ~\underset{N \rightarrow \infty}{\sim}~2A\big(\sqrt{2N}\widehat{g}\,z\big)-A\big(\sqrt{2N}\widehat{g}\,z-\ii\big)-A\big(\sqrt{2N}\widehat{g}\,z+\ii\big)~.
   \label{J0A}
\end{align}
The large-$N$ behavior is extracted by expanding the last two terms of (\ref{J0A}). However, due to the presence of square-root branch cuts in $A$, this expansion is subtle. To keep track of the relevant branches, we consider
\begin{align}
    A\big(\sqrt{2N}\widehat{g}z + \ii\,\varepsilon\big)
    \label{Aepsilon}
\end{align}
with $\varepsilon=\pm 1$. From the definition (\ref{defA}), we see that this function has square-root branch points at\,%
\footnote{Since the integrand involves $\rme^{-A(\sqrt{2N}\widehat{g}z\pm\ii)}$, the logarithmic term in $A$ introduces no additional branch cuts and it is therefore sufficient to consider those associated with the square root.}
\begin{align}
    z=\pm1-\frac{\ii\,\varepsilon}{\sqrt{2N}\widehat{g}}~.
    \label{branch}
\end{align}
The corresponding branch cuts are shown in Fig.~\ref{fig:cuts}. 

As $N\to\infty$, these cuts approach the real axis from above or below, depending on the sign of $\varepsilon$. The integration path is therefore squeezed between the two cuts, and the branches of the square roots entering the integrands depend on the position of $z$ along the real axis. We provide a detailed analysis of this branch structure in Appendix~\ref{app:cuts} (see in particular (\ref{AlargeN1}), (\ref{AlargeN2}) and (\ref{AlargeN3})), where we show that
\begin{align}
\rme^{\langle J\rangle\big|_0}
~\underset{N\to\infty}{\sim}~\begin{cases}
    ~~\displaystyle{\rme^{\,\frac{2}{\widehat{g}^{\,2}}
\big(1-\frac{|z|}{|z^2-1|^{1/2}}\big)}}\,\Big[1+O\big(N^{-1}\big)\Big]\quad\,\mbox{for}~|z|>1~,\\[7mm]
    ~~\displaystyle{\rme^{
-\frac{4\sqrt{2N}}{\widehat{g}}
    \,\,|1-z^2|^{1/2}}}\quad~~~\mbox{for}~|z|<1~.
\end{cases}
\label{eJlargeN}
\end{align}

Substituting this result into the integrals above, we find that the contribution from the region $|z|<1$ is exponentially suppressed as $N\to\infty$ and can therefore be neglected. The leading contribution thus comes entirely from the region $|z|>1$. One can readily verify that in this region\,%
\footnote{The integration region can be extended to include $z=\pm1$, since the function in the first line of (\ref{eJlargeN}) vanishes at these endpoints.}, the $z$-integrals yield functions that are regular in $m^2$ around $m=0$. 
Since the prefactor of $Z_2(N)$ vanishes quadratically in $m$ (see (\ref{prefactorm})), we can therefore write, up to exponentially suppressed terms,
\begin{align}
    Z_2(N)\underset{N\to\infty}{\sim}m^2\,f_2(N,m)
    \label{Z2split}
\end{align}
where $f_2(N,m)$ exhibits power-law scaling as $N\to\infty$ and remains finite at $m=0$. It follows that in the large-$N$ limit a non-vanishing contribution at $m=0$ can arise only when two $m$-derivatives act on the prefactor of $Z_2(N)$. Accordingly, up to exponentially suppressed terms, (\ref{d2md2muZ2final0}) simplifies to
\begin{align}
\partial_m^2 \partial_{\mu_i}^2\llangle Z_2(N)\rrangle\big|_0~
\underset{N\to\infty}{\sim}
\big\langle \partial_m^2\partial_{\mu_i}^2 Z_2(N)\big|_0\big\rangle
-\big\langle \partial_{\mu_i}^2S_{\mathrm{int}}\big|_0\,\partial_m^2 Z_2(N)\big|_0\big\rangle^{(c)}~,
\label{d2md2muZ2final1}
\end{align}
where the $m$-derivatives are understood to act exclusively on the prefactor of $Z_2(N)$.

We now evaluate the large-$N$ behavior of the two terms on the right-hand side of (\ref{d2md2muZ2final1}), beginning with their leading-order (LO) contributions.

\subsubsection{The LO at large \texorpdfstring{$N$}{}}
From the definition of $Z_2(N)$ given in (\ref{Z2int}), we easily find
\begin{align}
    \big\langle \partial_m^2\partial_{\mu_i}^2 Z_2(N)\big|_0 \big\rangle~\underset{N \rightarrow \infty}{\sim}\,-4\,\ii\oint \frac{d\chi}{2\pi\ii}\,
\frac{\chi^6 \,\,
\langle \rme^{J}\rangle\big|_0}{(4\chi^2+1)^4}
\label{d2md2mu00}
\end{align}
where, for the reasons explained above, the $m$-derivatives acted on the prefactor of $Z_2(N)$. At LO, only the first term in the cumulant expansion (\ref{expJ}) contributes, so that we can replace $\langle \rme^{J}\rangle|_0$ with $\rme^{\langle J\rangle|_0}$.

The second term in (\ref{d2md2muZ2final1}) admits a similar representation. Indeed, taking into account that at LO only the first term in the cumulant expansion (\ref{d2SexpJ}) with $\mathcal{O}=\partial_{\mu_i}^2S_{\mathrm{int}}\big|_0$ contributes, we have
\begin{align}
    \big\langle \partial_{\mu_i}^2S_{\mathrm{int}}\big|_0\,\partial_m^2 Z_2(N)\big|_0\big\rangle^{(c)} & \underset{N \rightarrow \infty}{\sim} \,2\ii \oint\frac{d\chi}{2\pi\ii} \,\frac{\chi^8 \,\big\langle \partial_{\mu_i}^2S_{\mathrm{int}}\big|_0\,J\big|_0\big\rangle^{(c)}\,\rme^{\langle J \rangle|_0}}{(4\chi^2+1)^4}
~.
\label{secondterm1a}
\end{align}
Altogether we find
\begin{align}
    \partial_m^2 \partial_{\mu_i}^2\llangle Z_2(N)\rrangle\big|_0~&\underset{N \rightarrow \infty}{\sim} 
    -2\ii\oint\frac{d\chi}{2\pi\ii}\,\frac{\chi^6\,\Big(2+\chi^2\,\big\langle \partial_{\mu_i}^2S_{\mathrm{int}}\big|_0\,J\big|_0\big\rangle^{(c)}\Big)\,\rme^{\langle J \rangle|_0}}{(4\chi^2+1)^4}\notag\\[1ex]
    &\underset{N \rightarrow \infty}{\sim} -\frac{2\big(\sqrt{2N}\widehat{g}\big)^7}{\pi}\int_{|z|\geq 1}\!\!dz\,\,\frac{z^6\,\Big(1+N\,\widehat{g}^{\,2}z^2\,\big\langle \partial_{\mu_i}^2S_{\mathrm{int}}\big|_0\,J\big|_0\big\rangle^{(c)}\Big)\,\rme^{\langle J \rangle|_0}}{(8N\,\widehat{g}^{\,2}z^2+1)^4}
\label{d2md2muZ2comb}
\end{align}
where, in the second line, after introducing the rescaled variable $z$ according to (\ref{chiz}), we have removed from the integration domain the region $|z|<1$ since there the factor $\rme^{\langle J \rangle|_0}$ is exponentially suppressed in the large-$N$ limit.

To obtain the explicit expression of the LO behavior, we have to expand the right-hand side for large-$N$. The expansion of the factor $\rme^{\langle J \rangle|_0}$ was already given in
(\ref{eJlargeN}). The remaining ingredient is the large-$N$ expansion of $\langle \partial_{\mu_i}^2S_{\mathrm{int}}\big|_0\,J\big|_0\rangle^{(c)}$. This is derived in 
Appendix~\ref{app:vevSJ} where we show that
\begin{align}
    \big\langle \partial_{\mu_i}^2S_{\mathrm{int}}\big|_0\,J\big|_0\big\rangle^{(c)}
    =\frac{1}{N\widehat{g}^{\,2} z^2}\bigg(\frac{|z|^3}{|z^2-1|^{3/2}}-1 \bigg)+O\big(N^{-2}\big)\qquad \mbox{for}~~|z|>1~.
\end{align}
Inserting this expression into (\ref{d2md2muZ2comb}) and retaining only the LO terms as $N\to\infty$, we readily obtain
\begin{align}
    \partial_m^2 \partial_{\mu_i}^2\llangle Z_2(N)\rrangle\big|_0^\LO\,=
   - \frac{1}{128\,\pi\,\sqrt{2N}\widehat{g}}\,
    \int_{|z|\geq 1}\!dz\,\,\frac{|z|}{|z^2-1|^{3/2}}
    ~\rme^{\frac{2}{\widehat{g}^{\,2}}
\big(1-\frac{|z|}{|z^2-1|^{1/2}}\big)}~.
\label{d2md2muZ2comb3}
\end{align}

\begin{figure}[htbp]
\centering
\begin{tikzpicture}[
    scale=1.7,
    >=Stealth,
    realaxis/.style={blue!70!black,thick},
    vect/.style={
        red!75!black,
        thick,
        -{Stealth[length=2.4mm,width=1.8mm]}
    },
    branchcut/.style={
        red!75!black,
        thick,
        decorate,
        decoration={
            snake,
            amplitude=1.2pt,
            segment length=5pt
        }
    }
]
\draw[->,gray] (-1.6,0) -- (1.7,0)
    node[right,text=black] {$\scriptstyle{\operatorname{Re}(z)}$};
\draw[->,gray] (0,-0.2) -- (0,1.35)
    node[above,text=black] {$\scriptstyle{\operatorname{Im}(z)}$};

\draw[branchcut] (-1,0.7) -- (1,0.7);
\node[right] at (1.08,0.7) {$\scriptstyle{1+\frac{\ii}{\sqrt{2N}\widehat{g}}}$};
\node[left] at (-1.08,0.7) {$\scriptstyle{-1+\frac{\ii}{\sqrt{2N}\widehat{g}}}$};

\draw[blue!70!black,line width=1.1pt]
    (-1,0) -- (1,0) -- (1,0.9)
    -- (-1,0.9) -- cycle;

\draw[->,thick,blue!70!black]
    (-0.65,0) -- (-0.35,0);
\node[below,blue!70!black] at (0.2,-0.02)
    {$\Gamma_1$};

\draw[->,thick,blue!70!black]
    (1,0.25) -- (1,0.55);
\node[right,blue!70!black] at (1.04,0.25)
    {$\Gamma_2$};

\draw[->,thick,blue!70!black]
    (0.65,0.9) -- (0.35,0.9);
\node[above,blue!70!black] at (-0.2,0.9)
    {$\Gamma_3$};

\draw[->,thick,blue!70!black]
    (-1,0.55) -- (-1,0.25);
\node[left,blue!70!black] at (-1.04,0.25)
    {$\Gamma_4$};

\draw[thick] (-1,0.03) -- (-1,-0.03)
    node[below] {$-1$};
\draw[thick] (1,0.03) -- (1,-0.03)
    node[below] {$+1$};

\fill[black] (-1,0.7) circle (1pt);
\fill[black] (1,0.7) circle (1pt);
\end{tikzpicture}
\caption{The integration contour on the real axis shown in Fig.~\ref{fig:cuts} can be deformed into a rectangular path with segments $\Gamma_1,\ldots,\Gamma_4$.}
\label{fig:rectangle}
\end{figure}
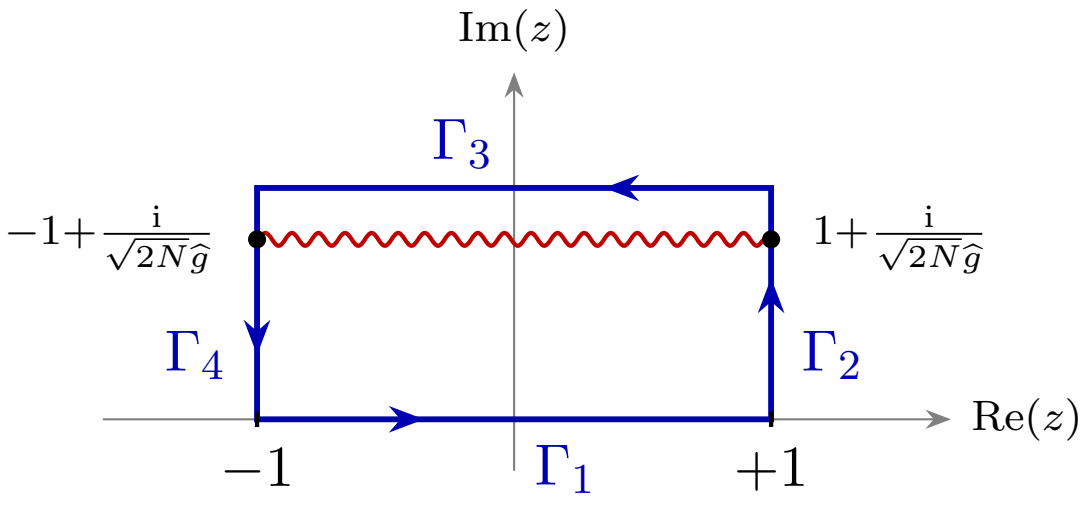

It is instructive to interpret this result by deforming instead the integration contour of (\ref{d2md2mu00}) into a rectangular path with segments $\Gamma_1,\ldots,\Gamma_4$, as illustrated in Fig.~\ref{fig:rectangle}. 
\noindent
The contribution from $\Gamma_1$ is exponentially suppressed, as follows from (\ref{eJlargeN}). The contributions from the vertical segments $\Gamma_2$ and $\Gamma_4$ are likewise negligible since their lengths vanish in the large-$N$ limit. Consequently, the result comes entirely from $\Gamma_3$, which runs above the upper branch cut. Along this segment, the integrand is not exponentially suppressed, and its contribution reproduces (\ref{d2md2muZ2comb3}). We observe that the analysis of \cite{Behan:2023fqq}, which concluded that the two-instanton partition function only yields exponentially suppressed terms, appears to miss this type of contribution.

Exploiting the parity of the integrand, we can rewrite (\ref{d2md2muZ2comb3}) as
\begin{align}
    \partial_m^2 \partial_{\mu_i}^2\llangle Z_2(N)\rrangle\big|_0^\LO\,=
   - \frac{\rme^{\frac{2}{\widehat{g}^{\,2}}}}{64\,\pi\,\sqrt{2N}\widehat{g}}\,
    \int_{1}^{\infty}\!dz\,\frac{z}{(z^2-1)^{3/2}}
    ~\rme^{-\frac{2}{\widehat{g}^{\,2}}
\frac{z}{\sqrt{z^2-1}}}~.
\label{final1}
\end{align}
Furthermore, introducing the change of variables
\begin{align}
    \cosh u=\frac{z}{\sqrt{z^2-1}}\quad\Rightarrow\quad du=\frac{dz}{1-z^2}~,
    \label{uz}
\end{align}
we obtain
\begin{align}
    \partial_m^2 \partial_{\mu_i}^2\llangle Z_2(N)\rrangle\big|_0^\LO\,&=
    -\frac{\rme^{\frac{2}{\widehat{g}^{2}}}}{64\,\pi\,\sqrt{2N}\widehat{g}}\,\int_{0}^{\infty}\!\!du\,\,\cosh u
~\rme^{-\frac{2}{\widehat{g}^{2}}\cosh u}
=-\frac{\rme^{\frac{2}{\widehat{g}^{2}}}\,K_1\big(\frac{2}{\widehat{g}^{\,2}}\big)}{64\,\pi\,\sqrt{2N}\widehat{g}}~,
\label{final1a}
\end{align}
where we used the integral representation of the modified Bessel functions of the second kind,
\begin{align}
    K_\alpha(x)=\int_0^\infty\!\!du~\cosh(\alpha u)\,\rme^{-x\,\cosh u}~.
    \label{Bessel}
\end{align}

Inserting this result in (\ref{d2d2log}), we can thus conclude that
\begin{align}
    \partial_m^2\partial_{\mu_i}^2\log\llangle |Z(N)\big|^2\rrangle |_0^\LO=-\frac{1}{N^{1/2}}\Bigg\{\frac{\rme^{\frac{2}{\widehat{g}^{2}}}K_1\big(\frac{2}{\widehat{g}^{\,2}}\big)}{64\sqrt{2}\,\pi\,\widehat{g}}\,q_0^2+O\big(q_0^4\big)+ \mathrm{c.c.}\Bigg\}~.
    \label{planarfinal}
\end{align}
Expressing $q_0$ in terms of the effective instanton counting parameter $q$ as in (\ref{q0}), we see that (\ref{planarfinal}) is in perfect agreement with the prediction obtained from the Eisenstein series $E(\frac{3}{2};\tau,\bar\tau)$ at order $N^{-1/2}$ in (\ref{dmudmZ}), as shown in (\ref{mumsub}).

\subsubsection{The NLO at large \texorpdfstring{$N$}{}}
\label{subleading}
We now determine the corrections to (\ref{planarfinal}) at the next-to-leading-order (NLO) in the large-$N$ expansion. The integral representation (\ref{d2md2muZ2comb}) remains valid at this order. Indeed, the cumulant expansions (\ref{expJ}) and (\ref{d2SexpJ}) can still be truncated to their first terms, since contributions involving connected correlators with two or more insertions of $J$ are subleading beyond NLO. Thus, the NLO result can be obtained by expanding the integrand of (\ref{d2md2muZ2comb}) through one additional order in $1/N$.

The first ingredient is then the expansion of $\langle J\big\rangle|_0$ to NLO in the region $|z|>1$. This is derived in Appendix~\ref{app:cuts}, where we show that (see (\ref{ANLOapp}))
\begin{align}
   \big\langle J\big\rangle\big|_0 ~\underset{N \rightarrow \infty}{\sim}&~\frac{2}{\widehat{g}^{\,2}}
\Big(1-\frac{|z|}{|z^2-1|^{1/2}}\Big)+\frac{1}{N}\bigg\{\frac{1}{4\widehat{g}^{\,4}}\,\frac{|z|}{|z^2-1|^{5/2}}-\frac{1}{2\widehat{g}^{\,2}z^2}\Big[\frac{|z|^3}{|z^2-1|^{3/2}}-1\Big]\bigg\}\notag\\[1ex]&\quad+O\big(N^{-2}\big)~.
   \label{J0subleading}
\end{align}
The LO term reproduces the result already used in the previous subsection, while the terms of order $1/N$ provide the required NLO corrections.

We next consider the connected correlator $\big\langle \partial_{\mu_i}^2S_{\mathrm{int}}\big|_0\,J\big|_0\big\rangle^{(c)}$. For $|z|>1$, its large-$N$ expansion through order $N^{-2}$ is derived in Appendix~\ref{app:vevSJ}, where we obtain (see (\ref{eq:SJ-final0app}))
\begin{align}
    \big\langle
    \partial_{\mu_i}^2S_{\mathrm{int}}\big|_0\,J\big|_0
    \big\rangle^{(c)}
    ~\underset{N\to\infty}{\sim}~&
    \frac{1}{N\widehat{g}^{\,2}z^2}
    \bigg(
    \frac{|z|^3}{|z^2-1|^{3/2}}-1
    \bigg)
    \notag\\[2mm]
    &~~
    +\frac{1}{N^2}\bigg(\frac{3|z|}
    {4\widehat{g}^{\,2}|z^2-1|^{5/2}}
    -\frac{3|z|+2|z|^3)}
    {8\widehat{g}^{\,4}|z^2-1|^{7/2}}
    \bigg)+O\big(N^{-3}\big)~.
    \label{eq:SJ-final0}
\end{align}
The leading term was already used in deriving the LO result, while the term of order $N^{-2}$ provides the subleading correction.

We now have all ingredients needed to find the NLO contribution to $\partial_m^2 \partial_{\mu_i}^2\llangle Z_2(N)\rrangle\big|_0$. Expanding (\ref{d2md2muZ2comb}) at large $N$ and retaining the terms of order $N^{-3/2}$, after some algebra we get
\begin{align}
    \partial_m^2 \partial_{\mu_i}^2\llangle Z_2(N)\rrangle\big|_0^\NLO &=
    - \frac{\rme^{\frac{2}{\widehat{g}^{\,2}}}}{64\,\pi\,(2N)^{3/2}\,\widehat{g}}\,
    \int_{+1}^{+\infty}\!dz\,\bigg[\frac{z^2}{2\widehat{g}^{\,4}\,(z^2-1)^4}-\frac{z^2}{\widehat{g}^{\,2}\,(z^2-1)^{3}}\notag\\[1ex]
    &\qquad\qquad+\frac{3z}{2(z^2-1)^{5/2}}-\frac{3z+2z^3}{4\widehat{g}^{\,2}\,(z^2-1)^{7/2}}\bigg] 
    ~\rme^{-\frac{2}{\widehat{g}^{\,2}}
\frac{z}{\sqrt{z^2-1}}}~.
\label{NLO1}
\end{align}
The four integrals in (\ref{NLO1}) can be evaluated using the change of variables (\ref{uz}) and the Bessel-function representation (\ref{Bessel}).
This yields
\begin{subequations}
\begin{align}
  \mathcal{I}_1&\,\equiv\, \int_{+1}^{+\infty}\!dz\,\frac{z^2}{2\widehat{g}^{\,4}\,(z^2-1)^4}~\rme^{-\frac{2}{\widehat{g}^{\,2}}
\frac{z}{\sqrt{z^2-1}}}\,=\,\frac{3}{8}\,K_2\Big(\frac{2}{\widehat{g}^{\,2}}\Big)+\frac{15}{16}\,\widehat{g}^{\,2}\,K_3\Big(\frac{2}{\widehat{g}^{\,2}}\Big)~,\\[1ex]
  \mathcal{I}_2&\,\equiv\, -\int_{+1}^{+\infty}\!dz\,\frac{z^2}{\widehat{g}^{\,2}\,(z^2-1)^{3}}~\rme^{-\frac{2}{\widehat{g}^{\,2}}
\frac{z}{\sqrt{z^2-1}}}\,=\,-\frac{1}{2}\,K_1\Big(\frac{2}{\widehat{g}^{\,2}}\Big)-\frac{3}{4}\,\widehat{g}^{\,2}\,K_2\Big(\frac{2}{\widehat{g}^{\,2}}\Big)~,\\[1ex]
  \mathcal{I}_3&\,\equiv\, \int_{+1}^{+\infty}\!dz\,\frac{3z}{2(z^2-1)^{5/2}}~\rme^{-\frac{2}{\widehat{g}^{\,2}}
\frac{z}{\sqrt{z^2-1}}}\,=\,\frac{3}{4}\,\widehat{g}^{\,2}\,K_2\Big(\frac{2}{\widehat{g}^{\,2}}\Big)~,\\[1ex]
\mathcal{I}_4&\,\equiv\, -\int_{+1}^{+\infty}\!dz\,\frac{3z+2z^3}{4\widehat{g}^{\,2}\,(z^2-1)^{7/2}}~\rme^{-\frac{2}{\widehat{g}^{\,2}}
\frac{z}{\sqrt{z^2-1}}}\,=\,-\frac{1}{4}\,K_2\Big(\frac{2}{\widehat{g}^{\,2}}\Big)-\frac{15}{16}\,\widehat{g}^{\,2}\,K_3\Big(\frac{2}{\widehat{g}^{\,2}}\Big)~.
\end{align}
\label{integrals}%
\end{subequations}
Remarkably, all terms with an explicit dependence on $\widehat{g}$ cancel in the sum, leaving
\begin{align}
    \mathcal{I}_1+\mathcal{I}_2+\mathcal{I}_3+\mathcal{I}_4=-\frac{1}{2}\bigg[K_1\Big(\frac{2}{\widehat{g}^{\,2}}\Big)-\frac{1}{4}K_2\Big(\frac{2}{\widehat{g}^{\,2}}\Big)\bigg]~.
\end{align}
Using this result in (\ref{NLO1}), we finally obtain
\begin{align}
    \partial_m^2 \partial_{\mu_i}^2\llangle Z_2(N)\rrangle\big|_0^\NLO &=
    \frac{\rme^{\frac{2}{\widehat{g}^{\,2}}}\Big[K_1\big(\frac{2}{\widehat{g}^{\,2}}\big)-\frac{1}{4}K_2\big(\frac{2}{\widehat{g}^{\,2}}\big)\Big]}{128\,\pi\,(2N)^{3/2}\,\widehat{g}}~.
\label{NLOfinal}
\end{align}
From this and (\ref{d2d2log}), it follows that
\begin{align}
    \partial_m^2\partial_{\mu_i}^2\log\llangle |Z(N)\big|^2\rrangle |_0^\NLO=\frac{1}{N^{3/2}}\Bigg\{\frac{\rme^{\frac{2}{\widehat{g}^{2}}}\Big[K_1\big(\frac{2}{\widehat{g}^{\,2}}\big)-\frac{1}{4}K_2\big(\frac{2}{\widehat{g}^{\,2}}\big)\Big]}{256\sqrt{2}\,\pi\,\widehat{g}}\,q_0^2 +O\big(q^4_0\big)+\mathrm{c.c.}\Bigg\}~.
    \label{NLOfinal1}
\end{align}
Expressing $q_0$ in terms of $q$ as in (\ref{q0}), we see that this two-instanton result is in perfect agreement with the prediction obtained from the combination of the Eisenstein series $E(\frac{3}{2};\tau,\bar\tau)$ and $E(\frac{5}{2};\tau,\bar\tau)$ at order $N^{-3/2}$ in (\ref{dmudmZ}), as shown in
(\ref{mumsub}).

\subsection{\texorpdfstring{$\displaystyle{\partial_b^2\partial_{\mu_i}^2\log\llangle |Z(N)|^2\rrangle\big|_0}$}{}}
We now consider the mixed derivatives involving the squashing parameter $b$, namely
\begin{align}
   \partial_b^2\partial_{\mu_i}^2\log\llangle |Z(N)|^2\rrangle\big|_0~.
   \label{d2bd2mZ}
\end{align}
Upon computing these derivatives, we find the same expression as in (\ref{d2md2muZ2final0}), with $m$ replaced everywhere by $b$. This follows from the fact that, just as for the first derivatives with respect to $m$, the first derivatives of both $Z_2(N)$ and $S_{\mathrm{int}}$ with respect to $b$ vanish when $m=0$ and $b=1$. Consequently, only the second derivatives with respect to $b$ contribute. 

Since the mass parameter does not enter this calculation, we can set $m=0$ throughout.
With this choice, the prefactor of $Z_2(N)$ becomes
\begin{align}
    \frac{(\epsilon_1+\epsilon_2)(\epsilon_1+\epsilon_3)(\epsilon_2+\epsilon_3)}{2\,\epsilon_1\,\epsilon_2\,\epsilon_3\,\epsilon_4}\to\frac{\ii\,(b+1)^2\,(b-1)^2}{2b\,(b^2+1)}=\ii\,(b-1)^2+O\big((b-1)^3\big)~.
    \label{prefactorb}
\end{align}
In the large-$N$ limit, after neglecting the exponentially suppressed contributions from the $|z|<1$ region, a non-vanishing result at $b=1$ is obtained only when the two $b$-derivatives act on this prefactor. The situation is therefore entirely analogous to the one encountered for derivatives with respect to $m$. Hence, when $N\to\infty$ we have
\begin{align}
    \partial_b^2 \partial_{\mu_i}^2\llangle Z_2(N)\rrangle\big|_0
    =
    \partial_m^2 \partial_{\mu_i}^2\llangle Z_2(N)\rrangle\big|_0~,
\end{align}
up to exponentially suppressed contributions,

It then follows that the LO and NLO results, given in (\ref{final1a}) and (\ref{NLOfinal}) respectively, also reproduce the two-instanton predictions from the Eisenstein series at orders $N^{-1/2}$ and $N^{-3/2}$ in the mixed derivative 
$\partial_b^2\partial_{\mu_i}^2\log\llangle |Z(N)|^2\rrangle\big|_0$, in agreement with (\ref{dmudbZ}) and (\ref{mumsub}).

\subsection{\texorpdfstring{Derivatives of $\displaystyle{\log\llangle |Z(N)|^2\rrangle}$ with respect to the fundamental masses}{}}
We finally consider the fourth derivatives with respect to the fundamental masses. There are three cases to distinguish: $\partial_{\mu_i}^4$,
$\partial_{\mu_i}^2\partial_{\mu_j}^2$ (with $i\not=j$), and $\partial_{\mu_1}\partial_{\mu_2}\partial_{\mu_3}\partial_{\mu_4}$. 

For the first two cases the one-instanton partition function $Z_1(N)$ does not contribute, since it is proportional to $\mathrm{Pf}\mu$. Thus, we have
\begin{subequations}
    \begin{align}
    \partial_{\mu_i}^4\log\llangle |Z(N) |^2\rrangle\big|_0&=\Big(q_0^2\,\partial_{\mu_i}^4\llangle Z_2(N)\rrangle\big|_0+\mathrm{c.c.}\Big)+\ldots~,\label{d4mu}\\[1ex]
    \partial_{\mu_i}^2\partial_{\mu_j}^2\log\llangle |Z(N)|^2\rrangle\big|_0&=\Big(q_0^2\,\partial_{\mu_i}^2\partial_{\mu_j}^2\llangle Z_2(N)\rrangle\big|_0+\mathrm{c.c.}\Big)+\ldots~.\label{d2mud2mu}
\end{align}
\label{d4mud2mud2mulog}%
\end{subequations}
In the large-$N$ limit, the two-instanton partition function $Z_2(N)$ vanishes at $m=0$ and $b=1$, up to exponentially suppressed contributions. This follows from the vanishing of its prefactor at these values (see (\ref{prefactorm}) and (\ref{prefactorb})) and the fact that there are no derivatives with respect to $m$ or $b$ to compensate. Consequently, within the two-instanton approximation, we find
\begin{align}
    \partial_{\mu_i}^4\log\llangle |Z(N)|^2\rrangle\big|_0
    =\partial_{\mu_i}^2\partial_{\mu_j}^2\log\llangle |Z(N)|^2\rrangle\big|_0=0~,
\end{align}
up to exponentially suppressed corrections when $N\to\infty$.

It remains to consider the derivative with respect to all four fundamental masses. In this case,
\begin{align}
    \partial_{\mu_1}\partial_{\mu_2}\partial_{\mu_3}\partial_{\mu_4}\log\llangle |Z(N)|^2\rrangle\big|_0&=
    \Big(q_0\,\partial_{\mu_1}\partial_{\mu_2}\partial_{\mu_3}\partial_{\mu_4}\llangle Z_1(N)\rrangle\big|_0+\mathrm{c.c.}\Big)+\ldots~.
    \label{dmu1234}
\end{align}
Here, the one-instanton partition function $Z_1(N)$ provides the contribution, whereas the two-instanton correction $Z_2(N)$ vanishes identically in this case. The large-$N$ behavior of the one-instanton partition function was studied in \cite{Behan:2023fqq}, where it was shown to vanish up to exponentially suppressed terms. We therefore conclude that, in the two-instanton approximation,
\begin{align}
   \partial_{\mu_1}\partial_{\mu_2}\partial_{\mu_3}\partial_{\mu_4}\log\llangle |Z(N)|^2\rrangle\big|_0
    =0~,
\end{align}
up to exponentially suppressed corrections as $N\to\infty$.

Thus, all three classes of fourth derivatives considered above vanish in the large-$N$ limit, up to exponentially suppressed terms. This is in agreement with the results reported in (\ref{derivativestheta}).

\section{Conclusions}
\label{sec:conc}
In this work, we have studied instanton contributions to integrated correlators in the $\mathcal{N}=2$ superconformal $\mathrm{Sp}(N)$ gauge theory with one antisymmetric and four fundamental hypermultiplets. Using its D-brane realization, we have identified an additional eight-dimensional contribution to the instanton partition function arising from D-instantons bound to the D7-branes. By factoring out this contribution, we have obtained a prescription for extracting the four-dimensional instanton partition function at arbitrary instanton number. Applying this prescription, we have found agreement with the conjectured $\mathrm{SL}(2,\mathbb{Z})$-covariant expressions through five instantons at leading order in $1/N$, and verified the two-instanton contributions at orders $N^{-1/2}$ and $N^{-3/2}$ for correlators involving the antisymmetric hypermultiplet mass and the squashing parameter. These results provide non-perturbative tests of the modular predictions and a framework for investigating instanton effects in $\mathcal{N}=2$ theories with flavor degrees of freedom in the large-$N$ limit. It would be interesting to extend this analysis to higher instanton numbers and to further orders in the large-$N$ expansion, as well as to investigate whether the same structure applies to other gauge theories with similar D-brane realizations.

\acknowledgments

We thank Zhihao Duan and Congkao Wen for collaboration on related problems, and for many fruitful and enlightening discussions
throughout the whole project. We also thank Alessandro Pini for several discussions, and Shai Chester and Daniele Pavarini for correspondence.

This research is partially supported by the INFN project ST\&FI “String Theory \& Fundamental Interactions”. 
FG is supported by the Italian Ministry of University and Research (MUR) under the FIS grant BootBeyond (CUP: D53C24005470001).

\paragraph{Statement on the use of AI:} The ideas, the interpretations, the calculations and the drafting of this paper are of entirely human origin. AI has been used exclusively to check some calculations and produce figures and for copy-editing. The authors take full responsibility of the scientific content of the paper.

\appendix

\section{Special functions}
\label{app: special}

In this appendix we collect the definitions and conventions for the Jacobi $\theta$-functions $\theta_{2,3,4}(\tau)$ and the non-holomorphic Eisenstein series $E(s;\tau,\bar{\tau})$ used throughout the paper.

\paragraph{Jacobi $\theta$-functions:} Using $q= \mathrm{e}^{\ii \pi \tau}$, the Jacobi $\theta$-functions admit the following representation:
\begin{subequations}
\begin{align}
\theta_2(\tau)&=2\,q^{\frac{1}{4}}\,\prod_{n=1}^\infty \big(1-q^{2n}\big) \big(1+q^{2n}\big)^2~,\\
\theta_3(\tau)&=\prod_{n=1}^\infty \big(1-q^{2n}\big) \big(1+q^{2n-1}\big)^2~,\\
\theta_4(\tau)&=\prod_{n=1}^\infty \big(1-q^{2n}\big) \big(1-q^{2n-1}\big)^2~.
\end{align}
\end{subequations}

\paragraph{Non-holomorphic Eisenstein series:} The non-holomorphic Eisenstein series $E(s;\tau,\bar{\tau})$ can be defined by the lattice sum
\begin{align}
E(s;\tau,\bar{\tau}) = \frac{1}{\pi^s} \sum_{(m,n)\neq(0,0)} \frac{\tau_2^s}{|m+n\tau|^{2s}}~.
\end{align}
At $s=1$, this expression requires regularization, hence we adopt the prescription
\begin{align}
E(1;\tau,\bar{\tau}) \equiv \lim_{s\to1} \left[ E(s;\tau,\bar{\tau})-\frac{1}{s-1} \right]~.
\end{align}
Recalling that $\tau\equiv \tau_1+\ii \tau_2$, the non-holomorphic Eisenstein series admit a Fourier expansion of the form
\begin{align}
E(s;\tau,\bar{\tau}) = \sum_{k\in\mathbb{Z}} \mathcal{F}_k(s,\tau_2)\, \rme^{2\pi\ii k\tau_1}~,
\end{align}
where the zero-mode coefficient is 
\begin{align}
\mathcal{F}_0(s,\tau_2) =
\begin{cases}
\displaystyle
\frac{\pi\tau_2}{3}+2\gamma-\log(4\pi\tau_2) & s=1~, \\[3mm]
\displaystyle
\frac{2\zeta(2s)}{\pi^s}\,\tau_2^s+\frac{2\sqrt{\pi}\,\Gamma(s-\frac12)\zeta(2s-1)}{\pi^s\Gamma(s)}\,\tau_2^{1-s} & s\neq 1\,,
\end{cases}
\end{align}
while the non-zero Fourier coefficients are given by
\begin{align}
\mathcal{F}_k(s,\tau_2) = \frac{4\sqrt{\tau_2}}{\Gamma(s)} |k|^{s-\frac12}\,\sigma_{1-2s}(|k|)\,K_{s-\frac12}(2\pi|k|\tau_2)~, \qquad k\neq0 ~,
\end{align}
where
\begin{align}
\sigma_p(n)=\sum_{\substack{d>0\\d\mid n}}d^p
\end{align}
denotes the divisor sum.

\section{\texorpdfstring{The $\mathrm{Sp}(1)$ theory and its relation to the $\mathrm{SU}(2)$  theory}{}}
\label{app:Sp1}
In this appendix, we consider the $N=1$ case of the general $\mathrm{Sp}(N)$ theory. Since $\mathrm{Sp}(1)\simeq\mathrm{SU}(2)$ and the antisymmetric representation of $\mathrm{Sp}(1)$ is trivial, the resulting theory is equivalent to the $\mathcal{N}=2$ $\mathrm{SU}(2)$ theory with four fundamental hypermultiplets. We will use this equivalence to provide an independent check of our prescription for removing the extra instanton contributions according to (\ref{Zextradef}).

We begin by considering the instanton partition function obtained from (\ref{cZinst}) at $N=1$:
\begin{align}
    \cZ_{\mathrm{inst}}\big|_{\mathrm{Sp}(1)}
    =\frac{Z(1)}{Z(0)}~.
    \label{ZSp1}
\end{align}
Using the residue prescription described in Section~\ref{sec:Zextra}, we have explicitly evaluated $\cZ_{\mathrm{inst}}|_{\mathrm{Sp}(1)}$ through five instantons. It is convenient to express the result in terms of the instanton free energy,
\begin{align}
   \cF_{\mathrm{inst}}\big|_{\mathrm{Sp}(1)} =\log \cZ_{\mathrm{inst}}\big|_{\mathrm{Sp}(1)}=\sum_{k=1}^\infty q_0^k\,\cF_{k}\big|_{\mathrm{Sp}(1)}~.
\end{align}
We find that, through the instanton orders considered, all coefficients $\cF_k|_{\mathrm{Sp}(1)}$ are proportional to $1/(\epsilon_1\epsilon_2)$, as expected for the free energy of a four-dimensional gauge theory. This provides a first non-trivial consistency check of our prescription (\ref{Zextradef}): dividing $Z(1)$ by $Z(0)$ removes the eight-dimensional contribution associated with the gauge-neutral degrees of freedom, leaving an instanton partition function with the expected four-dimensional structure.

A more stringent test is provided by comparing the resulting flat-space prepotential with the known result for the $\mathcal{N}=2$ $\mathrm{SU}(2)$ theory with four fundamental flavors. To this end, we extract the instanton contributions to the prepotential by taking the flat-space limit $\epsilon_1,\epsilon_2\to0$, namely
\begin{align}
\widehat{\cF}_{k}\big|_{\mathrm{Sp}(1)}= \lim_{\epsilon_1,\epsilon_2\to0}\Big(\epsilon_1\epsilon_2\,\cF_{k}\big|_{\mathrm{Sp}(1)}\Big)~.
\end{align}
Up to five instantons, we obtain\,%
\footnote{We omit terms independent of the Coulomb-branch parameter $a$, since they do not contribute to the physical prepotential.}
\begin{subequations}
    \begin{align}
        \widehat{\cF}_{1}\big|_{\mathrm{Sp}(1)}&=\frac{\mathrm{Pf}\mu}{2\,a^2}~,\\[2mm]
      \widehat{\cF}_{2}\big|_{\mathrm{Sp}(1)}&=\frac{5\,(\mathrm{Pf}\,\mu)^2}{64\,a^6}
+\frac{3\sum_{i<j<k}\mu_i^2\mu_j^2\mu_k^2}{64\,a^4}
+\frac{\sum_{i<j}\mu_i^2\mu_j^2}{64\,a^2}~,\\[2mm]
\widehat{\cF}_{3}\big|_{\mathrm{Sp}(1)}&=\mathrm{Pf}\,\mu\,
\Bigg(
\frac{3\,(\mathrm{Pf}\,\mu)^2}{64\,a^{10}}
+\frac{7\sum_{i<j<k}\mu_i^2\mu_j^2\mu_k^2}{192\,a^8}
+\frac{5\sum_{i<j}\mu_i^2\mu_j^2}{192\,a^6}
+\frac{\sum_i \mu_i^2}{64\,a^4}
+\frac{1}{128\,a^2}
\Bigg)~,\\[2mm]
 \widehat{\cF}_{4}\big|_{\mathrm{Sp}(1)}&=\frac{1469\,(\mathrm{Pf}\,\mu)^4}{32768\,a^{14}} 
  +\frac{715\,(\mathrm{Pf}\,\mu)^2 \sum_{i<j<k}\mu_i^2 \mu_j^2 \mu_k^2}{16384\,a^{12}}
 \notag\\[1ex]
&~~~~ + \frac{153\sum_{i<j<k} \mu_i^4 \mu_j^4 \mu_k^4 + 1332 \,(\mathrm{Pf}\,\mu)^2
\sum_{i<j} \mu_i^2 \mu_j^2}{32768\,a^{10}}\notag\\[1ex]
&~~~~ + \frac{63\sum_i \mu_i^2 \sum_{j<k\not= i}\mu_j^4 \mu_k^4 + 588\, (\mathrm{Pf}\,\mu)^2 \sum_i \mu_i^2 }{16384\,a^8}\notag\\[1ex]
&~~~~ +\frac{5\sum_{i<j} \mu_i^4 \mu_j^4 + 100 \sum_i \mu_i^4 \sum_{j<k\not=
 i}\mu_j^2 \mu_k^2 + 960 \,(\mathrm{Pf}\,\mu)^2}{32768\,a^6} \notag\\[1ex]
&~~~~+\frac{3\sum_{i\not= j}\mu_i^4 \mu_j^2 + 36\sum_{i<j<k}\mu_i^2 \mu_j^2
 \mu_k^2}{16384\,a^4} + \frac{\sum_i \mu_i^4 + 4 \sum_{i<j} \mu_i^2 \mu_j^2}{32768\,a^2}~,\\[2mm]
\widehat{\cF}_{5}\big|_{\mathrm{Sp}(1)}&=\mathrm{Pf} \mu \Bigg(
 \frac{4471\,(\mathrm{Pf} \mu)^4}{5\times 2^{14}\,a^{18}} + 
 \frac{525\,(\mathrm{Pf} \mu)^2\sum_{i<j<k}\mu_i^2 \mu_j^2 \mu_k^2}{2^{13}\,a^{16}} \notag\\[1ex] 
 &~~~~ + \frac{{1131}\sum_{i<j<k} \mu_i^4 \mu_j^4 \mu_k^4 + 5980\, (\mathrm{Pf} \mu)^2
 \sum_{i<j} \mu_i^2 \mu_j^2}{5\times 2^{14}\,a^{14}}
 \notag\\ &~~~~
 + \frac{121 \sum_i \mu_i^2 \sum_{j<k\not= i}\mu_j^4 \mu_k^4 + 660 \,(\mathrm{Pf} \mu)^2
 \sum_i \mu_i^2 }{2^{13}\,a^{12}}
 \notag\\[1ex]
&~~~~
 +\frac{{207}\sum_{i<j} \mu_i^4 \mu_j^4 + 1260 \sum_i \mu_i^4 \sum_{j<k\not=
 i}\mu_j^2 \mu_k^2 
 + 7020 (\mathrm{Pf} \mu)^2}{5\times 2^{14}\,a^{10}}
 \notag\\ &~~~~
 +\frac{84 \sum_{i \not= j} \mu_i^4   \mu_j^2 + 504 \sum_{i<j<k}   \mu_i^2
 \mu_j^2 \mu_k^2}{2^{15}\,a^8}
 +\frac{7\sum_i \mu_i^4 + 40 \sum_{i<j} \mu_i^2 \mu_j^2}{2^{14}\,a^6} 
 \notag\\ &~~~~
 + \frac{3 \sum_i \mu_i^2}{2^{13}\,a^4} + \frac{3}{2^{16}\,a^2}
 \Bigg)~.
    \end{align}
    \label{F4explicit}%
\end{subequations}

We can now compare these expressions with the known instanton expansion of the prepotential of the $\mathcal{N}=2$ $\mathrm{SU}(2)$ theory with four fundamental hypermultiplets. First, we rewrite the instanton-counting parameter in terms of $q$, defined in (\ref{q0}), and accordingly rescale the $k$-instanton coefficients as $\widehat{\cF}_k|_{\mathrm{Sp}(1)}\to16^k\,\widehat{\cF}_k|_{\mathrm{Sp}(1)}$. We then redefine the fundamental masses according to
\begin{align}
\mu_i=\ii\sqrt{2}\,m_i~.
\end{align}
With these identifications, our flat-space prepotential agrees, through five instantons, with the result obtained in \cite{Billo:2010mg} from the Seiberg-Witten curve of the $\mathcal{N}=2$ $\mathrm{SU}(2)$ theory with four fundamental flavors of masses $m_i$, confirming the validity of our prescription (\ref{Zextradef}).

\section{Residue calculation}
\label{app:residues}
In this appendix, we provide details of the computation of the instanton contributions using the residue theorem. For definiteness, we focus on the quantity $\partial_m^2\partial_{\mu_i}^2 Z_2(N)|_0$, although the same techniques can be applied to all the other contributions.

We begin by considering 
\begin{align}
    \partial_{\mu_i}^2Z_2(N)\big|_{\{\mu_k=0\}}&=-\frac{(\epsilon_1+\epsilon_2)(\epsilon_1+\epsilon_3)(\epsilon_2+\epsilon_3)}{\epsilon_1\,\epsilon_2\,\epsilon_3\,\epsilon_4}\!\oint\!\frac{d\chi}{2\pi\ii}\,\frac{\chi^6}{\displaystyle{\prod_{A=1}^4(4\chi^2-\epsilon_A^2)}}~\times\notag\\[1ex]
    &\qquad\times ~\prod_{u=1}^N\frac{\left[\left(\chi-\frac{\epsilon_3-\epsilon_4}{2}\right)^2-\widehat{g}_0^2\,a_u^2\right] \left[\left(\chi+\frac{\epsilon_3-\epsilon_4}{2}\right)^2-\widehat{g}_0^2\,a_u^2\right]}{\left[\left(\chi-\frac{\epsilon_1+\epsilon_2}{2}\right)^2-\widehat{g}_0^2\,a_u^2\right] \left[\left(\chi+\frac{\epsilon_1+\epsilon_2}{2}\right)^2-\widehat{g}_0^2\,a_u^2\right]}
    \label{d2muZ2app}
\end{align}
which follows straightforwardly from (\ref{Z2int}).

The contour integral in (\ref{d2muZ2app}) can be evaluated by means of the residue theorem, with the same Jeffrey-Kirwan prescription adopted in Section~\ref{sec:Zextra} for the computation of $Z(0)$. The relevant poles can be divided into two classes:
\begin{enumerate}
\item the $a$-independent poles at $\chi=\displaystyle{\frac{\epsilon_1}{2}}$, $\chi=\displaystyle{\frac{\epsilon_2}{2}}$, $\chi=\displaystyle{\frac{\epsilon_3}{2}}$ and $\chi=\displaystyle{\frac{\epsilon_4}{2}}$;
\item the $a$-dependent poles at $\chi=\displaystyle{\frac{\epsilon_1+\epsilon_2}{2}+\widehat{g_0}\,a_u}$ and $\chi=\displaystyle{\frac{\epsilon_1+\epsilon_2}{2}-\widehat{g_0}\,a_u}$ ~for $u=1,\ldots,N$.
\end{enumerate}

\paragraph{$\bullet$ The $a$-independent poles:} 
We first consider the contribution from the residues at the $a$-independent poles, $\chi=\epsilon_A/2$. Their sum can be evaluated explicitly for several values of $N$; we managed to carry out the computation up to $N=15$ with relatively modest computational effort. We then take the derivative with respect to $m$, set the equivariant parameters to their background values, and expand the result in powers of $\widehat{g}_0$ at fixed $N$. This yields
\begin{align}
   \partial_m^2 \partial_{\mu_i}^2Z_2(N)\big|_0^{(1)}&=r_0(N)+r_2(N)\,\widehat{g}_0^2\tr a^2+r_4(N)\,\widehat{g}^4_0\tr a^4+r_{2,2}(N)\,\widehat{g}^4_0\big(\tr a^2\big)^2+O\big(\widehat{g}_0^6\big)
\end{align}
where the superscript $^{(1)}$ denotes the contribution from the first class of poles.

Applying the Mathematica command \texttt{FindSequenceFunction} to the sequences of coefficients obtained at low values of $N$, we are led to the following expressions:
\begin{subequations}
\begin{align}
    r_0(N)&=\frac{512 N^3- 672 N^2+ 184 N+243}{2^7\times\,3^4}\,\times9^{-N}~,\\[1ex]
    r_2(N)&=\frac{64 N^3-324 N^2+722 N-105}{3^6}\,\times9^{-N}~,\\[1ex]
    r_4(N)&=-\frac{2560 N^3- 20832 N^2+ 88400 N-43473}{2\times3^8}\,\times 9^{-N}~,\\[1ex]
    r_{2,2}(N)&=\frac{512 N^3-4512 N^2+16168 N-13803}{3^{8}}\,\times 9^{-N}~.
    \end{align}%
\end{subequations}
These expressions have also been checked against explicit computations at higher values of $N$. The overall factor $9^{-N}$ makes the exponential suppression of all these contributions manifest in the large-$N$ limit. Consequently, they can be neglected when $N\to\infty$. We have verified the same exponential suppression for all terms through $O(\widehat{g}_0^8)$, suggesting that it is a general feature of the contributions arising from the $a$-independent poles.

\paragraph{$\bullet$ The $a$-dependent poles:} 
We now turn to the sum of the residues at the $a$-dependent poles. Following the same procedure, we obtain
\begin{align}
   \partial_m^2 \partial_{\mu_i}^2Z_2(N)\big|_0^{(2)}&=s_0(N)+s_2(N)\,\widehat{g}_0^2\tr a^2+s_4(N)\,\widehat{g}^4_0\tr a^4+s_{2,2}(N)\,\widehat{g}^4_0\big(\tr a^2\big)^2+O\big(\widehat{g}_0^6\big)
   \label{d2md2muZres2}
\end{align}
where the superscript $^{(2)}$ denotes the contribution from the second class of poles.

Applying \texttt{FindSequenceFunction} to the corresponding coefficient sequences, we find that the functions of $N$ appearing in (\ref{d2md2muZres2}) satisfy recursion relations. For instance, $s_0(N)$ obeys
\begin{align}
s_0(N+2)&=\frac{1280N^3+2208N^2+880N-483}{72(8N-5)(2N+3)(N+1)}\,s_0(N+1)\notag \\[1ex]
   &\qquad-\frac{(4N+7) (4N+9)(8N+3)}{72(8N-5)(2N+3)(N+1)}\,
   s_0(N)\label{recurs0}
\end{align}
with initial conditions $s_0(1)=\frac{5}{243}$, $s_0(2)=\frac{161}{17496}$. Analogous recursion relations hold for the other coefficients.

The recursion relation (\ref{recurs0}) can be solved explicitly, and its solution can be written as
\begin{align}
    s_0(N)=\widehat{s}_0(N)+s^\prime_0(N)
\end{align}
where
\begin{subequations}
    \begin{align}
    \widehat{s}_0(N)&=-\frac{1}{128\pi}
\int_0^1du~\frac{u^{-\frac{1}{2}}\,(1-u)^{2N+\frac{5}{2}}}{\left(1-\frac34u\right)^4}
~,\label{s0int}\\[10pt]
s^\prime_0(N)&=\frac{4096 N^3+8448 N^2+4496 N+405}{2^{10}\times 3^4}\times9^{-N}~.
\label{sprime0}
\end{align}
\end{subequations}
The factor $9^{-N}$ in (\ref{sprime0}) implies that $s'_0(N)$ is exponentially suppressed at large $N$ and can therefore be neglected when $N\to\infty$. By contrast, the asymptotic behavior of the integral in (\ref{s0int}) is readily obtained by expanding its integrand around $u=0$, giving
\begin{align}
    \widehat{s}_0(N)\underset{N \rightarrow \infty}{\sim} -\frac{1}{128\sqrt{2\pi}}\,\frac{1}{N^{1/2}}+O\big(N^{-3/2}\big)~.\label{s0largeN}
\end{align}
Thus, $s_0(N)$ contains both an exponentially suppressed contribution, $s'_0(N)$, and a contribution, $\widehat{s}_0(N)$, which 
exhibits power-law scaling at large $N$.

The same structure persists for all the other coefficient functions. Retaining only the contributions relevant to the large-$N$ limit, the first few coefficients are
\begin{subequations}
    \begin{align}
\widehat{s}_2(N)&=\frac{1}{128\pi}
\int_0^1du~\frac{u^{\frac{3}{2}}\,(1-u)^{2N+\frac{3}{2}}(3-2u)}{\left(1-\frac34u\right)^4}\underset{N \rightarrow \infty}{\sim}
~\frac{9}{2048\sqrt{2\pi}}\,\frac{1}{N^{5/2}}+O\big(N^{-7/2}\big)~,\label{s2largeN}\\[2ex]
\widehat{s}_4(N)&=\frac{1}{256\pi}
\int_0^1du\,\frac{u^{\frac{5}{2}}\,(1-u)^{2N+\frac{1}{2}}
\,(5-4u)(2-7u+4u^2)}{\left(1-\frac34u\right)^4}\notag\\
&\quad+\frac{1}{128\pi}
\int_0^1du\,
\frac{u^{\frac{7}{2}}\,(1-u)^{2N+\frac{1}{2}}\,(3-2u)^2}{\left(1-\frac34u\right)^4}\underset{N \rightarrow \infty}{\sim}\frac{75}{8192\sqrt{2\pi}}\,\frac{1}{N^{7/2}}+O\big(N^{-9/2}\big)
~,\label{s4largeN}\\[2ex]
\widehat{s}_{2,2}(N)&=-\frac{1}{128\pi}
\int_0^1du\,
\frac{u^{\frac{7}{2}}\,(1-u)^{2N+\frac{1}{2}}\,(3-2u)^2}{\left(1-\frac34u\right)^4}\underset{N \rightarrow \infty}{\sim}-\frac{945}{65536\sqrt{2\pi}}\,\frac{1}{N^{9/2}}+O\big(N^{-11/2}\big)~.\label{s22largeN}
    \end{align}
\end{subequations}
Similar representations can be obtained for the remaining coefficients in the expansion.

Combining these results, discarding all exponentially suppressed contributions and retaining the leading terms in the large-$N$ expansion, we find
\begin{align}
    \big\langle \partial_m^2 \partial_{\mu_i}^2 Z_2(N)\big|_0 \big\rangle &\underset{N \rightarrow \infty}{\sim}
    -\frac{1}{128\sqrt{2\pi}}\,\frac{1}{N^{1/2}}+\frac{9}{2048\sqrt{2\pi}}\,\frac{1}{N^{5/2}}\,\widehat{g}^2_0\big\langle\tr a^2\big\rangle\notag\\[1ex]
    &\quad+
    \frac{75}{8192\sqrt{2\pi}}\,\frac{1}{N^{7/2}}\,\widehat{g}^4_0\big\langle\tr a^4\big\rangle-\frac{945}{65536\sqrt{2\pi}}\,\frac{1}{N^{9/2}}\,\widehat{g}^4_0\big\langle(\tr a^2)^2\big\rangle+O\big(\widehat{g}_0^6\big)~.
\end{align}
Substituting the leading large-$N$ expressions for the trace expectation values (see (\ref{vevtra2k}) and (\ref{connected-two-traces-resummation})), we obtain
\begin{align}
    \big\langle \partial_m^2 \partial_{\mu_i}^2 Z_2(N)\big|_0 \big\rangle &\underset{N \rightarrow \infty}{\sim}
    -\frac{1}{128\sqrt{2\pi}}\,\frac{1}{N^{1/2}}\Big(1-\frac{9}{16}\,\widehat{g}^2+\frac{345}{512}\,\widehat{g}^4+O\big(\widehat{g}^6)
\Big)~.\label{vev1}
\end{align}
Notice that the coupling $\widehat{g}_0$ is replaced by the effective coupling $\widehat{g}$ after taking the expectation values.

The same analysis can be applied to the computation of $\big\langle  \partial_{\mu_i}^2S_{\mathrm{int}}\big|_0\,\partial_m^2 Z_2(N)\big|_0 \big\rangle^{(c)}$. Once again, the contribution from the $a$-independent poles is exponentially suppressed as $N\to\infty$, whereas the contribution from the $a$-dependent poles exhibits power-law scaling. In particular, at leading order in the large-$N$ expansion, we find
\begin{align}
    \big\langle  \partial_{\mu_i}^2S_{\mathrm{int}}\big|_0\,\partial_m^2 Z_2(N)\big|_0 \big\rangle^{(c)}\underset{N \rightarrow \infty}{\sim}~
    \frac{3}{512\sqrt{2\pi}\,N^{1/2}}\,\widehat{g}^2-\frac{45}{8192\sqrt{2\pi}\,N^{1/2}}\widehat{g}^4+O\big(\widehat{g}^6\big)~.
    \label{vev2}
\end{align}

Finally, combining (\ref{vev1}) and (\ref{vev2}) according to (\ref{d2md2muZ2final1}), we arrive at
\begin{align}
    \partial_m^2 \partial_{\mu_i}^2\llangle Z_2(N)\rrangle\big|_0^\LO=-\frac{1}{128\sqrt{2\pi}}\,\frac{1}{N^{1/2}}\Big(1+\frac{3}{16}\,\widehat{g}^2-\frac{15}{512}\,\widehat{g}^4+O\big(\widehat{g}^6)
\Big)~.
\end{align}
One can verify that this expression reproduces the first terms in the weak-coupling expansion of
\begin{align}
    -\frac{\rme^{\frac{2}{\widehat{g}^{2}}}\,K_1\big(\frac{2}{\widehat{g}^{\,2}}\big)}{64\,\pi\,\sqrt{2N}\widehat{g}}
\end{align}
in agreement with (\ref{final1a}). We have explicitly checked this agreement through $O(\widehat{g}^8)$.

\section{\texorpdfstring{Traces in the $\mathrm{Sp}(N)$ matrix model at large $N$}{}}
\label{app:traces}
Following \cite{Billo:2024ftq}, we introduce the decomposition
\begin{align}
\tr a^n= \Big(\frac{N}{2} \Big)^{\frac{n}{2}} \sum_{\ell=0}^{\lfloor \frac{n-1}{2}\rfloor} \sqrt{2(n-2\ell)}\, \binom{n}{\ell}\,\mathcal{P}_{n-2\ell}+ \big\langle \tr a^n \big\rangle_0
\label{atoP}
\end{align}
where $\langle ~\rangle_0$ denotes the vacuum expectation value in the free Gaussian $\mathrm{Sp}(N)$ matrix model with coupling constant $g_0$. The $\mathcal{P}$-operators are orthonormal in this model at leading order in the large-$N$ expansion, namely
\begin{align}
\big \langle \mathcal{P}_n\,\mathcal{P}_m \big\rangle_0=\delta_{n,m}+O\big(N^{-1}\big)~.
\end{align}
Using the results of \cite{Beccaria:2021ism,Beccaria:2022kxy,DeLillo:2025hal}, we have
\begin{subequations}
\begin{align}
\big\langle\tr a^{2k+1}\big\rangle_0&=0~,\\[1ex]
\big\langle\tr a^{2k}\big\rangle_0&=
N^{k+1}\frac{C_k}{2^{k-1}}+N^{k}\frac{C_k}{2^{k+1}}(k+1)+O\big(N^{k-1}\big)~,
\end{align}
\label{tra2kGaussian}%
\end{subequations}
where $C_k$ is the $k$-th Catalan number.

We now specialize to the cases relevant for our calculations.

\subsection*{
\texorpdfstring{$\bullet\quad \big\langle\tr a^{n}\big\rangle$}{}}
By parity, the odd traces have vanishing expectation values also in the interacting theory,
\begin{align}
    \big\langle \tr a^{2k+1}\big\rangle=0~.
\end{align}
For an even trace, taking the expectation value of \eqref{atoP} gives
\begin{align}
\big\langle \tr a^{2k} \big\rangle = 2\Big(\frac{N}{2}\Big)^{k} \sum_{q=1}^k \sqrt{q}\,\binom{2k}{k-q} \,\big\langle \mathcal{P}_{2q} \big\rangle 
+\big\langle \tr a^{2k}\big\rangle_0~.
\label{tra2kexp}
\end{align}
From \eqref{tra2kGaussian} we see that the first two terms in the Gaussian contribution scale as $O(N^{k+1})$ and $O(N^k)$, respectively. It therefore suffices to determine the $O(N)$ and $O(N^0)$ contributions to $\big\langle\mathcal{P}_{2q}\big\rangle$. Using the results of \cite{Billo:2024ftq}, in particular Eq.\,(B.8), one  finds
\begin{align}
\big\langle \mathcal{P}_{2q} \big\rangle &=N \bigg[\!-\delta_{q,1}\frac{\log 2}{2\pi^2}g_0^2 + \sqrt{q}\,\frac{(\log 2)^2}{4\pi^4}g_0^4+ O\big(g_0^6\big)\bigg] \notag\\[1ex] &
\quad+\bigg[\frac{(-1)^{q+1}}{2\,\sqrt{q}}-\sqrt{q}\,\frac{\log 2}{2\pi^2}g_0^2 +O\big(g_0^4\big)\bigg] +O\big(N^{-1}\big)~.
\label{P2qlargeN}
\end{align}
Substituting \eqref{P2qlargeN} into \eqref{tra2kexp}, we obtain\,%
\footnote{We have used the identity
$\displaystyle{\sum_{q=1}^k} \,q \,\binom{2k}{k-q}=\frac{(2k)!}{2\,(k-1)!\, k!}\label{id1}$
and the definition of the Catalan numbers.}
\begin{align}
\big\langle \tr a^{2k}\big\rangle&=N^{k+1} \frac{C_k}{2^{k-1}}\bigg[1 -k\frac{\log 2}{2\pi^2}g_0^2+k(k+1)\frac{(\log2)^2}{8\pi^4}g_0^4+O\big(g_0^6\big)\bigg]\notag\\[1ex]
&\quad+N^k\frac{C_k}{2^{k}}(k+1)\bigg[1-k\frac{\log 2}{2\pi^2}g_0^2+O\big(g_0^4\big)\bigg]+O\big(N^{k-1}\big)~.
\label{tra2k1}
\end{align}
Upon computing higher orders in $g_0$, all $\log 2$-dependent terms can be resummed by redefining the gauge coupling according to \cite{Beccaria:2021ism,Beccaria:2022kxy,DeLillo:2025hal},
\begin{align}
g^2=\frac{g_0^{2}}{1+g_0^{2}\frac{\log 2}{2\pi^2}}~.
\label{gvsg_0App}
\end{align}
In terms of the rescaled couplings $\widehat{g}_0=\frac{g_0}{2\sqrt{2}\pi}$ and $\widehat{g}=\frac{g}{2\sqrt{2}\pi}$, \eqref{tra2k1} takes the form
\begin{align}
\widehat{g}_0^{2k}\,\big\langle \tr a^{2k}\big\rangle =N^{k+1} \frac{C_k}{2^{k-1}}\,\widehat{g}^{2k}+N^k\frac{C_k}{2^{k}}(k+1)\,\widehat{g}^{2k}+O\big(N^{k-1}\big)~.
\label{vevtra2k}
\end{align}

\subsection*{\texorpdfstring{$\bullet\quad\big\langle\tr a^{2k}\,\tr a^{2q} \big\rangle^{(c)}$}{}}

We next consider the connected two-point functions
\begin{align}
\big\langle\tr a^{2k}\,\tr a^{2q} \big\rangle^{(c)} \,&\equiv\, \big\langle\tr a^{2k}\,\tr a^{2q} \big\rangle-\big\langle\tr a^{2k}\big\rangle\, \big\langle \tr a^{2q} \big\rangle\notag\\[1ex]
&=4\Big(\frac{N}{2}\Big)^{k+q}\,
\sum_{n=1}^{k}\sum_{m=1}^{q}
\sqrt{nm}\,\binom{2k}{k-n}\binom{2q}{q-m}\,
\big\langle \mathcal{P}_{2n}\,\mathcal{P}_{2m}\big\rangle^{(c)}
\label{two-traces-P-basis}
\end{align}
where, in obtaining the second line, we used \eqref{atoP} and observed that the Gaussian contributions cancel in the connected combination.

From Eq.~(B.9) of \cite{Billo:2024ftq}, we find
\begin{align}
\big\langle \mathcal{P}_{2n}\,\mathcal{P}_{2m} \big\rangle^{(c)}
=
\Big[\delta_{n,m}
-\sqrt{n\,m}\,\frac{\log 2}{\pi^2}g_0^2
+O\big(g_0^4\big)\Big]+\frac{1}{N}\Big[\frac{\sqrt{nm}}{2}+O\big(g_0^2\big)\Big]+O\big(N^{-2}\big)~.
\end{align}
Consequently,\,%
\footnote{Here we have used the identity
$\displaystyle{\sum_{n=1}^{k}}\,
n\,\binom{2k}{k-n}\binom{2q}{q-n}= \frac{k\,q}{2\,(k+q)}
\binom{2k}{k}\binom{2q}{q}\label{id2}$, 
together with the identity given in footnote~\ref{id1}.}
\begin{align}
\big\langle\tr a^{2k}\,\tr a^{2q} \big\rangle^{(c)}=&N^{k+q} \frac{k\,q}{2^{k+q-1}\,(k+q)}\,
\binom{2k}{k}\binom{2q}{q}
\bigg[
1-(k+q)\,\frac{\log 2}{2\pi^2}g_0^2+O\big(g_0^4\big)
\bigg]\nonumber \\[3mm] &+N^{k+q-1} \frac{k\,q}{2^{k+q}}\,
\binom{2k}{k}\binom{2q}{q}\bigg[
1+O\big(g_0^2\big)\bigg]+O\big(N^{k+q-2}\big)~.
\end{align}
Computing higher orders in $g_0$ and resumming the resulting $\log 2$-dependent terms, we can express the connected 2-point function
in terms of the rescaled coupling $\widehat{g}$ as
\begin{align}
\widehat{g}_0^{2(k+q)}\,\big\langle\tr a^{2k}\,\tr a^{2q} \big\rangle^{(c)}&=N^{k+q} \frac{k\,q}{2^{k+q-1}\,(k+q)}\,
\binom{2k}{k}\binom{2q}{q}\,\widehat{g}^{2(k+q)}\nonumber \\[3mm] &\quad+N^{k+q-1} \frac{k\,q}{2^{k+q}}\,
\binom{2k}{k}\binom{2q}{q}\,\widehat{g}^{2(k+q)}+O\big(N^{k+q-2}\big)~.
\label{connected-two-traces-resummation}
\end{align}

\section{Branch cuts and \texorpdfstring{$\langle J \rangle|_0$ at large $N$}{}}
\label{app:cuts}
In this appendix we study in detail the function $A(x)$ defined in (\ref{defA}), which enters in the definition of $\langle J\rangle|_0$ according to (\ref{J0A}). In particular, we consider
\begin{align}
    A\big(\sqrt{2N}\widehat{g}z + \ii\,\varepsilon\big)
    \label{Aepsilonapp}
\end{align}
with $\varepsilon=\pm 1$. Expanding at large $N$, we find
\begin{align}
    A\big(\sqrt{2N}\widehat{g}\,z + \ii\,\varepsilon\big)\underset{N \to \infty}{\sim}& A\big(\sqrt{2N}\widehat{g}\,z\big)+\ii\,\varepsilon\,\frac{2\sqrt{2N}}{\widehat{g}}\frac{1}{z+ \sqrt{z^2-1}} +\frac{1}{\widehat{g}^{\,2}}\Big(\frac{z}{\sqrt{z^2-1}}-1 \Big)\notag\\[1ex]
    &+ O\big(N^{-1/2}\big)~.
    \label{AlargeN}
\end{align}
The branches of the square roots appearing in this expression must be chosen appropriately for each value of $z$. To determine them, we consider the function
\begin{align}
\mathcal{S}_\varepsilon(z)=\sqrt{(z-a_{+})(z-a_{-})}\,\equiv\,\big|z-a_+\big|^{\frac{1}{2}}\,\big|z-a_-\big|^{\frac{1}{2}}\,
\rme^{\frac{\ii}{2}(\theta_{+}+\theta_{-})}
\label{Sdef}
\end{align}
where
\begin{align}
    a_\pm=\pm1-\frac{\ii\,\varepsilon}{\sqrt{2N}\widehat{g}}~,
\end{align}
are the branch points introduced in (\ref{branch}), and
\begin{align}
    \theta_{\pm}=\mathrm{Arg}\big(z-a_\pm\big)~.
\end{align}
In the large-$N$ limit, the branch points $a_\pm$ approach $\pm1$, and the limiting value of the square root is therefore determined by the corresponding limits of the arguments $\theta_\pm$. We discuss the different regions of the real axis in turn.

\paragraph{Region $z<-1$:} The corresponding branch-cut configurations are displayed in Figs.~\ref{fig:configuration1}(a) and \ref{fig:configuration1}(b).
\begin{figure}[ht]
    \centering
    \begin{minipage}[t]{0.48\textwidth}
        \centering
        \begin{tikzpicture}[
    scale=0.9,
    >=Stealth,
    realaxis/.style={blue!70!black,thick},
    vect/.style={
        red!75!black,
        thick,
        -{Stealth[length=2.4mm,width=1.8mm]}
    },
    branchcut/.style={
        red!75!black,
        thick,
        decorate,
        decoration={
            snake,
            amplitude=1.2pt,
            segment length=5pt
        }
    }
]


\coordinate (Z)  at (-3.5,0);
\coordinate (M)  at (-1,0);
\coordinate (P)  at ( 1,0);

\coordinate (A) at (-1,1.65);
\coordinate (B) at ( 1,1.65);


\draw[realaxis,-{Stealth[length=2.5mm]}]
    (-4.2,0) -- (2.5,0)
    node[right,black] {$\operatorname{Re} z$};

\draw[realaxis] (-1,-0.09) -- (-1,0.09);
\draw[realaxis] ( 1,-0.09) -- ( 1,0.09);

\node[below=4pt] at (M) {$-1$};
\node[below=4pt] at (P) {$1$};

\fill[blue!70!black] (Z) circle (2.2pt);
\node[below=5pt] at (Z) {$z$};


\draw[gray!70,dashed] (M) -- (A);
\draw[gray!70,dashed] (P) -- (B);

\fill[blue!70!black] (A) circle (2.2pt);
\fill[blue!70!black] (B) circle (2.2pt);

\node[above] at (A)
    {$a_-$};

\node[above] at (B)
    {$a_+$};
\coordinate (C) at ($(B)+(1.2,0)$);
\draw[branchcut] (A) -- (B);


\draw[red!60!black,thick,dashed] (B) -- (C);

\draw[vect] (A) -- (Z);
\draw[vect] (B) -- (Z);

\pic[
    draw=red!75!black,
    angle radius=0.42cm,
    angle eccentricity=1.35,
    "$\hspace{-0.85cm}\theta_{-}$" text=red!75!black
] {angle=Z--A--B};

\pic[
    draw=red!75!black,
    angle radius=0.48cm,
    angle eccentricity=1.35,
    "$\hspace{0.65cm}\theta_{+}$" text=red!75!black
] {angle=Z--B--C};
\end{tikzpicture}
\par\smallskip
{\small (a) Cut configuration of $\mathcal{S}_-(z)$ for $z<-1$.}
    \end{minipage}
    \hfill
    \begin{minipage}[t]{0.48\textwidth}
        \centering
        \begin{tikzpicture}[
    scale=0.9,
    >=Stealth,
    realaxis/.style={blue!70!black,thick},
    vect/.style={
        red!75!black,
        thick,
        -{Stealth[length=2.4mm,width=1.8mm]}
    },
    branchcut/.style={
        red!75!black,
        thick,
        decorate,
        decoration={
            snake,
            amplitude=1.2pt,
            segment length=5pt
        }
    }
]


\coordinate (Z)  at (-3.5,0);
\coordinate (M)  at (-1,0);
\coordinate (P)  at ( 1,0);

\coordinate (A) at (-1,-1.65);
\coordinate (B) at ( 1,-1.65);


\draw[realaxis,-{Stealth[length=2.5mm]}]
    (-4.2,0) -- (2.5,0)
    node[right,black] {$\operatorname{Re} z$};

\draw[realaxis] (-1,-0.09) -- (-1,0.09);
\draw[realaxis] ( 1,-0.09) -- ( 1,0.09);

\node[above=4pt] at (M) {$-1$};
\node[above=4pt] at (P) {$1$};

\fill[blue!70!black] (Z) circle (2.2pt);
\node[above=4pt] at (Z) {$z$};


\draw[gray!70,dashed] (M) -- (A);
\draw[gray!70,dashed] (P) -- (B);

\fill[blue!70!black] (A) circle (2.2pt);
\fill[blue!70!black] (B) circle (2.2pt);

\node[below=3pt] at (A)
    {$a_-$};

\node[below=3pt] at (B)
    {$a_+$};
\coordinate (C) at ($(B)+(1.2,0)$);
\draw[branchcut] (A) -- (B);
\draw[red!60!black,thick,dashed] (B) -- (C);

\draw[vect] (A) -- (Z);
\draw[vect] (B) -- (Z);

\pic[
    draw=red!75!black,
    angle radius=0.42cm,
    angle eccentricity=1.35,
    "$\hspace{-0.8cm}\theta_{-}$" text=red!75!black
] {angle=B--A--Z};

\pic[
    draw=red!75!black,
    angle radius=0.48cm,
    angle eccentricity=1.35,
    "$\hspace{0.5cm}\theta_{+}$" text=red!75!black
] {angle=C--B--Z};
\end{tikzpicture}
        \par\smallskip
{\small (b) Cut configuration of $\mathcal{S}_+(z)$ for $z<-1$.}
    \end{minipage}
    \caption{}
    \label{fig:configuration1}
\end{figure}
\noindent
In the limit $N\to\infty$, the branch cut approaches the real axis. For $\mathcal{S}_-(z)$, the arguments tend to
$\theta_-\to-\pi$ and $\theta_+\to-\pi$, yielding
\begin{align}
    \lim_{N\to\infty}\mathcal{S}_-(z)= |z +1|^{1/2}\,|z -1|^{1/2}\,\rme^{\frac{i}{2} (-\pi-\pi)} = - |z^2-1|^{1/2} \quad\mbox{for}~z<-1~.
    \label{Sminus1}
\end{align}
For $\mathcal{S}_+(z)$, instead, we have $\theta_-\to\pi$ and $\theta_+\to\pi$, so that
\begin{align}
    \lim_{N\to\infty}\mathcal{S}_+(z)
    =|z +1|^{1/2}\,|z -1|^{1/2}\,\rme^{\frac{i}{2} (\pi+\pi)} = - |z^2-1|^{1/2} \quad\mbox{for}~z<-1~.
    \label{Splus1}
\end{align}
Thus, for $z<-1$, the limiting value of the square root is independent of whether the branch cut approaches the real axis from above or below.

\paragraph{Region $z>1$:} 
A similar situation occurs when $z>1$. In this region the cut configuration of $\mathcal{S}_-(z)$ is represented in Fig.~\ref{fig:configuration2}(a), while that of $\mathcal{S}_+(z)$ is represented in Fig.~\ref{fig:configuration2}(b).
\begin{figure}[ht]
    \centering
    \begin{minipage}[t]{0.48\textwidth}
        \centering
      \begin{tikzpicture}[
    scale=1.0,
    >=Stealth,
    realaxis/.style={blue!70!black,thick},
    vect/.style={
        red!75!black,
        thick,
        -{Stealth[length=2.4mm,width=1.8mm]}
    },
    branchcut/.style={
        red!75!black,
        thick,
        decorate,
        decoration={
            snake,
            amplitude=1.2pt,
            segment length=5pt
        }
    }
]


\coordinate (Z)  at (2,0);
\coordinate (M)  at (-1,0);
\coordinate (P)  at ( 1,0);

\coordinate (A) at (-1,1.65);
\coordinate (B) at ( 1,1.65);


\draw[realaxis,-{Stealth[length=2.5mm]}]
    (-2.0,0) -- (2.5,0)
    node[right,black] {$\operatorname{Re} z$};

\draw[realaxis] (-1,-0.09) -- (-1,0.09);
\draw[realaxis] ( 1,-0.09) -- ( 1,0.09);

\node[below=4pt] at (M) {$-1$};
\node[below=4pt] at (P) {$1$};

\fill[blue!70!black] (Z) circle (2.2pt);
\node[below=5pt] at (Z) {$z$};


\draw[gray!70,dashed] (M) -- (A);
\draw[gray!70,dashed] (P) -- (B);

\fill[blue!70!black] (A) circle (2.2pt);
\fill[blue!70!black] (B) circle (2.2pt);

\node[above] at (A)
    {$a_-$};

\node[above] at (B)
    {$a_+$};
\coordinate (C) at ($(B)+(1.2,0)$);
\draw[branchcut] (A) -- (B);

\draw[red!60!black,thick,dashed] (B) -- (C);

\draw[vect] (A) -- (Z);
\draw[vect] (B) -- (Z);

\pic[
    draw=red!75!black,
    angle radius=0.42cm,
    angle eccentricity=1.35
] {angle=Z--A--B};

\node[
    red!75!black,
    yshift=-2pt
] at ($(A)+(0.65,-0.20)$) {$\hspace{0.6cm}\theta_-$};

\pic[
    draw=red!75!black,
    angle radius=0.48cm,
    angle eccentricity=1.35,
    "$\hspace{0.4cm}\theta_+$" text=red!75!black
] {angle=Z--B--C};
\end{tikzpicture}
        \par\smallskip
{\small (a) Cut configuration of $\mathcal{S}_-(z)$ for $z>1$.}
    \end{minipage}
    \hfill
    \begin{minipage}[t]{0.48\textwidth}
        \centering
        \begin{tikzpicture}[
    scale=1.0,
    >=Stealth,
    realaxis/.style={blue!70!black,thick},
    vect/.style={
        red!75!black,
        thick,
        -{Stealth[length=2.4mm,width=1.8mm]}
    },
    branchcut/.style={
        red!75!black,
        thick,
        decorate,
        decoration={
            snake,
            amplitude=1.2pt,
            segment length=5pt
        }
    }
]


\coordinate (Z)  at (2.0,0);
\coordinate (M)  at (-1,0);
\coordinate (P)  at ( 1,0);

\coordinate (A) at (-1,-1.65);
\coordinate (B) at ( 1,-1.65);


\draw[realaxis,-{Stealth[length=2.5mm]}]
    (-2.0,0) -- (2.5,0)
    node[right,black] {$\operatorname{Re} z$};

\draw[realaxis] (-1,-0.09) -- (-1,0.09);
\draw[realaxis] ( 1,-0.09) -- ( 1,0.09);

\node[above=4pt] at (M) {$-1$};
\node[above=4pt] at (P) {$1$};

\fill[blue!70!black] (Z) circle (2.2pt);
\node[above=4pt] at (Z) {$z$};


\draw[gray!70,dashed] (M) -- (A);
\draw[gray!70,dashed] (P) -- (B);

\fill[blue!70!black] (A) circle (2.2pt);
\fill[blue!70!black] (B) circle (2.2pt);

\node[below=2pt] at (A)
    {$a_-$};

\node[below=2pt] at (B)
    {$a_+$};
\coordinate (C) at ($(B)+(1.2,0)$);
\draw[branchcut] (A) -- (B);
\draw[red!60!black,thick,dashed] (B) -- (C);

\draw[vect] (A) -- (Z);
\draw[vect] (B) -- (Z);

\pic[
    draw=red!75!black,
    angle radius=0.42cm,
    angle eccentricity=1.35,
] {angle=B--A--Z};
\node[
    red!75!black,
    yshift=10.5pt
] at ($(A)+(0.65,-0.20)$) {$\hspace{0.6cm}\theta_-$};

\pic[
    draw=red!75!black,
    angle radius=0.48cm,
    angle eccentricity=1.35,
    "$\hspace{0.3cm}\theta_+$" text=red!75!black
] {angle=C--B--Z};

\end{tikzpicture}
\par\smallskip
{\small (b) Cut configuration of $\mathcal{S}_+(z)$ for $z>1$.}
    \end{minipage}
    \caption{}
    \label{fig:configuration2}
\end{figure}
\noindent
In this case, the arguments tend to zero for both choices of $\varepsilon$. Consequently,
\begin{align}
    \lim_{N\to\infty}\mathcal{S}_-(z)
    =|z +1|^{1/2}\,|z -1|^{1/2}\,\rme^{\frac{i}{2} (0+0)} = + |z^2-1|^{1/2} \quad\mbox{for}~z>1~.
    \label{Sminus2}
\end{align}
and similarly
\begin{align}
    \lim_{N\to\infty}\mathcal{S}_+(z)
    =|z +1|^{1/2}\,|z -1|^{1/2}\,\rme^{\frac{i}{2} (0+0)} = + |z^2-1|^{1/2} \quad\mbox{for}~z>1~.
    \label{Splus2}
\end{align}
Hence, as in the previous region, also for $z>1$ the limiting value of the square root is independent of the position of the branch cut.

\paragraph{Region $-1<z<1$:}
In this interval, the two choices of $\varepsilon$ lead to different limiting branches. The corresponding configurations are shown in Figs.~\ref{fig:configuration3}(a) and \ref{fig:configuration3}(b). 
\begin{figure}[ht]
    \centering
    \begin{minipage}[t]{0.48\textwidth}
        \centering
        \begin{tikzpicture}[
    scale=1.0,
    >=Stealth,
    realaxis/.style={blue!70!black,thick},
    vect/.style={
        red!75!black,
        thick,
        -{Stealth[length=2.4mm,width=1.8mm]}
    },
    branchcut/.style={
        red!75!black,
        thick,
        decorate,
        decoration={
            snake,
            amplitude=1.2pt,
            segment length=5pt
        }
    }
]


\coordinate (Z)  at (0.2,0);
\coordinate (M)  at (-1,0);
\coordinate (P)  at ( 1,0);

\coordinate (A) at (-1,1.65);
\coordinate (B) at ( 1,1.65);


\draw[realaxis,-{Stealth[length=2.5mm]}]
    (-2.0,0) -- (2.5,0)
    node[right,black] {$\operatorname{Re} z$};

\draw[realaxis] (-1,-0.09) -- (-1,0.09);
\draw[realaxis] ( 1,-0.09) -- ( 1,0.09);

\node[below=4pt] at (M) {$-1$};
\node[below=4pt] at (P) {$1$};

\fill[blue!70!black] (Z) circle (2.2pt);
\node[below=5pt] at (Z) {$z$};


\draw[gray!70,dashed] (M) -- (A);
\draw[gray!70,dashed] (P) -- (B);

\fill[blue!70!black] (A) circle (2.2pt);
\fill[blue!70!black] (B) circle (2.2pt);

\node[above=1pt] at (A)
    {$a_-$};

\node[above=1pt] at (B)
    {$a_+$};
\coordinate (C) at ($(B)+(1.2,0)$);
\draw[branchcut] (A) -- (B);

\draw[red!60!black,thick,dashed] (B) -- (C);

\draw[vect] (A) -- (Z);
\draw[vect] (B) -- (Z);

\pic[
    draw=red!75!black,
    angle radius=0.42cm,
    angle eccentricity=1.35,
    "$\hspace{0.3cm}\theta_-$" text=red!75!black
] {angle=Z--A--B};

\pic[
    draw=red!75!black,
    angle radius=0.48cm,
    angle eccentricity=1.35,
    "$\hspace{0.3cm}\theta_+$" text=red!75!black
] {angle=Z--B--C};
\end{tikzpicture}
\par\smallskip
{\small (a) Cut configuration of $\mathcal{S}_-(z)$ for $-1<z<1$.}
    \end{minipage}
    \hfill
    \begin{minipage}[t]{0.48\textwidth}
        \centering
        \begin{tikzpicture}[
    scale=1,
    >=Stealth,
    realaxis/.style={blue!70!black,thick},
    vect/.style={
        red!75!black,
        thick,
        -{Stealth[length=2.4mm,width=1.8mm]}
    },
    branchcut/.style={
        red!75!black,
        thick,
        decorate,
        decoration={
            snake,
            amplitude=1.2pt,
            segment length=5pt
        }
    }
]


\coordinate (Z)  at (0.4,0);
\coordinate (M)  at (-1,0);
\coordinate (P)  at ( 1,0);

\coordinate (A) at (-1,-1.65);
\coordinate (B) at ( 1,-1.65);


\draw[realaxis,-{Stealth[length=2.5mm]}]
    (-2,0) -- (2.5,0)
    node[right,black] {$\operatorname{Re} z$};

\draw[realaxis] (-1,-0.09) -- (-1,0.09);
\draw[realaxis] ( 1,-0.09) -- ( 1,0.09);

\node[above=2pt] at (M) {$-1$};
\node[above=2pt] at (P) {$1$};

\fill[blue!70!black] (Z) circle (2.2pt);
\node[above=3pt] at (Z) {$z$};


\draw[gray!70,dashed] (M) -- (A);
\draw[gray!70,dashed] (P) -- (B);

\fill[blue!70!black] (A) circle (2.2pt);
\fill[blue!70!black] (B) circle (2.2pt);

\node[below=3pt] at (A)
    {$a_-$};

\node[below=3pt] at (B)
    {$a_+$};
\coordinate (C) at ($(B)+(1.2,0)$);
\draw[branchcut] (A) -- (B);

\draw[red!60!black,thick,dashed] (B) -- (C);

\draw[vect] (A) -- (Z);
\draw[vect] (B) -- (Z);

\pic[
    draw=red!75!black,
    angle radius=0.42cm,
    angle eccentricity=1.35,
    "$\hspace{0.3cm}\theta_-$" text=red!75!black
] {angle=B--A--Z};

\pic[
    draw=red!75!black,
    angle radius=0.48cm,
    angle eccentricity=1.35,
    "$\hspace{0.3cm}\theta_+$" text=red!75!black
] {angle=C--B--Z};

\end{tikzpicture}
        \par\smallskip
{\small (a) Cut configuration of $\mathcal{S}_+(z)$ for $-1<z<1$.}
    \end{minipage}
    \caption{}
    \label{fig:configuration3}
\end{figure}
\noindent
For $\mathcal{S}_-(z)$, we have $\theta_-\to 0$ and $\theta_+\to-\pi$, which gives
\begin{align}
    \lim_{N\to\infty}\mathcal{S}_-(z)= |z +1|^{1/2}\,|z -1|^{1/2}\,\rme^{\frac{i}{2} (0-\pi)} = -\ii\, |z^2-1|^{1/2} \quad\mbox{for}~-1<z<1~.
    \label{Sminus3}
\end{align}
For $\mathcal{S}_+(z)$, on the other hand, the limiting arguments are $\theta_-\to 0$ and $\theta_+\to\pi$, and therefore
\begin{align}
    \lim_{N\to\infty}\mathcal{S}_+(z)= |z +1|^{1/2}\,|z -1|^{1/2}\,\rme^{\frac{i}{2} (0+\pi)} =+\ii\,|z^2-1|^{1/2} \quad\mbox{for}~-1<z<1~.
    \label{Splus3}
\end{align}
Thus, unlike in the two exterior regions, for $-1<z<1$ the limiting branch of the square root depends on whether the branch cut approaches the real axis from below or above.

\subsection{\texorpdfstring{Large-$N$ behavior}{}}
We now turn to the quantity $\langle J \rangle|_0$, defined in (\ref{J0A}), which we rewrite here for convenience:
\begin{align}
\big\langle J\big\rangle\big|_0~\underset{N \rightarrow \infty}{\sim}~2A\big(\sqrt{2N}\widehat{g}\,z\big)-A\big(\sqrt{2N}\widehat{g}\,z-\ii\big)-A\big(\sqrt{2N}\widehat{g}\,z+\ii\big)~.
\label{J0Aapp}
\end{align}
We shall determine its large-$N$ behavior in the different regions of the real $z$-axis.
\paragraph{Region $z<-1$:}
Using (\ref{Sminus1}) and (\ref{Splus1}) in (\ref{AlargeN}), we obtain
\begin{align}
    A\big(\sqrt{2N}\widehat{g}\,z +\ii\,\varepsilon\big)&~\underset{N \to \infty}{\sim}~ A\big(\sqrt{2N}\widehat{g}\,z\big)
    +\ii\,\varepsilon\,\frac{2\sqrt{2N}}{\widehat{g}}\frac{1}{z-|z^2-1|^{1/2}}\notag\\[1ex]
    &\quad~+\frac{1}{\widehat{g}^{\,2}}\Big(\frac{z}{-|z^2-1|^{1/2}}-1 \Big)+ O\big(N^{-1/2}\big)~.
    \label{AlargeN1}
\end{align}
Substituting this expression into (\ref{J0Aapp}), we see that the terms of order $N^{1/2}$ cancel, like all half-integer powers of $1/N$. The leading contribution is therefore of order $N^0$, namely
\begin{align}
   \big\langle J\big\rangle\big|_0~
   \underset{N \to \infty}{\sim} ~\frac{2}{\widehat{g}^{\,2}}\Big(1+\frac{z}{|z^2-1|^{1/2}}\Big)+ O\big(N^{-1}\big)~.
   \label{J0A1}
\end{align}
\paragraph{Region $z>1$:} In this region, we instead use (\ref{Sminus2}) and (\ref{Splus2}) in (\ref{AlargeN}), obtaining
\begin{align}
    A\big(\sqrt{2N}\widehat{g}\,z +\ii\,\varepsilon\big)&~\underset{N \to \infty}{\sim}~ A\big(\sqrt{2N}\widehat{g}\,z\big)
    +\ii\,\varepsilon\,\frac{2\sqrt{2N}}{\widehat{g}}\frac{1}{z+|z^2-1|^{1/2}}\notag\\[1ex]
    &\quad~+\frac{1}{\widehat{g}^{\,2}}\Big(\frac{z}{|z^2-1|^{1/2}}-1 \Big)+ O\big(N^{-1/2}\big)~.
    \label{AlargeN2}
\end{align}
Inserting this expansion into (\ref{J0Aapp}), the terms with half-integer powers of $N$ again cancel, leaving
\begin{align}
   \big\langle J\big\rangle\big|_0~
   \underset{N \to \infty}{\sim} ~\frac{2}{\widehat{g}^{\,2}}\Big(1-\frac{z}{|z^2-1|^{1/2}}\Big)+ O\big(N^{-1}\big)~.
   \label{J0A2}
\end{align}
\paragraph{Region $-1<z<1$:} 
The behavior is qualitatively different in this region. Using (\ref{Sminus3}) and (\ref{Splus3}) in (\ref{AlargeN}), we find
\begin{align}
    A\big(\sqrt{2N}\widehat{g}\,z +\ii\,\varepsilon\big)&~\underset{N \to \infty}{\sim}~ A\big(\sqrt{2N}\widehat{g}\,z\big)
    +\ii\,\varepsilon\,\frac{2\sqrt{2N}}{\widehat{g}}\frac{1}{z+\ii\,\varepsilon\,|z^2-1|^{1/2}}\notag\\[1ex]
    &\quad~+\frac{1}{\widehat{g}^{\,2}}\Big(\frac{z}{\ii\,\varepsilon\,|z^2-1|^{1/2}}-1 \Big)+ O\big(N^{-1/2}\big)~.
    \label{AlargeN3}
\end{align}
In contrast to the two exterior regions, the terms of order $N^{1/2}$ do not cancel in the combination (\ref{J0Aapp}). Consequently, the leading behavior is
\begin{align}
   \big\langle J\big\rangle\big|_0~&
   \underset{N \to \infty}{\sim} ~\ii\,\frac{2\sqrt{2N}}{\widehat{g}}\frac{1}{z-\ii\,|z^2-1|^{1/2}}-\ii\,\frac{2\sqrt{2N}}{\widehat{g}}\frac{1}{z+\ii\,|z^2-1|^{1/2}}+ O\big(N^{0}\big)\notag\\[1ex]
   &\quad =-\frac{4\sqrt{2N}}{\widehat{g}}\,|1-z^2|^{1/2}+O\big(N^0\big)~.
   \label{J0A3}
\end{align}

Combining the results in (\ref{J0A1}), (\ref{J0A2}), and (\ref{J0A3}), we arrive at
\begin{align}
\big\langle J\big\rangle\big|_0
~\underset{N\to\infty}{\sim}~
\begin{cases}
    ~~\displaystyle{\frac{2}{\widehat{g}^{\,2}}
\Big(1-\frac{|z|}{|z^2-1|^{1/2}}\Big)+O\big(N^{-1}\big)}\quad\,\mbox{for}~|z|>1~,\\[7mm]
    ~~\displaystyle{
-\frac{4\sqrt{2N}}{\widehat{g}}
    \,|1-z^2|^{1/2}+O\big(N^{0}\big)} ~~~~~~\quad\mbox{for}~|z|<1~.
\end{cases}
\end{align}
This result immediately leads to Eq.~(\ref{eJlargeN}).

The above analysis can be easily generalized to the subleading order in the large-$N$ expansion. Since, for the applications discussed in Section~\ref{subleading}, only the region $|z|>1$ is relevant, we restrict our attention to this region.
Extending the expansion in (\ref{AlargeN}) to the next order for $|z|>1$ gives
\begin{align}
    2A\big(\sqrt{2N}\widehat{g}\,z\big)&-A\big(\sqrt{2N}\widehat{g}\,z-\ii\big)-A\big(\sqrt{2N}\widehat{g}\,z+\ii\big)
~\underset{N\to\infty}{\sim}\frac{2}{\widehat{g}^{\,2}}
\Big(1-\frac{|z|}{|z^2-1|^{1/2}}\Big)\notag\\[1ex]
&+\frac{1}{4N\widehat{g}^{\,4}}\,\frac{|z|}{|z^2-1|^{5/2}}
-\frac{1}{2N\,\widehat{g}^{\,2}\,z^2}\,\Big(\frac{|z|^3}{|z^2-1|^{3/2}}-1\Big)+O\big(N^{-2}\big)~.\label{ANLOapp}
\end{align}
Here, the term proportional to $\frac{1}{N\widehat{g}^{\,4}}$ originates from expanding the $O(N)$ part of the function $A$ to the subleading order, while
the terms proportional to $\frac{1}{N\widehat{g}^{\,2}}$ arise from the expansion of the $O(N^0)$ piece of $A$ to leading order. This expansion has been reported in Eq.~(\ref{J0subleading}).

\section{Calculation of \texorpdfstring{$\langle \partial_{\mu_i}^2S_{\mathrm{int}}|_0\,J|_0\rangle^{(c)}$ at large $N$}{}}
\label{app:vevSJ}
In this appendix we compute the first two orders of the large-$N$ expansion of the connected correlator 
\begin{align}
\big\langle \partial_{\mu_i}^2S_{\mathrm{int}}\big|_0\,J\big|_0\big\rangle^{(c)}
\end{align}
at large $N$. 
Recalling that, from \eqref{Sint},
\begin{align}
  \partial_{\mu_i}^2S_{\mathrm{int}}\big|_0 = 2 \sum_{q=1}^\infty(-1)^q\;(2q+1)\,\zeta(2q+1)\, \widehat{g}_0^{2q}\,\tr a^{2q} 
\end{align}
and, after inserting the background values of the equivariant parameters,
\begin{align}
    J\big|_0= N\log\frac{\chi^4}{(\chi^2+1)^2}
    -\sum_{k=1}^{\infty}\frac{\widehat{g}_0^{2k}\,
    \tr a^{2k}}{2k}\;B_{2k}(\chi) ~,
\end{align}
with 
\begin{align}
    B_{2k}(\chi)= \frac{2}{\chi^{2k}}-\frac{1}{(\chi+\ii)^{2k}}-\frac{1}{(\chi -\ii)^{2k}}\;,
\end{align}
we can write
\begin{align}
    \big\langle \partial_{\mu_i}^2S_{\mathrm{int}}\big|_0\,J\big|_0\big\rangle^{(c)}= -\sum_{k=1}^{\infty}\frac{B_{2k}(\chi)
   }{k}\;\sum_{q=1}^{\infty}(-1)^q\;(2q+1)\,\zeta(2q+1)\, \widehat{g}_0^{2q+2k} \big\langle  \tr a^{2k} \tr a^{2q} \big \rangle^{(c)}\;
   \label{eq:SJ}.
\end{align}
Inserting \eqref{connected-two-traces-resummation} in \eqref{eq:SJ} and exploiting the integral representation of the Riemann-$\zeta$ function, namely
\begin{align}
    \zeta_{2q+1}=\frac{1}{(2q+1)!}\int_0^{\infty}dt\;\frac{\mathrm{e}^t}{(\mathrm{e}^t-1)^2}t^{2q+1}\;,
\end{align}
we get 
\begin{align}
     \big\langle \partial_{\mu_i}^2S_{\mathrm{int}}\big|_0\,J\big|_0\big\rangle^{(c)}\underset{N \to \infty}{\sim} -2\sum_{k=1}^{\infty}B_{2k}(\chi)\Big(\frac{N \widehat{g}^2}{2} \Big)^k\binom{2k}{k} \;f_k
     \label{eq:conncorrfk}
\end{align}
with 
\begin{align}
    f_k= \int_0^{\infty}dt\; \frac{\mathrm{e}^t\;t}{(\mathrm{e}^t-1)^2}\sum_{q=1}^{\infty}\frac{(-1)^q}{(q-1)!q!}\;\Big(\frac{N\widehat{g}^2t^2}{2} \Big)^q  \Big(\frac{1}{k+q} + \frac{1}{2N} +O\big(N^{-2}\big) \Big)\;.
    \label{eq:fk}
\end{align}
The sum over $q$ in \eqref{eq:fk} can be performed in terms of Bessel functions.
Indeed, using the identities
\begin{align}
    \sum_{q=1}^{\infty}
    \frac{(-1)^q}{(q-1)!\,q!}
    \left(\frac{x^2}{4}\right)^q
    &=-\frac{x}{2}\,J_1(x)~,
    \label{eq:Bessel-sum-subleading}
    \\[2mm]
    \sum_{q=1}^{\infty}
    \frac{(-1)^q}{(q-1)!\,q!}\,
    \frac{1}{k+q}
    \left(\frac{x^2}{4}\right)^q
    &=
    \frac{2}{k\binom{2k}{k}}
    \sum_{\ell=1}^{k}
    (-1)^\ell\,\ell\,
    \binom{2k}{k-\ell}\,J_{2\ell}(x)~,
    \label{eq:Bessel-sum-leading}
\end{align}
we obtain
\begin{align}
    f_k
    &=
    \int_0^\infty dt\,
    \frac{\mathrm{e}^t\,t}{(\mathrm{e}^t-1)^2}
    \bigg[
    \frac{2}{k\binom{2k}{k}}
    \sum_{\ell=1}^{k}
    (-1)^\ell\,\ell\,
    \binom{2k}{k-\ell}\,
    J_{2\ell}\!\left(\sqrt{2N}\widehat{g}\,t\right)
    -\frac{\sqrt{2N}\widehat{g}\,t}{4N}\,
    J_1\!\left(\sqrt{2N}\widehat{g}\,t\right)
    \bigg]
    \notag\\[1ex]
    &\quad+O\big(N^{-2}\big)~ \nonumber\\[3mm]
   &=
    \frac{2}{k\binom{2k}{k}}
    \sum_{\ell=1}^{k}
    (-1)^\ell\,\ell\,
    \binom{2k}{k-\ell}\,
    \textsf{Z}_{2\ell}^{(2)}
    \Big(8\pi^2\widehat{g}^2N\Big)
    -\frac{\sqrt{2N}\widehat{g}}{4N}\,
    \textsf{Z}_1^{(3)}
    \Big(8\pi^2\widehat{g}^2N\Big)
    \!+\!O\big(N^{-2}\big)
    \label{eq:fk-Z}
\end{align}
where
\begin{align}
\textsf{Z}_n^{(p)}(\lambda)=\int_0^{\infty}\frac{dt}{t}\frac{\mathrm{e}^t\;t^p}{(\mathrm{e}^t-1)^2} J_n\Big(\frac{t\sqrt{\lambda}}{2\pi} \Big)\;\;.
\end{align}
We now take the large-$N$ limit at fixed $\widehat{g}$.
Using the strong-coupling expansions \cite{Billo:2024ftq}
\begin{align}
    \textsf{Z}_{2\ell}^{(2)}
    \Big(8\pi^2\widehat{g}^2N\Big)
    & \underset{N \to \infty}{\sim}
    \frac{1}{2\ell}
    -\frac{\ell}{12N\widehat{g}^{\,2}}+O\big(N^{-2}\big)~,
    \\
    \textsf{Z}_1^{(3)}
    \Big(8\pi^2\widehat{g}^2N\Big)
    &\underset{N \to \infty}{\sim}
    \frac{1}{\sqrt{2N}\widehat{g}}~,
\end{align}
together with the identities
\begin{align}
    \sum_{\ell=1}^{k}
    (-1)^\ell\binom{2k}{k-\ell}
    &=-\frac12\binom{2k}{k}~,
    \qquad
    \sum_{\ell=1}^{k}
    (-1)^\ell\,\ell^2\binom{2k}{k-\ell}
    =-\delta_{k,1}~,
\end{align}
\eqref{eq:fk-Z} can be rewritten as
\begin{align}
    f_k
    &\underset{N \to \infty}{\sim}
    -\frac{1}{2k}
    -\frac{1}{4N}
    +\frac{\delta_{k,1}}{12N\widehat{g}^{\,2}}
    +O\big(N^{-2}\big)~.
    \label{eq:fk-asymptotic}
\end{align}
Substituting this result into \eqref{eq:conncorrfk} yields
\begin{align}
    \big\langle
    \partial_{\mu_i}^2S_{\mathrm{int}}\big|_0\,J\big|_0
    \big\rangle^{(c)}
    &\underset{N \to \infty}{\sim}
    \sum_{k=1}^{\infty}
    B_{2k}(\chi)
    \left(\frac{N\widehat{g}^{\,2}}{2}\right)^k
    \binom{2k}{k}
    \left(\frac1k+\frac1{2N}\right)
    -\frac16 B_2(\chi)
    +\cdots~.
    \label{eq:SJ-asymptotic-sum}
\end{align}
To perform the sum over $k$, we introduce the generating function
\begin{align}
    \mathcal{H}(x)
    &\equiv
    \sum_{k=1}^{\infty}
    \binom{2k}{k}
    \left(\frac1k+\frac1{2N}\right)
    \left(\frac{N\widehat{g}^{\,2}}{2x^2}\right)^k
    \notag\\
    &=
    -2\log\!\left(
    \frac{x+\sqrt{x^2-2N\widehat{g}^{\,2}}}{2x}
    \right)
    +\frac1{2N}
    \left(
    \frac{x}{\sqrt{x^2-2N\widehat{g}^{\,2}}}-1
    \right)~.
    \label{eq:HN-generating}
\end{align}
We then perform the rescaling 
\begin{align}
    \chi= \sqrt{2N}\widehat{g}z~,
\end{align}
and rewrite \eqref{eq:SJ-asymptotic-sum} as 
\begin{align}
    \big\langle
    \partial_{\mu_i}^2S_{\mathrm{int}}\big|_0\,J\big|_0
    \big\rangle^{(c)}
    &\underset{N\to\infty}{\sim}
    2\mathcal{H}(\sqrt{2N}\widehat{g}z)
    -\mathcal{H}(\sqrt{2N}\widehat{g}z+\ii)
    -\mathcal{H}(\sqrt{2N}\widehat{g}z-\ii)\notag\\[1ex]
    &\quad
    -\frac16 B_2(\sqrt{2N}\widehat{g}z)
    +\cdots~.
    \label{eq:SJ-HN}
\end{align}
Expanding \eqref{eq:SJ-HN} at large $N$ in the region $|z|>1$, we finally get
\begin{align}
    \big\langle
    \partial_{\mu_i}^2S_{\mathrm{int}}\big|_0\,J\big|_0
    \big\rangle^{(c)}
    ~\underset{N\to\infty}{\sim}~&
    \frac{1}{N\widehat{g}^{\,2}z^2}
    \bigg(
    \frac{|z|^3}{|z^2-1|^{3/2}}-1
    \bigg)
    \notag\\[2mm]
    &~~
    +\frac{1}{N^2}\bigg(\frac{3|z|}
    {4\widehat{g}^{\,2}|z^2-1|^{5/2}}
    -\frac{3|z|+2|z|^3)}
    {8\widehat{g}^{\,4}|z^2-1|^{7/2}}
    \bigg)+O\big(N^{-3}\big)~.
    \label{eq:SJ-final0app}
\end{align}

\bibliographystyle{JHEP}
\bibliography{biblio}

@article{Brown:2024tru,
    author = "Brown, Augustus and Galvagno, Francesco and Wen, Congkao",
    title = "{Exact results for giant graviton four-point correlators}",
    eprint = "2403.17263",
    archivePrefix = "arXiv",
    primaryClass = "hep-th",
    doi = "10.1007/JHEP07(2024)049",
    journal = "JHEP",
    volume = "07",
    pages = "049",
    year = "2024"
}

@article{Brown:2025huy,
    author = "Brown, Augustus and Dorigoni, Daniele and Galvagno, Francesco and Wen, Congkao",
    title = "{Universality of giant graviton correlators}",
    eprint = "2508.15657",
    archivePrefix = "arXiv",
    primaryClass = "hep-th",
    reportNumber = "QMUL-PH-25-17",
    doi = "10.1007/JHEP11(2025)034",
    journal = "JHEP",
    volume = "11",
    pages = "034",
    year = "2025"
}

@article{Brown:2026dhy,
    author = "Brown, Augustus and Dorigoni, Daniele and Wen, Congkao",
    title = "{Giant Graviton Integrated Correlators at Finite Coupling and All Orders in 1/N}",
    eprint = "2603.20083",
    archivePrefix = "arXiv",
    primaryClass = "hep-th",
    reportNumber = "QMUL-PH-26-11",
    doi = "10.1103/15r8-grqb",
    journal = "Phys. Rev. Lett.",
    volume = "137",
    number = "10",
    pages = "101601",
    year = "2026"
}

@article{Hama:2012bg,
    author = "Hama, Naofumi and Hosomichi, Kazuo",
    title = "{Seiberg-Witten Theories on Ellipsoids}",
    eprint = "1206.6359",
    archivePrefix = "arXiv",
    primaryClass = "hep-th",
    reportNumber = "YITP-12-51",
    doi = "10.1007/JHEP09(2012)033",
    journal = "JHEP",
    volume = "09",
    pages = "033",
    year = "2012",
    note = "[Addendum: JHEP 10, 051 (2012)]"
}

@article{Billo:2006jm,
    author = "Billo, Marco and Frau, Marialuisa and Fucito, Francesco and Lerda, Alberto",
    title = "{Instanton calculus in R-R background and the topological string}",
    eprint = "hep-th/0606013",
    archivePrefix = "arXiv",
    reportNumber = "DFTT-07-2006, ROM2F-2006-11",
    doi = "10.1088/1126-6708/2006/11/012",
    journal = "JHEP",
    volume = "11",
    pages = "012",
    year = "2006"
}

@article{Fayyazuddin:1998fb,
    author = "Fayyazuddin, Ansar and Spalinski, Michal",
    title = "{Large N superconformal gauge theories and supergravity orientifolds}",
    eprint = "hep-th/9805096",
    archivePrefix = "arXiv",
    reportNumber = "HUTP-98-A037",
    doi = "10.1016/S0550-3213(98)00545-8",
    journal = "Nucl. Phys. B",
    volume = "535",
    pages = "219--232",
    year = "1998"
}

@article{Aharony:1998xz,
    author = "Aharony, Ofer and Fayyazuddin, Ansar and Maldacena, Juan Martin",
    title = "{The Large N limit of N=2, N=1 field theories from three-branes in F theory}",
    eprint = "hep-th/9806159",
    archivePrefix = "arXiv",
    reportNumber = "HUTP-98-A046, RU-98-26",
    doi = "10.1088/1126-6708/1998/07/013",
    journal = "JHEP",
    volume = "07",
    pages = "013",
    year = "1998"
}

@article{Ennes:2000fu,
    author = "Ennes, Isabel P. and Lozano, Carlos and Naculich, Stephen G. and Schnitzer, Howard J.",
    title = "{Elliptic models, type IIB orientifolds and the AdS / CFT correspondence}",
    eprint = "hep-th/0006140",
    archivePrefix = "arXiv",
    reportNumber = "BRX-TH-474, BOW-PH-119, HUTP-00-A019",
    doi = "10.1016/S0550-3213(00)00580-0",
    journal = "Nucl. Phys. B",
    volume = "591",
    pages = "195--226",
    year = "2000"
}

@article{Douglas:1996js,
    author = "Douglas, Michael R. and Lowe, David A. and Schwarz, John H.",
    title = "{Probing F theory with multiple branes}",
    eprint = "hep-th/9612062",
    archivePrefix = "arXiv",
    reportNumber = "CALT-68-2090",
    doi = "10.1016/S0370-2693(97)00011-7",
    journal = "Phys. Lett. B",
    volume = "394",
    pages = "297--301",
    year = "1997"
}

@article{DeLillo:2026gyy,
    author = "De Lillo, Lorenzo and Pini, Alessandro",
    title = "{Non-perturbative corrections to line defect integrated correlators in Sp(N) SCFTs}",
    eprint = "2602.06727",
    archivePrefix = "arXiv",
    primaryClass = "hep-th",
    reportNumber = "HU-EP-26/08",
    doi = "10.1007/JHEP06(2026)159",
    journal = "JHEP",
    volume = "06",
    pages = "159",
    year = "2026"
}

@article{Chester:2025kvw,
    author = "Chester, Shai M. and Dempsey, Ross and Pramanik, Debaditya and Pufu, Silviu S.",
    title = "{Integral constraints for $\mathcal{N}=4$ super-Yang-Mills from a squashed sphere}",
    eprint = "2512.05189",
    archivePrefix = "arXiv",
    primaryClass = "hep-th",
    reportNumber = "PUPT-2658, MIT-CTP/5974",
    month = "12",
    year = "2025"
}

@article{Nekrasov:2002qd,
    author = "Nekrasov, Nikita A.",
    title = "{Seiberg-Witten prepotential from instanton counting}",
    eprint = "hep-th/0206161",
    archivePrefix = "arXiv",
    reportNumber = "ITEP-TH-22-02, IHES-P-04-22",
    doi = "10.4310/ATMP.2003.v7.n5.a4",
    journal = "Adv. Theor. Math. Phys.",
    volume = "7",
    number = "5",
    pages = "831--864",
    year = "2003"
}

@article{Moore:1998et,
    author = "Moore, Gregory W. and Nekrasov, Nikita and Shatashvili, Samson",
    title = "{D particle bound states and generalized instantons}",
    eprint = "hep-th/9803265",
    archivePrefix = "arXiv",
    reportNumber = "CERN-TH-98-83, HUTP-98-A008, ITEP-TH-8-98, NSF-ITP-98-031, YCTP-P6-98",
    doi = "10.1007/s002200050016",
    journal = "Commun. Math. Phys.",
    volume = "209",
    pages = "77--95",
    year = "2000"
}

@article{Banks:1996nj,
    author = "Banks, Tom and Douglas, Michael R. and Seiberg, Nathan",
    title = "{Probing F theory with branes}",
    eprint = "hep-th/9605199",
    archivePrefix = "arXiv",
    reportNumber = "RU-96-41",
    doi = "10.1016/0370-2693(96)00808-8",
    journal = "Phys. Lett. B",
    volume = "387",
    pages = "278--281",
    year = "1996"
}

@article{Nekrasov:2003rj,
    author = "Nekrasov, Nikita and Okounkov, Andrei",
    title = "{Seiberg-Witten theory and random partitions}",
    eprint = "hep-th/0306238",
    archivePrefix = "arXiv",
    reportNumber = "ITEP-TH-36-03, PUDM-2003, IHES-P-03-43",
    doi = "10.1007/0-8176-4467-9_15",
    journal = "Prog. Math.",
    volume = "244",
    pages = "525--596",
    year = "2006"
}

@article{Sen:1996vd,
    author = "Sen, Ashoke",
    title = "{F theory and orientifolds}",
    eprint = "hep-th/9605150",
    archivePrefix = "arXiv",
    reportNumber = "MRI-PHY-96-14",
    doi = "10.1016/0550-3213(96)00347-1",
    journal = "Nucl. Phys. B",
    volume = "475",
    pages = "562--578",
    year = "1996"
}

@article{Fucito:2009rs,
    author = "Fucito, Francesco and Morales, Jose F. and Poghossian, Rubik",
    title = "{Exotic prepotentials from D(-1)D7 dynamics}",
    eprint = "0906.3802",
    archivePrefix = "arXiv",
    primaryClass = "hep-th",
    doi = "10.1088/1126-6708/2009/10/041",
    journal = "JHEP",
    volume = "10",
    pages = "041",
    year = "2009"
}

@article{Billo:2009di,
    author = "Billo, Marco and Ferro, Livia and Frau, Marialuisa and Gallot, Laurent and Lerda, Alberto and Pesando, Igor",
    title = "{Exotic instanton counting and heterotic/type I-prime duality}",
    eprint = "0905.4586",
    archivePrefix = "arXiv",
    primaryClass = "hep-th",
    reportNumber = "DFTT-41-2009, LAPTH-1329-09",
    doi = "10.1088/1126-6708/2009/07/092",
    journal = "JHEP",
    volume = "07",
    pages = "092",
    year = "2009"
}

@article{Beccaria:2022kxy,
    author = "Beccaria, M. and Korchemsky, G. P. and Tseytlin, A. A.",
    title = "{Exact strong coupling results in $ \mathcal{N} $ = 2 Sp(2N) superconformal gauge theory from localization}",
    eprint = "2210.13871",
    archivePrefix = "arXiv",
    primaryClass = "hep-th",
    doi = "10.1007/JHEP01(2023)037",
    journal = "JHEP",
    volume = "01",
    pages = "037",
    year = "2023"
}

@article{Seiberg:1994aj,
    author = "Seiberg, N. and Witten, Edward",
    title = "{Monopoles, duality and chiral symmetry breaking in N=2 supersymmetric QCD}",
    eprint = "hep-th/9408099",
    archivePrefix = "arXiv",
    reportNumber = "RU-94-60, IASSNS-HEP-94-55",
    doi = "10.1016/0550-3213(94)90214-3",
    journal = "Nucl. Phys. B",
    volume = "431",
    pages = "484--550",
    year = "1994"
}

@article{DeLillo:2025stg,
    author = "De Lillo, L. and Duan, Z. and Frau, M. and Galvagno, F. and Lerda, A. and Vallarino, P. and Wen, C.",
    title = "{$ \mathcal{N}=2 $ universality at strong coupling}",
    eprint = "2510.27594",
    archivePrefix = "arXiv",
    primaryClass = "hep-th",
    reportNumber = "QMUL-PH-25-32",
    doi = "10.1007/JHEP02(2026)019",
    journal = "JHEP",
    volume = "02",
    pages = "019",
    year = "2026"
}

@article{Behan:2023fqq,
    author = "Behan, Connor and Chester, Shai M. and Ferrero, Pietro",
    title = "{Gluon scattering in AdS at finite string coupling from localization}",
    eprint = "2305.01016",
    archivePrefix = "arXiv",
    primaryClass = "hep-th",
    doi = "10.1007/JHEP02(2024)042",
    journal = "JHEP",
    volume = "02",
    pages = "042",
    year = "2024"
}

@article{Binder:2019jwn,
    author = "Binder, Damon J. and Chester, Shai M. and Pufu, Silviu S. and Wang, Yifan",
    title = "{$ \mathcal{N} $ = 4 Super-Yang-Mills correlators at strong coupling from string theory and localization}",
    eprint = "1902.06263",
    archivePrefix = "arXiv",
    primaryClass = "hep-th",
    reportNumber = "PUPT-2582",
    doi = "10.1007/JHEP12(2019)119",
    journal = "JHEP",
    volume = "12",
    pages = "119",
    year = "2019"
}

@article{Billo:2010mg,
    author = "Billo, Marco and Gallot, Laurent and Lerda, Alberto and Pesando, Igor",
    title = "{F-theoretic versus microscopic description of a conformal N=2 SYM theory}",
    eprint = "1008.5240",
    archivePrefix = "arXiv",
    primaryClass = "hep-th",
    reportNumber = "DFTT-7-2010, LAPTH-023-10, NSF-KITP-10-107",
    doi = "10.1007/JHEP11(2010)041",
    journal = "JHEP",
    volume = "11",
    pages = "041",
    year = "2010"
}

@article{Shadchin:2005mx,
    author = {Shadchin, Sergey},
    title = {On certain aspects of string theory/gauge theory correspondence},
    eprint = {hep-th/0502180},
    archivePrefix = {arXiv},
    year = {2005}
}

@article{Beccaria:2021vuc,
    author = "Beccaria, Matteo and Dunne, Gerald V. and Tseytlin, Arkady A.",
    title = "{BPS Wilson loop in $ \mathcal{N} $ = 2 superconformal SU(N) \textquotedblleft{}orientifold\textquotedblright{} gauge theory and weak-strong coupling interpolation}",
    eprint = "2104.12625",
    archivePrefix = "arXiv",
    primaryClass = "hep-th",
    reportNumber = "Imperial-TP-AT-2021-02",
    doi = "10.1007/JHEP07(2021)085",
    journal = "JHEP",
    volume = "07",
    pages = "085",
    year = "2021"
}

@article{Beccaria:2021ism,
    author = "Beccaria, Matteo and Dunne, Gerald V and Tseytlin, Arkady A",
    title = "{Strong coupling expansion of free energy and BPS Wilson loop in $ \mathcal{N} $ = 2 superconformal models with fundamental hypermultiplets}",
    eprint = "2105.14729",
    archivePrefix = "arXiv",
    primaryClass = "hep-th",
    reportNumber = "Imperial-TP-AT-2021-03",
    doi = "10.1007/JHEP08(2021)102",
    journal = "JHEP",
    volume = "08",
    pages = "102",
    year = "2021"
}

@article{Pestun:2007rz,
    author = "Pestun, Vasily",
    title = "{Localization of gauge theory on a four-sphere and supersymmetric Wilson loops}",
    eprint = "0712.2824",
    archivePrefix = "arXiv",
    primaryClass = "hep-th",
    reportNumber = "ITEP-TH-41-07, PUTP-2248",
    doi = "10.1007/s00220-012-1485-0",
    journal = "Commun. Math. Phys.",
    volume = "313",
    pages = "71--129",
    year = "2012"
}

@article{Billo:2010uaa,
    author = "Billo, Marco and Frau, Marialuisa and Fucito, Francesco and Lerda, Alberto and Morales, Jose F. and Poghossian, Rubik",
    title = "{Stringy instanton corrections to N=2 gauge couplings}",
    eprint = "1002.4322",
    archivePrefix = "arXiv",
    primaryClass = "hep-th",
    reportNumber = "DFTT-03-2010, ROM2F-2010-02",
    doi = "10.1007/JHEP05(2010)107",
    journal = "JHEP",
    volume = "05",
    pages = "107",
    year = "2010"
}

@article{JeffreyKirwan1995,
  author  = {Jeffrey, Lisa C. and Kirwan, Frances C.},
  title   = {Localization for Nonabelian Group Actions},
  journal = {Topology},
  volume  = {34},
  number  = {2},
  pages   = {291--327},
  year    = {1995},
  doi     = {10.1016/0040-9383(94)00028-J}
}

@article{Nakamura2015,
  author  = {Nakamura, Satoshi},
  title   = {On the Jeffrey--Kirwan residue of BCD-instantons},
  journal = {Progress of Theoretical and Experimental Physics},
  volume  = {2015},
  number  = {7},
  pages   = {073B02},
  year    = {2015},
  doi     = {10.1093/ptep/ptv085},
  eprint  = {1502.04188},
  archivePrefix = {arXiv},
  primaryClass  = {hep-th}
}

@article{Chester:2019jas,
    author = "Chester, Shai M. and Green, Michael B. and Pufu, Silviu S. and Wang, Yifan and Wen, Congkao",
    title = "{Modular invariance in superstring theory from $ \mathcal{N} $ = 4 super-Yang-Mills}",
    eprint = "1912.13365",
    archivePrefix = "arXiv",
    primaryClass = "hep-th",
    reportNumber = "PUPT-2607, QMUL-PH-19-37",
    doi = "10.1007/JHEP11(2020)016",
    journal = "JHEP",
    volume = "11",
    pages = "016",
    year = "2020"
}

@article{Billo:2024ftq,
    author = "Billo, M. and Frau, M. and Lerda, A. and Pini, A. and Vallarino, P.",
    title = "{Integrated correlators in a $ \mathcal{N} $ = 2 SYM theory with fundamental flavors: a matrix-model perspective}",
    eprint = "2407.03509",
    archivePrefix = "arXiv",
    primaryClass = "hep-th",
    reportNumber = "HU-EP-24/21",
    doi = "10.1007/JHEP11(2024)172",
    journal = "JHEP",
    volume = "11",
    pages = "172",
    year = "2024"
}

@article{Chester:2025ssu,
    author = "Chester, Shai M. and Ferrero, Pietro and Pavarini, Daniele R.",
    title = "{Modular invariant gluon-graviton scattering in AdS at one loop}",
    eprint = "2504.10319",
    archivePrefix = "arXiv",
    primaryClass = "hep-th",
    doi = "10.1007/JHEP08(2025)208",
    journal = "JHEP",
    volume = "08",
    pages = "208",
    year = "2025"
}

@article{DeLillo:2025hal,
    author = "De Lillo, Lorenzo and Frau, Marialuisa and Pini, Alessandro",
    title = "{Integrated line-defect correlators in Sp(N) SCFTs at strong coupling}",
    eprint = "2503.04902",
    archivePrefix = "arXiv",
    primaryClass = "hep-th",
    reportNumber = "HU-EP-25/08",
    doi = "10.1007/JHEP06(2025)078",
    journal = "JHEP",
    volume = "06",
    pages = "078",
    year = "2025"
}

@article{Chester:2020vyz,
    author = "Chester, Shai M. and Green, Michael B. and Pufu, Silviu S. and Wang, Yifan and Wen, Congkao",
    title = "{New modular invariants in $ \mathcal{N} $ = 4 Super-Yang-Mills theory}",
    eprint = "2008.02713",
    archivePrefix = "arXiv",
    primaryClass = "hep-th",
    reportNumber = "PUPT-2620, QMUL-PH-20-16",
    doi = "10.1007/JHEP04(2021)212",
    journal = "JHEP",
    volume = "04",
    pages = "212",
    year = "2021"
}
\end{document}